\documentclass[12pt,letterpaper,english,final]{article}

\usepackage{tabularx}
\usepackage{amsfonts}
\usepackage{longtable}
\usepackage[T1]{fontenc}
\usepackage{color}
\usepackage{babel}
\usepackage{float}
\usepackage{mathtools}
\usepackage{url}
\usepackage{amsmath,bm,nccmath}
\usepackage{amsthm}
\usepackage{amssymb}
\usepackage{graphicx}
\usepackage{natbib}
\usepackage{hyperref}
\usepackage{newpxtext}
\usepackage{newpxmath}
\usepackage{titlesec,titling}
\usepackage{mathrsfs}
\usepackage{multirow}
\usepackage[table]{xcolor}
\usepackage{fancyvrb}
\usepackage{booktabs}
\usepackage{caption}
\usepackage{enumerate}
\usepackage{setspace}
\usepackage{tikz}
\usepackage{pgfplots}
\usepackage{ragged2e}
\usepackage{subcaption}
\usepackage{bbm}
\usepackage{appendix}
\usepackage{booktabs}
\usepackage{multirow}
\usepackage{array}
\usepackage{makecell}
\usepackage[normalem]{ulem}
\usepackage{comment} 
\usepackage{geometry}
\hypersetup{
	colorlinks=true,
	linkcolor=blue,
	filecolor=magenta,      
	urlcolor= blue,
	citecolor = blue,
    }

\title{Structural Attention and Sentiment}
\author{%
\hspace{5mm}Minyi Hu\thanks{huminyi@mail.tsinghua.edu.cn, School of Economics and Management, Tsinghua University.}%
\hspace{5mm}Yan Liu\thanks{liuyan@sem.tsinghua.edu.cn, School of Economics and Management, Tsinghua University.}%
\hspace{5mm}Zheyuan Yang\thanks{yangzy@sem.tsinghua.edu.cn, School of Economics and Management, Tsinghua University.}%
\hspace{5mm}Wu Zhu\thanks{zhuwu@sem.tsinghua.edu.cn, School of Economics and Management,  Tsinghua University.}%
}
\date{\today}

\newif\ifshoweditorialnotes
\showeditorialnotestrue

\begin{document}

\maketitle

\begin{abstract}
Using more than 500 million posts from Guba and Xueqiu, two major Chinese investor platforms, we decompose attention and sentiment into characteristic-explained and residual components. Attention is strongly correlated across platforms, both across firms and within firms over time, whereas sentiment exhibits nearly zero correlations. A set of 415 firm characteristics and estimated firm fixed effects explains nearly half of attention variation but less than one-tenth of sentiment variation out of sample, a contrast that holds across machine-learning models. Yet explained variation and incremental return predictability diverge. Characteristic-explained attention adds little predictive power beyond characteristic-based return forecasts. By contrast, although the models explain little of sentiment variation, characteristic-explained sentiment remains strongly predictive of future returns, negatively on Guba and positively on Xueqiu. Residual sentiment predicts higher returns on both platforms. The opposing return implications of characteristic-explained sentiment are associated with differences in how investor communities weight firm characteristics, particularly profitability and investment. These findings suggest that sentiment's asset-pricing content depends on how investor communities interpret observable firm information: similar expressed evaluations can embed different characteristic weights and carry different implications for subsequent returns.
\end{abstract}



\clearpage
\onehalfspacing

\section{Introduction}\label{sec:introduction}

Investor attention and sentiment are central to asset pricing. Attention shapes which securities investors notice, consider, and trade, while sentiment shapes how investors evaluate those securities and the demand they generate. A large literature links both forces to trading, price pressure, and subsequent returns \citep{tetlock2007giving,barber2008all,da2011attention,garcia2013sentiment,barber2022attention}. Increasingly, researchers measure them using investor social media: posting activity and engagement capture attention, textual tone captures expressed sentiment, and the resulting measures provide evidence on investor behavior and asset prices \citep{antweiler2004all,das2007yahoo,chen2014wisdom,bartov2018can,cookson2024social}.

Attention and sentiment are themselves formed as investors process information about firms. Even when information is public, investors differ in what they effectively access, which firms and attributes they attend to, and how they interpret the same evidence \citep{kandel1995differential,peng2006investor,cookson2020don}. These differences are reflected in social-media discussion, where investors' choices and evaluations become observable. The same public firm information can therefore generate different attention and sentiment across investor communities, while similar measured attention or sentiment can reflect different combinations of firm information. Interpreting the predictive power of these measures requires understanding both the information they reflect and how investors respond to it.

This paper studies this formation process and its asset-pricing implications. We ask three related questions. Which dimensions of observable firm information attract investor attention and shape expressed sentiment? Do different investor communities map the same observed firm characteristics into similar attention and sentiment? And does the return-predictive content of these measures depend on the information and investor community that generate them? Attention captures a selection margin: it records which firms enter investor discussion and how much discussion they attract. Sentiment captures an evaluation margin: conditional on discussion, it records whether investors express favorable or unfavorable views. The two measures thus provide related but distinct evidence on how investors process firm information.

We study these questions using approximately 514 million unique posts from East Money Guba and Xueqiu over January 2012 to October 2024. Our merged sample covers 5,489 Chinese A-share firms. The two platforms follow the same equity market but bring together distinct investor communities. Guba is predominantly used by retail investors in ticker-specific discussion boards, whereas Xueqiu's follower-based network features longer posts and includes retail investors, fund managers, analysts, and other sophisticated market participants. This setting allows us to compare both which stocks attract discussion and how their characteristics enter expressed evaluations across investor communities, while holding the underlying stock market in common.

For each firm, trading day, and platform, we measure attention as the natural logarithm of one plus the number of posts and sentiment as the difference between positive and negative posts scaled by the total number of posts. We match these measures to 415 point-in-time firm characteristics spanning intangibles, investment, momentum, profitability, trading frictions, and value. Separately for each platform and measure, we estimate rolling out-of-sample models that map these characteristics into attention and sentiment. We decompose each measure into a characteristic-explained ($Char$) component , a firm-fixed-effect ($FE$) component, and a residual. This separation allows us to distinguish the return associations of the characteristic-explained component from those reflecting persistent differences across firms. Estimating the mappings separately allows us to compare the characteristic weights associated with attention and sentiment in each investor community.

Our first result is a sharp asymmetry in the predictability of attention and sentiment. We begin with a linear variance decomposition that examines the explanatory power of date, industry, and firm effects before adding the 415 firm characteristics. In sample, the full specification explains 65.5\% of the variation in attention on both Guba and Xueqiu. The corresponding explanatory power is much lower for sentiment: 14.6\% on Guba and 10.5\% on Xueqiu.

A natural concern is that this contrast reflects in-sample overfitting or the inability of a linear specification to capture nonlinear relationships between firm characteristics and sentiment. We examine these possibilities using rolling out-of-sample prediction. In our baseline Elastic Net model, firm characteristics and estimated firm fixed effects explain 48.3\% of the out-of-sample variation in Guba attention and 47.9\% in Xueqiu attention, compared with only 7.7\% of Guba sentiment and 1.5\% of Xueqiu sentiment. We then allow for nonlinearities and interactions among characteristics using Random Forest, Gradient Boosting, and XGBoost. Across the full set of linear and nonlinear models, out-of-sample $R^2$ ranges from 45.2\% to 49.1\% for Guba attention and from 46.6\% to 49.7\% for Xueqiu attention. The corresponding ranges remain only 7.7\% to 8.2\% for Guba sentiment and 1.4\% to 1.6\% for Xueqiu sentiment. Greater model flexibility therefore does little to close the gap. Within our measured information set, where investors direct their attention is substantially more predictable than the tone of their discussion.

We next use the Fama--MacBeth approach to examine whether greater explained variation translates into greater return predictability, beginning with attention. In the specification that jointly includes the characteristic-explained, firm-fixed-effect, and residual components from both platforms, characteristic-explained attention has a statistically insignificant coefficient on Guba ($-1.8$ basis points) and only a marginally significant positive coefficient on Xueqiu ($2.4$ basis points). In contrast, residual attention is significantly negatively associated with subsequent returns on Guba ($-3.6$ basis points) and positively associated with returns on Xueqiu ($2.8$ basis points), with both coefficients statistically significant at the 1\% level.

To examine whether the return predictability of characteristic-explained attention reflects the direct return-predictive content of the underlying firm characteristics, we further control for a rolling out-of-sample Elastic Net return forecast based on the same characteristic set. In the joint specification containing this forecast, the characteristic-explained attention coefficients are $-0.6$ basis points on Guba and $2.1$ basis points on Xueqiu, with the former statistically insignificant and the latter only marginally significant at the 10\% level. Residual attention remains negatively associated with subsequent returns on Guba ($-3.6$ basis points) but positively associated with returns on Xueqiu ($1.9$ basis points), with both coefficients statistically significant at the 1\% level. Thus, although firm characteristics and estimated firm fixed effects explain nearly half of the out-of-sample variation in attention, characteristic-explained attention provides limited incremental return-predictive content beyond this return forecast when the platforms' measures enter jointly.

Sentiment presents a contrasting pattern. In the specification that jointly includes both platforms, characteristic-explained sentiment has large standardized coefficients of $-9.9$ basis points on Guba and $7.6$ basis points on Xueqiu, both significant at the 1\% level. The corresponding residual sentiment coefficients are positive on both platforms but considerably smaller than those of characteristic-explained sentiment in absolute magnitude, with $3.2$ basis points on Guba and $1.8$ basis points on Xueqiu. Thus, while residual sentiment exhibits similar directional return associations across platforms, characteristic-explained sentiment exhibits opposing return associations. This contrast arises specifically in how the communities' estimated characteristic-to-sentiment mappings relate to subsequent returns.

The opposing characteristic-explained sentiment coefficients also remain statistically significant after controlling for the return forecast constructed from the same firm characteristics: $-6.9$ basis points on Guba and $5.3$ basis points on Xueqiu. In contrast to characteristic-explained attention, characteristic-explained sentiment therefore retains conditional return-predictive content relative to this benchmark. Because both models use the same observable characteristics, this difference points to distinct ways of weighting and combining firm information, rather than to the discovery of additional firm information outside the characteristic set.

These comparisons establish the central contrast between explained variation and incremental return predictability. Nearly half of attention variation is captured by the full fitted models, yet the characteristic-explained contribution to attention adds little beyond a characteristic-based return forecast. Sentiment is much harder to predict, but the characteristic weights implicit in expressed evaluations yield pronounced and opposite conditional return associations across communities.

The cross-platform differences extend beyond the next trading day, but not as uniform continuation or reversal across horizons. Higher characteristic-explained attention on Guba predicts increasingly negative CARs, whereas the corresponding Xueqiu attention associations remain close to zero. For characteristic-explained sentiment, Guba's initially negative CARs turn positive at longer horizons, while Xueqiu's initially slightly positive CARs become increasingly negative. Moreover, higher characteristic-explained attention and sentiment accompany positive same-day abnormal returns on Guba but negative same-day returns on Xueqiu. The sentiment paths therefore initially move against the corresponding contemporaneous price changes, consistent with short-horizon reversal, before the longer-horizon associations change sign. These patterns suggest that different investor communities differ in which stocks attract discussion, how firm characteristics are reflected in sentiment, and how the resulting social-media signals relate to stock returns.

What accounts for these opposing conditional return implications? The contrast is particularly striking because the characteristic-explained measures are highly correlated across platforms. Their average daily cross-sectional correlations are 0.81 for attention and 0.85 for sentiment; the corresponding average within-firm correlations are 0.81 and 0.86. The two communities therefore produce broadly similar fitted measures, even though their conditional return implications differ. For sentiment, the baseline standalone Xueqiu coefficient is small and statistically insignificant. The joint coefficients describe the predictive relation of one platform's measure holding the other platform's measures fixed, directing attention to differences between the communities' estimated mappings.

We examine these differences using two complementary approaches. First, we compare characteristic weights estimated on a common sample using the same standardized predictors and outcomes and common Elastic Net hyperparameters. We aggregate the contributions of individual characteristics into six broad groups to examine which dimensions account for the largest differences between the communities' characteristic contributions. Second, we use principal-component analysis (PCA) within 66 more narrowly defined groups to summarize related characteristics and compare the platforms' weights on common dimensions of firm information. These approaches reveal both broad differences in characteristic contributions and the more specific attributes underlying them.

Our characteristic-group analysis connects these return associations to specific dimensions of firm information. In the cross-platform decomposition of characteristic-explained sentiment, the greatest dispersion in group contributions arises from profitability, followed by momentum and intangibles; investment displays more moderate dispersion. However, groups with greater dispersion in cross-platform contributions do not necessarily exhibit stronger return associations. Investment-related sentiment predicts negative subsequent CARs on Guba but positive CARs on Xueqiu, while profitability-related sentiment exhibits horizon-dependent associations. These findings show that the same characteristic dimension can enter collective evaluations differently across communities and carry different conditional return implications.

Our first contribution is to the literature on investor attention, sentiment, and asset prices. Building on evidence that these measures are informative about investor behavior and subsequent returns \citep{baker2006investor,barber2008all,da2011attention,chen2014wisdom,bartov2018can}, we distinguish the extent to which observable firm information is reflected in attention and sentiment from the return-predictive content of their characteristic-explained components.\footnote{Related studies examine news sentiment \citep{tetlock2007giving,garcia2013sentiment}, investor opinions on stock message boards \citep{antweiler2004all,das2007yahoo}, online stock recommendations \citep{avery2016caps}, and intraday sentiment and return patterns \citep{renault2017intraday}.} This distinction allows us to assess whether the information that explains investor discussion also accounts for its return predictability. By examining attention and sentiment within the same empirical framework, we connect differences in their formation to differences in their asset-pricing content.

This distinction is particularly relevant when attention and sentiment are generated by different investor communities.\footnote{Related evidence highlights the importance of the investors generating these measures. \citet{barber2022attention} show that attention-induced buying by Robinhood users predicts subsequent negative returns. \citet{da2025market} document different return implications of retail and institutional attention. Within social media, \citet{giannini2018nonlocal} show that the information content of sentiment differs between investors who are geographically close to firms and those who are not.} Two recent studies are especially close to our analysis. \citet{cookson2024social} document substantial commonality in attention across platforms, greater platform specificity in sentiment, and differences in their return implications. \citet{engelberg2026giving} show that stocks on the short side of return anomalies attract more discussion and bullish sentiment. We extend this research by estimating how a common set of firm characteristics maps into attention and sentiment separately for each investor community. The weights in these mappings are learned from posting activity and expressed evaluations. Comparing the mappings allows us to examine which differences in the firm information reflected in investor discussion are associated with differences in its return-predictive content.

These community-specific mappings also connect our paper to a second literature, on investor information processing and differential interpretation. Prior research examines how attention allocation and heterogeneous interpretation shape investors' responses to information \citep{kandel1995differential,peng2006investor}. Using investor social media, \citet{cookson2020don} examine the roles of information differences and investment approaches in disagreement, while \citet{giannini2019convergence} relate the convergence and divergence of investor opinions around earnings announcements to trading and returns. We complement this evidence by relating differences in collective evaluations to observable dimensions of firm information and subsequent returns. Comparing the characteristic weights associated with expressed sentiment makes part of its informational basis observable. Our evidence links the opposing conditional return implications of characteristic-explained sentiment particularly to profitability and investment, consistent with different communities assigning different significance to the same observable firm attributes.

Our empirical approach also relates to \citet{didisheim2026inefficient}, who isolate the component of news that is unpredictable from stock characteristics. We examine the fitted component alongside the residual because the community-specific weights associated with investor attention and expressed evaluations are themselves an object of economic interest. Machine learning provides a means of estimating and validating these mappings out of sample.\footnote{For discussions of machine learning in economics and finance, see \citet{mullainathan2017machine} and \citet{KellyXiu2023}. Applications include high-dimensional return prediction \citep{chinco2019sparse,gu2020empirical,freyberger2020dissecting} and portfolio choice \citep{cong2026alphaportfolio,jensen2026machine,simon2026deep,wang2026machine}.} Its role in our analysis is to measure the observable information reflected in social-media activity and support comparisons of that information's pricing content across investor communities.

The remainder of the paper proceeds as follows. Section~\ref{sec:data} describes the platforms, social-media measures, and firm characteristics. Section~\ref{sec:empirical_framework} presents the decomposition framework and examines how firm characteristics account for variation in attention and sentiment. Section~\ref{sec:return_predictability_framework} examines the return predictability of the decomposed social-media signals and their return dynamics. Section~\ref{sec:economic_interpretation} examines the characteristic dimensions associated with cross-platform differences in these measures and their return implications. Section~\ref{sec:conclusion} concludes.

\section{Data and Variables}\label{sec:data}

We combine investor social-media data from East Money Guba (hereafter, Guba) and Xueqiu, two major Chinese investor social-media platforms, with stock-market and firm-level accounting data for Chinese A-share firms. The social-media data span January 2012 through October 2024 and are provided by DataGo, a commercial data vendor. DataGo also provides post-level sentiment classifications.  We obtain daily stock returns, trading data, accounting information, and other data used to construct firm characteristics from DataYes, A Chinese financial data provider specializing in market, fundamental, and alternative investment data.\footnote{https://www.datayes.com/} We merge these datasets at the firm-day-platform level.

\subsection{Social Media Data}\label{sec:social_media_data}

Our social-media data comprise more than 550 million posts from East Money Guba from January 2007 through July 2025 and more than 66 million posts from Xueqiu from December 2010 through July 2025.\footnote{The raw data contain 550.21 million post--stock observations for Guba and 137.83 million for Xueqiu, corresponding to 455.40 million and 58.66 million unique posts, respectively. The difference reflects the fact that individual posts may mention multiple stocks; this practice is considerably more common on Xueqiu.} For each post, we observe the associated stock ticker and company name, posting time, length of the post, sentiment classification, and user identifier. The data are delivered daily at 2:00 a.m. China Standard Time on the following day, covering all posts published between 00:00 and 24:00 on the preceding calendar day. User characteristics and post-level engagement measures are collected and provided as part of the same daily delivery. For both Guba and Xueqiu, we observe the age of each user's account (in days) at the time of posting. Guba additionally provides a user influence score ranging from 0 to 10 and a verification status distinguishing unverified users, verified individual influencers, and verified institutional accounts. Xueqiu, in contrast, provides users' cumulative numbers of posts and replies, follower counts, and the number of accounts they follow. We also observe platform-specific measures of post engagement, including reads and replies on Guba and replies, reposts, likes, and favorites on Xueqiu.


The two platforms share a common focus on stock-specific discussion but differ in user composition and posting activity. Both organize discussion around ticker-specific boards, where users exchange views about individual firms, news, and stock-price movements. Guba is predominantly used by retail investors, whereas Xueqiu hosts a broader mix of individual investors and more sophisticated market participants, including fund managers and analysts. Appendix Figure~\ref{Discussion_interface} provides examples of a post and its surrounding discussion interface on each platform.

Guba was launched in 2006, while Xueqiu was launched in late 2011. We therefore restrict the sample and statistics to the common period from January 2012 to October 2024 for both platforms. Table~\ref{tab:summary_statistics_social_media} summarizes the coverage, participation, and engagement of the two platforms, together with the firm-day measures used in our analysis. Panel A describes the full social-media datasets, while Panel B reports the distributions of post counts, attention, and sentiment in the empirical sample.

\begin{center}
[Insert Table~\ref{tab:summary_statistics_social_media} About Here]
\end{center}

Panel A.1 shows that the two platforms have similar aggregate stock coverage, encompassing 5,683 firms on Guba and 5,682 on Xueqiu. Participation and posting activity are substantially greater on Guba, which contains 455.40 million posts from 11.31 million unique active users, compared with 58.66 million posts from 1.53 million unique active users on Xueqiu.\footnote{Panel A reports descriptive statistics for the original data. An active user is defined as a user who posts at least once during the respective platform's sample period. Panel B reports stock-day-level descriptive statistics. For stock-days without posts, we set the number of posts to zero and leave sentiment missing, as sentiment cannot be calculated when there are no posts. Sample selection didn't require non-missing sentiment on a stock-day, since requiring non-missing sentiment would exclude stock-days without posts and substantially reduce the sample size. We further restrict the sample to firm-day observations with 415 firm characteristics available.} Thus, both platforms cover a broad set of stocks, but Guba hosts a larger participating population and more discussion about individual firms.

Panel A.2 shows that Xueqiu exhibits more posts per active user despite its smaller user base. Posting activity is measured by the total number of posts each active user contributes over the relevant platform's sample period. The reported mean is 38.44 posts on Xueqiu and 34.63 on Guba, while the corresponding medians are three on both platforms.\footnote{The original Guba dataset spans January 1, 2007, to July 31, 2025, whereas the Xueqiu dataset spans December 21, 2010, to July 31, 2025. The Guba dataset contains 550.16 million unique posts, and Xueqiu contains 66.41 million unique posts, respectively. At the post--stock level, these correspond to 550.21 million and 137.83 million association records, respectively, reflecting differences in the extent to which individual posts are associated with multiple stocks.} The large gaps between the means and medians, together with 90th percentiles of 58 and 48, respectively, indicate that posting activity is strongly right-skewed on both platforms.

The remaining statistics in Panel A.2 summarize post characteristics and user attributes as of the posting date. Post length is measured as the number of Chinese words in each post, and account age as the number of days between registration and posting. These variables, together with Guba's user influence level, are recorded at the time of posting.\footnote{User characteristics are obtained from DataGo's historical user-profile records. For Guba, user influence is measured using the platform-reported influence rating, which is displayed as a star-based indicator on users' Guba profile pages and recorded in the GACRIS database. For Xueqiu, we use the number of followers. Both measures exhibit right-skewed distributions: the mean and median Guba influence levels are approximately one and zero, respectively, whereas the corresponding mean and median follower counts on Xueqiu are approximately 240 and one. DataGo collects user-profile information on a daily basis and generally delivers records for calendar day (t) by 2:00 a.m. on day (t+1) (UTC+8). We match user characteristics to posts using user identifiers and the corresponding daily delivery timestamps.} On this basis, posts are considerably longer on Xueqiu: mean and median lengths are 320.11 and 55 words, compared with 83.48 and 23 on Guba. Account age averages approximately 2.1 years on Guba and 2.3 years on Xueqiu, with medians of about 15 months on Xueqiu and 13.3 months on Guba.

Panel A.3 summarizes engagement with individual posts, measured by read and reply counts on Guba and by reply, forward, like, and favorite counts on Xueqiu.\footnote{Post engagement is measured by the number of reads and replies recorded in DataGo's post-level engagement data. For the daily data, records for day (t) are generally delivered by 2:00 a.m. on day (t+1) (UTC+8). These engagement measures are accumulated up to the relevant daily observation cutoff.} Engagement is unevenly distributed across posts. The mean number of replies is 1.48 on Guba and 2.39 on Xueqiu, but the median is zero on both platforms. On Xueqiu, forwards, likes, and favorites likewise have zero medians despite positive means, indicating that at least half of posts receive no engagement along each of these dimensions. Guba read counts have a mean of 1319.66, a median of 381, and a 90th percentile of 2,895, reflecting substantial variation in how widely posts are read.

These statistics distinguish the overall scale of participation from the amount of discussion contributed by individual users. Guba has a larger participating population and a greater total volume of posts. Xueqiu has fewer active users, but each user contributes more posts on average over the observed sample period, and posts are substantially longer. Both platforms provide a broad coverage of the same equity market, allowing us to compare investor communities with different patterns of participation and expression. This setting motivates our subsequent analysis of whether a common set of observable firm characteristics maps into attention and sentiment differently across platforms, and whether the resulting signals have different implications for subsequent returns.

\begin{figure}[!htbp]
\centering
    \captionsetup{ }
    \caption{Social-Media Data Coverage by Year and Platform}
    \label{Sample_Coverage}
    \caption*{\footnotesize
Notes: This figure shows the evolution of firm coverage and user participation on Guba and Xueqiu from 2012 to 2025. Panel (a) reports the number of distinct users who post about a firm during a given year, averaged across firms covered by each platform that year. Panel (b) plots the number of firms covered by each platform alongside the total number of A-share listed firms in each year. A firm is classified as covered from the year it first appears in the platform's data onward, as long as it remains in the A-share universe.
}
    \vspace{8pt}
    \begin{subfigure}[t]{0.48\textwidth}
        \centering
        \includegraphics[width=\textwidth]{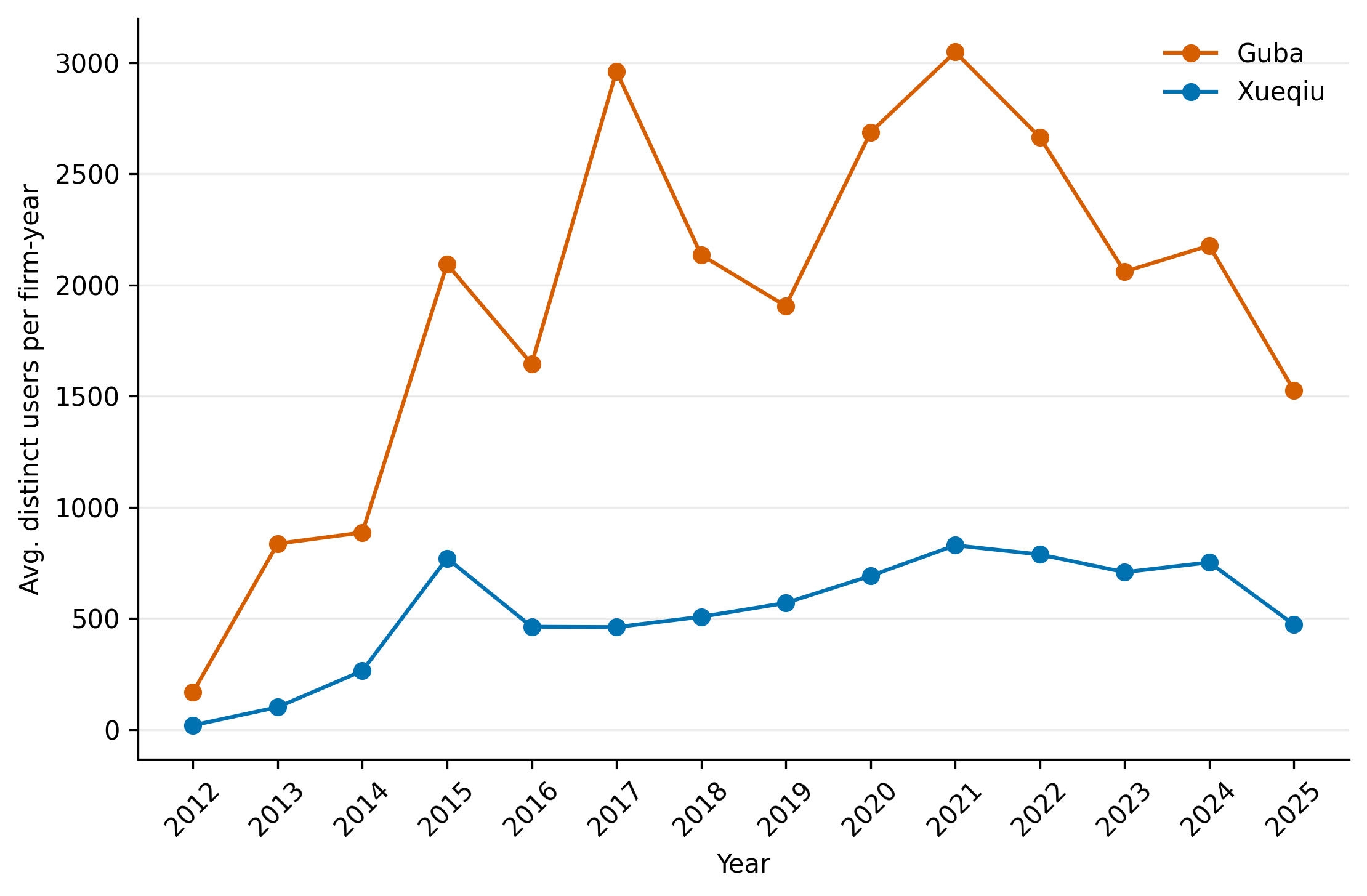}
        \caption{Avgerage distinct users per firm-year}
        \label{fig:Avg_distinct_users_per_firm}
    \end{subfigure}
    \begin{subfigure}[t]{0.48\textwidth}
        \centering
        \includegraphics[width=\textwidth]{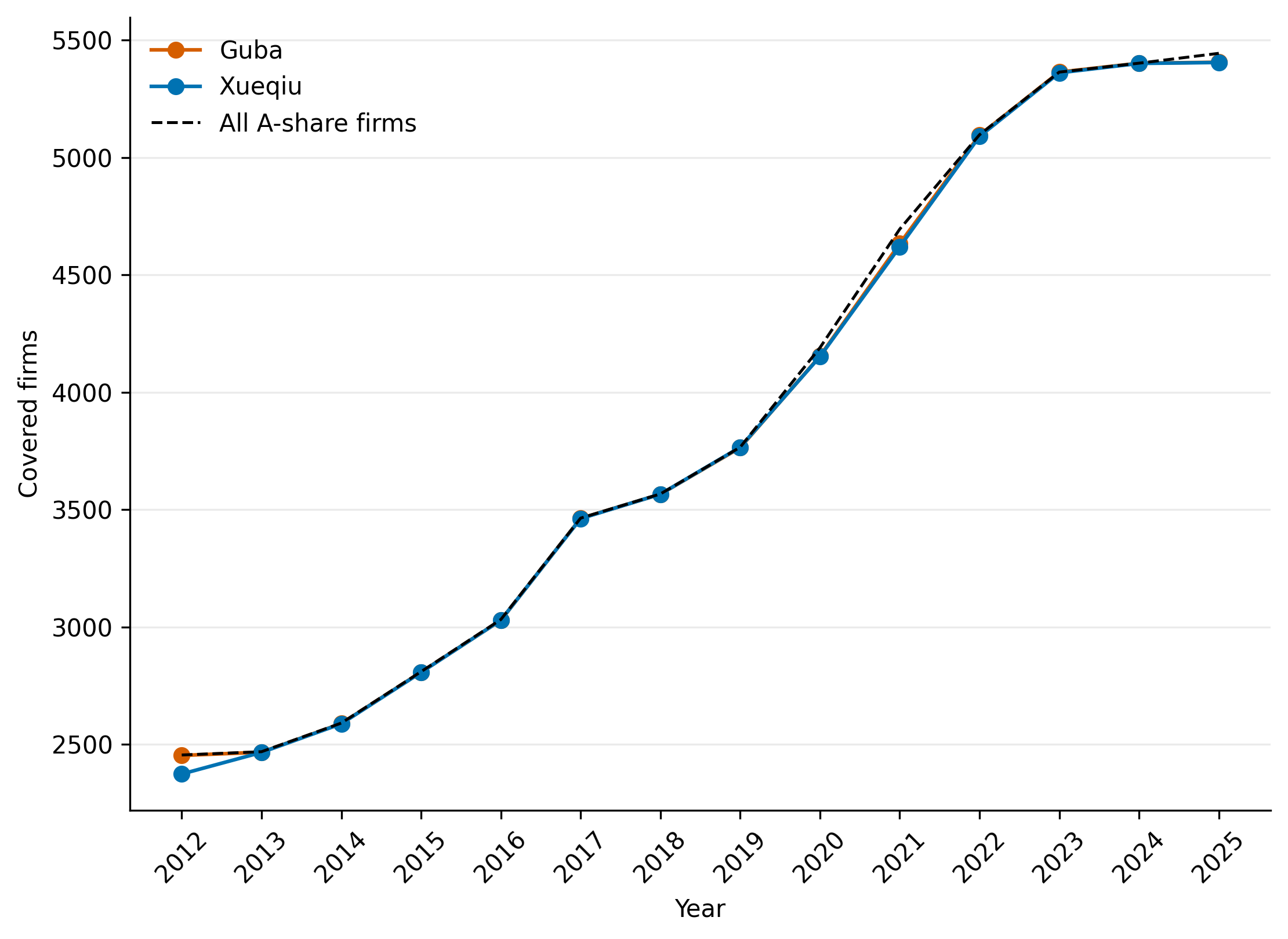}
        \caption{Number of covered firms}
        \label{fig:Covered_firms}
    \end{subfigure}
\end{figure}

\begin{center}
[Insert Figure~\ref{Sample_Coverage} About Here]
\end{center}

We next examine trends in user participation and stock coverage. Subfigure (a) of Figure~\ref{Sample_Coverage} reports the average number of distinct active users per covered firm in each year. On Guba, this average rises sharply from fewer than 200 users at the beginning of the sample to approximately 3,000 in 2021, before declining to about 1,500 by the end of the sample period. On Xueqiu, participation starts from around 20 users per firm in 2012, rises to approximately 800 in 2015, falls to about 500 in 2016, and subsequently rises gradually to around 750. Despite these different trajectories, participation remains higher on Guba throughout the sample, consistent with its larger active-user base documented in Panel A.1 of Table~\ref{tab:summary_statistics_social_media}.

Subfigure (b) plots the annual number of firms covered by each platform alongside the total number of A-share listed firms. A firm is counted as covered from the year in which it first appears in the platform data onward, provided that it remains in the A-share universe. Under this definition, coverage closely tracks the size of the listed-firm universe: each platform covers the entire A-share universe in most years and more than 95\% in the remaining years. The figure thus documents broad stock coverage throughout the sample, alongside differences in the scale and dynamics of user participation across the two platforms.

\subsection{Attention and Sentiment}\label{sec:attention_sentiment_measures}
We construct daily firm-level measures of attention and sentiment from posting activity and expressed tone, respectively, following the investor social-media literature \citep{antweiler2004all,chen2014wisdom,cookson2024social}. We identify the Chinese A-share firms referenced in each post using stock tickers and company names and aggregate posts to the firm-day-platform level. Posts mentioning multiple firms are assigned to each referenced firm. The baseline analysis includes only posts published on trading days and excludes those published on weekends and market holidays.

For each platform and trading day $t$, we construct attention and sentiment using all posts published between 00:00:00 and 23:59:59 Beijing time. In the return-predictability analysis, we relate these day-$t$ measures to the next-day open-to-open return, measured from the market open on trading day $t+1$ to the market open on trading day $t+2$. This timing ensures that all posts used to construct the measures are published before the return.

For firm $i$, trading day $t$, and platform $p \in \{\text{Guba},\text{Xueqiu}\}$, we measure investor attention as
\begin{equation}
\mathrm{Attention}_{i,t}^{p}
=
\log\left(1+N_{i,t}^{p}\right),
\end{equation}
where $N_{i,t}^{p}$ is the number of posts about firm $i$ on platform $p$ on trading day $t$. The logarithmic transformation reduces the influence of unusually high post counts, while adding one accommodates firm-days with no posts.\footnote{For firm-days with no posts on a given platform, sentiment cannot be computed and is therefore treated as missing in our baseline analysis. As a robustness check, we assign a value of zero to sentiment on these no-post days and report the corresponding results in Appendix~\ref{app:fill_sentiment_nan}.}

We measure sentiment using the positive, neutral, and negative classifications provided by DataGo.\footnote{We obtain post-level sentiment classifications from DataGo Technology Limited, which provides specialized social media analytics for Guba and Xueqiu. According to the data provider's documentation, sentiment is measured using proprietary Chinese-language Transformer models adapted through whole-word masking. The models are developed using a manually labeled corpus containing more than two million social media observations and 100,000 news items, annotated by research assistants with backgrounds in business and finance. To account for the informal nature of online discussions, the provider incorporates platform-specific financial slang and emoticons into its sentiment analysis procedures and employs separate models for long and short posts. Each post is classified as positive, neutral, or negative. We construct daily firm-level sentiment as the difference between the numbers of positive and negative posts divided by the total number of posts. The provider reports that its upgraded sentiment model achieves a weighted F1 score of approximately 0.95 on evaluation data comparable to the training period, compared with 0.92 for earlier versions. DataGo applies the same proprietary supervised natural language processing model to posts from Guba and Xueqiu, providing a common classification methodology across the two platforms.} Assigning scores of $1$, $0$, and $-1$ to positive, neutral, and negative posts, respectively, we define firm-day sentiment as the average post-level score:
\begin{equation}
\mathrm{Sentiment}_{i,t}^{p}
=
\frac{
N^{p,+}_{i,t}-N^{p,-}_{i,t}
}{
N^{p,+}_{i,t}+N^{p,-}_{i,t}+N^{p,0}_{i,t}
},
\end{equation}
where $N^{p,+}_{i,t}$, $N^{p,-}_{i,t}$, and $N^{p,0}_{i,t}$ denote the numbers of positive, negative, and neutral posts about firm $i$ on platform $p$ on trading day $t$. The measure ranges from $-1$ to $1$, with higher values indicating more positive expressed sentiment. For firm-days with no posts, attention equals zero before standardization, and sentiment is treated as missing. Sentiment therefore captures expressed evaluations conditional on discussion.

Panel B of Table~\ref{tab:summary_statistics_social_media} reports summary statistics by pooling firm-day observations across all firms and trading days in the empirical sample, separately for Guba and Xueqiu. Posting activity is substantially higher on Guba: the mean and median numbers of posts per firm-day are 35.59 and 17, respectively, compared with 9.05 and 2 on Xueqiu. Discussion is also less frequent on Xueqiu, where the 25th-percentile post count is zero, compared with seven on Guba. Consistent with these differences, mean attention is 2.87 on Guba and 1.23 on Xueqiu. Expressed sentiment, however, is more positive on Xueqiu. Conditional on posting activity, mean sentiment is $-0.21$ on Guba and $0.26$ on Xueqiu. Sentiment is also more dispersed on Xueqiu, with a standard deviation of 0.62, compared with 0.36 on Guba.

\begin{figure}[!htbp]
\centering
    \captionsetup{ }
    \caption{Average Posting Activity and Sentiment by Platform}
\caption*{\footnotesize
Notes: This figure plots daily time series of average posting activity and sentiment on Guba and Xueqiu. The upper panel plots the daily cross-sectional mean of firm-level attention, measured as $\log(1+N)$, where $N$ denotes the firm-day post count on the corresponding platform during a calendar day (00:00–24:00). Firm-days with no posts are assigned zero attention. The lower subfigure plots the daily cross-sectional average of firm-day sentiment across firms with observed sentiment on each platform. Firm-day sentiment is defined as the difference between the numbers of positive and negative posts, normalized by the total number of posts. Sentiment is treated as missing for firm-days with no posts, and the averages are calculated using firm-days with observed sentiment. The sample includes nonfinancial and financial firms, as well as ST-designated firms, but excludes weekends, public holidays, and other non-trading days. In both subfigures, the solid orange line denotes Guba, and the blue line denotes Xueqiu.}
    \vspace{8pt}
    \label{fig:time_trend}
    \includegraphics[width=\textwidth,height=1.2\textheight,keepaspectratio]{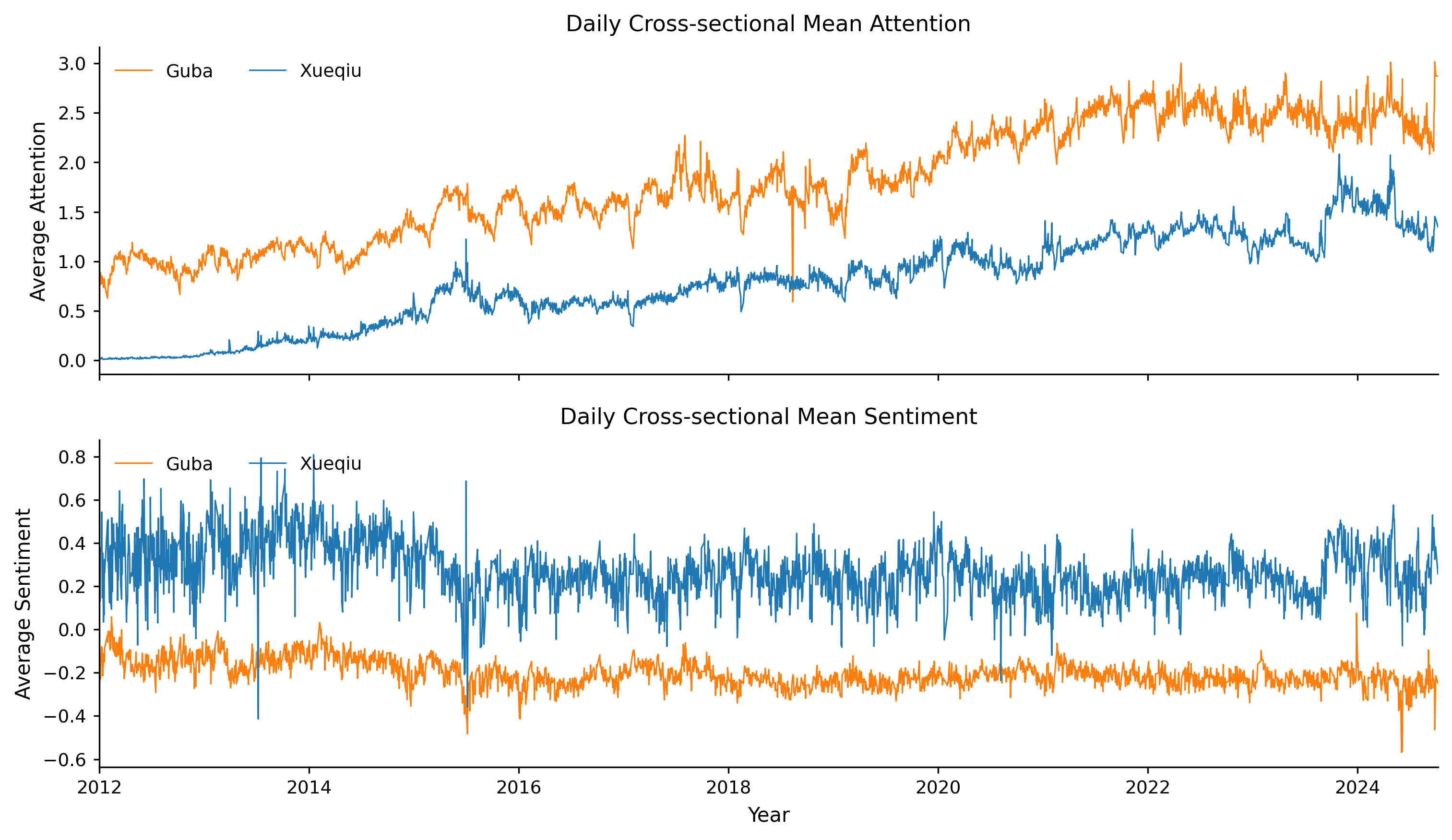}
    \vspace{8pt}
\end{figure}

We next examine whether these patterns persist over time. Figure~\ref{fig:time_trend} plots daily cross-sectional averages, calculated separately for each platform. For each trading day, the upper panel reports the average number of posts across firms, while the lower panel reports average sentiment across firms with observed sentiment that day. Guba consistently exhibits higher average posting activity, whereas average sentiment is consistently more positive on Xueqiu. The sentiment gap persists throughout the sample period, with no clear tendency to narrow in later years. Both the pooled statistics and the daily series therefore reveal the same pattern: Guba attracts more discussion, while Xueqiu exhibits more positive expressed sentiment.

\begin{center}
[Insert Figure~\ref{fig:time_trend} About Here]
\end{center}

\begin{figure}[!htbp]
\centering
    \captionsetup{}
    \caption{Cross-platform correlations in attention and sentiment}
    \caption*{\footnotesize
    Notes: This figure examines the correspondence between Guba and Xueqiu in investor attention and sentiment. 
    Panel A reports daily cross-sectional correlations. For each trading day, we calculate the cross-sectional correlation between the two platforms across firms observed on both platforms, separately for attention and sentiment. These correlations capture the extent to which the two investor communities focus on and evaluate the same firms on a given day, and how this correspondence evolves over time. Panel B reports firm-level time-series correlations. For each firm, we calculate the time-series correlation between Guba and Xueqiu using trading days on which the firm is observed on both platforms, again separately for attention and sentiment. These correlations capture the extent to which platform-level attention and sentiment toward the same firm co-move over time. We use the unstandardized measures defined in Section~\ref{sec:attention_sentiment_measures}, with attention measured as $\log(1+N)$. Retain zero-post observations for attention, exclude missing sentiment, and report the coverage underlying each calculation.}
    \vspace{8pt}
    \begin{subfigure}[t]{0.88\textwidth}
        \centering
        \includegraphics[width=\textwidth]{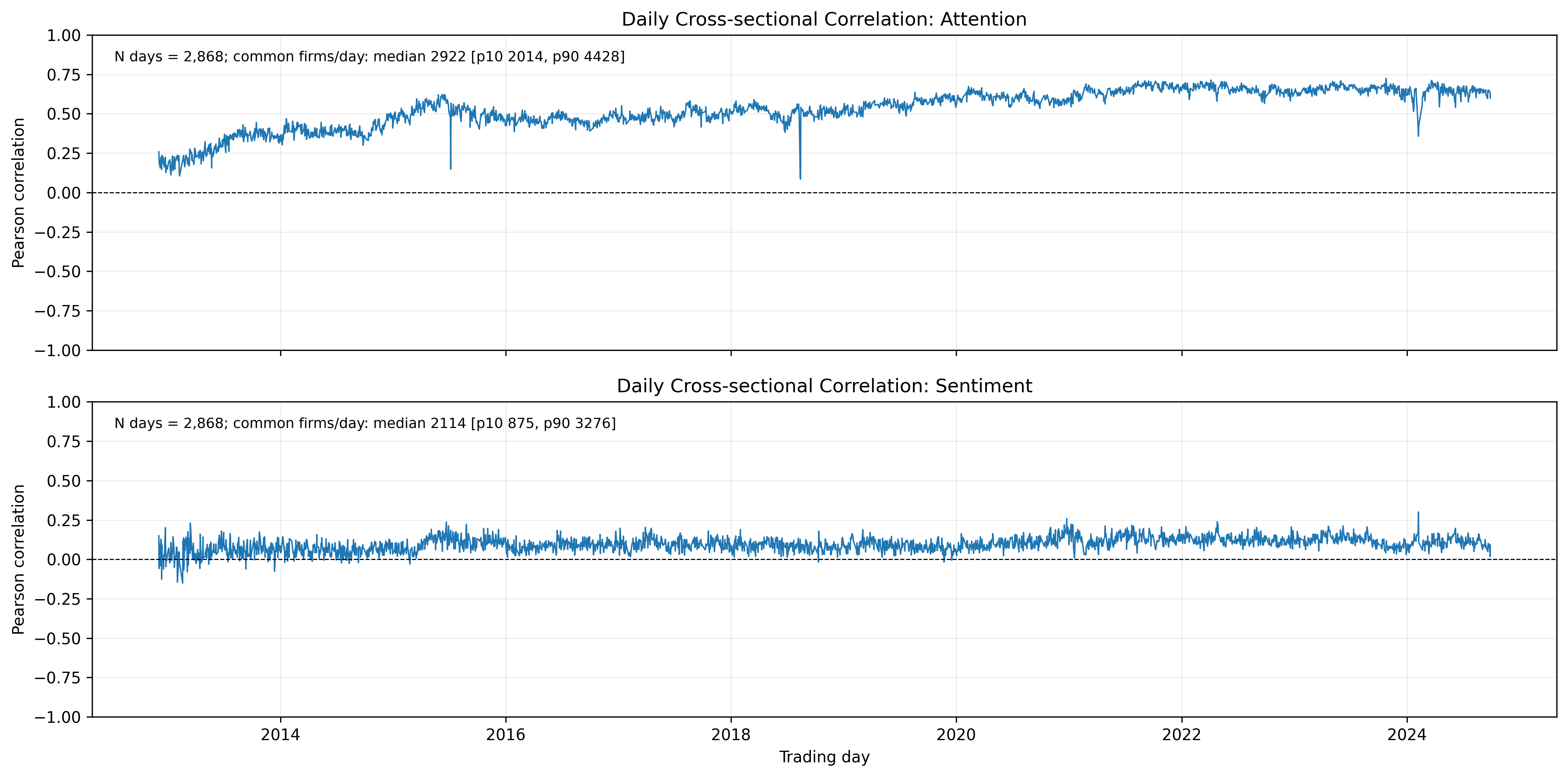}
        \caption{Daily cross-sectional correlations}
        \label{fig:daily_cross_platform_correlations}
    \end{subfigure}
    \vspace{8pt}
    \begin{subfigure}[t]{0.88\textwidth}
        \centering
        \includegraphics[width=\textwidth]{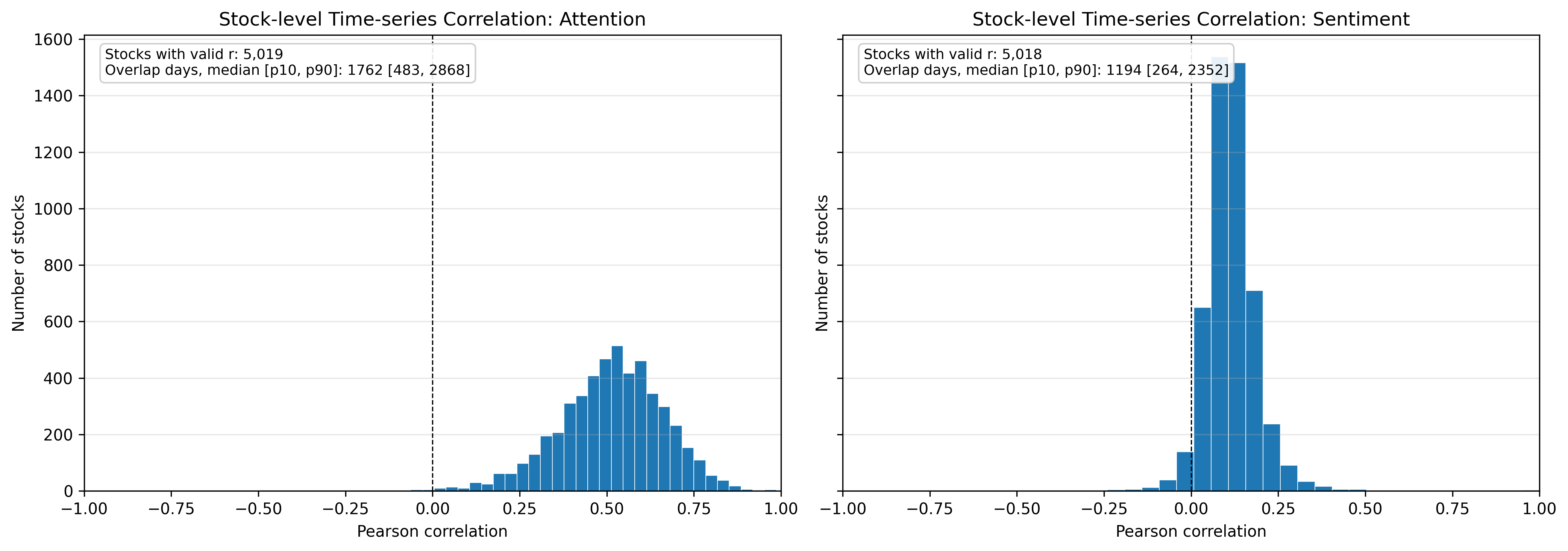}
        \caption{Firm-level time-series correlations}
        \label{fig:stock_time_series_cross_platform_correlations}
    \end{subfigure}
    \label{fig:cross_platform_correlations}
\end{figure}

To assess whether investors on Guba and Xueqiu focus on similar firms and express similar views, we examine cross-platform correlations in attention and sentiment. Figure~\ref{fig:cross_platform_correlations} presents two complementary perspectives. Subfigure (a) plots daily cross-sectional correlations across firms, while subfigure (b) shows the distribution of firm-level time-series correlations. For the latter, we correlate each firm's Guba and Xueqiu measures over overlapping trading days. We use the unstandardized measures defined in Section~\ref{sec:attention_sentiment_measures}, with attention measured as $\log(1+N)$. All calculations use observations available on both platforms, retaining zero-post observations for attention and excluding missing sentiment.

Attention exhibits substantial cross-platform alignment that strengthens over time. In subfigure (a), the daily cross-sectional correlation rises from approximately 0.2 in early 2012 to around 0.6 toward the end of the sample. Thus, firms attracting greater attention on one platform increasingly tend to attract greater attention on the other. A similar pattern emerges within firms over time. The left plot in subfigure (b) shows that firm-level time-series correlations in attention are concentrated well above zero, with a mean across firms of 0.52 and a standard deviation of 0.15. These correlations indicate that attention to individual stocks tends to rise and fall together across the two platforms.

Sentiment exhibits considerably weaker cross-platform correspondence along both dimensions. In subfigure (a), the daily cross-sectional correlation remains low and shows no clear trend, with a mean across trading days of 0.1 and a standard deviation of 0.04. The right plot in subfigure (b) shows that firm-level time-series correlations in sentiment are also concentrated near zero. Their mean across firms is 0.12, with a standard deviation of 0.07, and 95\% of these correlations fall below 0.02. The two communities therefore exhibit greater alignment in which firms attract attention and how that attention changes over time than in the tone of their discussion about those firms.

\subsection{Firm Characteristics and Sample Construction}
\label{sec:firm_characteristics}

We construct a daily panel of 415 firm characteristics following \citet{wang2026machine}. Following \citet{hou2017replicating}, we classify them into six categories: intangibles, investment, momentum, profitability, trading frictions, and value. Appendix Figure~\ref{fig:number_of_characteristics} reports the number of characteristics in each category.

Market-based characteristics for trading day $t$ use information available through the close of the preceding trading day. Accounting characteristics use the most recent publicly released financial statements and are updated according to their disclosure dates rather than the fiscal periods they cover.

We merge the characteristics with firm-day social-media measures and stock returns from January 1, 2012, through October 8, 2024. The initial merged panel contains 11,360,566 firm-day observations. Excluding financial firms removes 285,763 observations (2.52\%), leaving 11,074,803 observations. We then exclude observations for which a stock is designated as ST on the current or either of the following two trading days. This restriction removes another 586,873 observations (5.30\% of the remaining sample), leaving 10,487,930 firm-day observations. Together, these two filters reduce the initial panel by 7.68\%. We also exclude firm-days with suspended trading.

Platform-specific samples include firms discussed in at least one post on the relevant platform during the sample period. Trading days without posts are retained with zero attention and missing sentiment. We exclude platform-day observations affected by service interruptions. Xueqiu's suspension of posting and commenting services for a system upgrade from April 13 to 19, 2019, accounts for its 17,266 fewer attention observations relative to Guba. The resulting merged sample covers 5,489 distinct firms.

Before estimation, we fill missing characteristic values using contemporaneous industry means, proceeding from six-digit to four-digit and then two-digit industry classifications. Any remaining missing values are filled using the contemporaneous market mean. We then standardize each characteristic to have a cross-sectional mean of zero and a sample standard deviation of one on each trading day. These transformations are applied consistently to the training, validation, and test samples using contemporaneous cross-sectional information. The standardized characteristics subsequently enter the fixed-effect adjustment described in Appendix~\ref{app:rolling_window}.

\section{Decomposing Social Signals}\label{sec:empirical_framework}

This section develops the decomposition of investor attention and sentiment and evaluates how much of each measure can be explained by firm characteristics.

A large literature uses investor attention and sentiment extracted from social media to study their implications for asset prices and trading. In this literature, observed social signals are typically related directly to subsequent market outcomes. Investor attention and sentiment, however, are themselves outcomes of information processing: which stocks investors discuss and how they evaluate them may systematically depend on publicly observable firm and market characteristics. Much less is known about the economic content of the predictable variation and the information shock within these signals. A raw social signal combines variation systematically associated with observable firm characteristics with variation unexplained by those characteristics. These components may capture economically distinct sources of social-media activity and carry different implications for future returns. We therefore decompose investor attention and sentiment into characteristic-explained and residual components and study the economic content and return implications of each separately.

\subsection{Decomposition Framework}\label{sec:ml_decomposition}

For each test month, we use the preceding 39 months to estimate candidate models and the following 9 months to select the Elastic Net hyperparameters.\footnote{We estimate this prediction model using Elastic Net, a regularized linear model. Our results are robust to using alternative machine-learning prediction models, including Random Forest, Gradient Boosting, and XGBoost.} We then refit the selected model on all 48 months and predict the subsequent month. We estimate the decomposition model separately for attention and sentiment on each social-media platform. 

In the training sample, for each platform and measure, we first remove firm and date fixed effects from the measure and from each firm characteristic. We then estimate:
\begin{equation}
\widetilde{Y}^{p}_{i,d}=\widetilde{\boldsymbol{X}}_{i,d}^{\prime}\boldsymbol{\beta}^{p}+\varepsilon^{p}_{i,d},
\label{eq:signal_mapping}
\end{equation}
where $Y^{p}_{i,d}$ denotes attention \textit{or} sentiment for firm $i$ on platform $p$ on trading day $d$, and $\boldsymbol{X}_{i,d}$ contains the 415 firm characteristics available at the prediction date. The tilde denotes variables residualized with respect to firm and date fixed effects. Appendix~\ref{app:rolling_window} provides the full rolling-window procedure.

Next, we refit the selected model on the full 48-month training-and-validation sample, denoted by $\mathcal{E}_t$, and predict the subsequent month. The full out-of-sample fitted component, $\widehat{Y}_{i,d,t}^{\,p,\mathrm{Char+FE}}$, is

\begin{equation}
\widehat{Y}_{i,d,t}^{\,p,\mathrm{Char+FE}} = \widehat{\mu}_{y,t}^{\,\mathcal{E}} + \widehat{\alpha}_{i,y,t}^{\,\mathcal{E}} + \widetilde{\boldsymbol{X}}_{i,d,t}^{\,\mathrm{test}\prime} \widehat{\boldsymbol{\beta}}_{t}^{\,\mathcal{E}} ,
\label{eq:oos_char_component}
\end{equation}
where the intercept $\widehat{\mu}_{y,t}^{\,\mathcal{E}}$, firm fixed effect $\widehat{\alpha}_{i,y,t}^{\,\mathcal{E}}$, and Elastic Net coefficients $\widehat{\boldsymbol{\beta}}_{t}^{\,\mathcal{E}}$ are all re-estimated using the full 48-month training-and-validation sample. $\widetilde{\boldsymbol{X}}_{i,d,t}^{\,\mathrm{test}}$ denotes the firm characteristics adjusted for firm and date fixed effects and used for out-of-sample prediction. The test-date fixed effect of the dependent variable is not included in Equation~\eqref{eq:oos_char_component}, as it cannot be estimated without observing the outcome being predicted. Appendix~\ref{app:rolling_window} describes the corresponding transformation of the predictors. By contrast, the test-date transformation of the firm characteristics can be constructed from their contemporaneously observable cross section. 

The full fitted component is the sum of the characteristic-explained ($\widehat{Y}_{i,d,t}^{\,p,\mathrm{Char}}$) and fixed-effect ($\widehat{Y}_{i,d,t}^{\,p,\mathrm{FE}}$) components:
\begin{equation}
\widehat{Y}_{i,d,t}^{\,p,\mathrm{Char+FE}}=
\widehat{Y}_{i,d,t}^{\,p,\mathrm{Char}}+
\widehat{Y}_{i,d,t}^{\,p,\mathrm{FE}}.
\end{equation}

The residual component, $Y_{i,d,t}^{\,p,\mathrm{Res}}$, is the difference between the observed (raw) social-media measure, $Y_{i,d}^{\,p,\mathrm{Raw}}$, and its out-of-sample fitted value:

\begin{equation}
Y_{i,d,t}^{\,p,\mathrm{Res}}=
Y_{i,d}^{\,p,\mathrm{Raw}}-
\widehat{Y}_{i,d,t}^{\,p,\mathrm{Char+FE}}.
\end{equation}

The rolling decomposition produces out-of-sample estimates for 9,991,914 firm-day observations covering 5,427 firms, from December 3, 2012, to October 8, 2024.\footnote{This represents a reduction of 4.73\% from the 10,487,930 observations entering the rolling estimation, reflecting the availability of out-of-sample predictions. Estimation samples may differ across platforms and measures depending on data availability.}

\subsection{Variation Explained by Firm Characteristics}\label{sec:signal_formation}
Next, we examine how the explanatory power for attention and sentiment changes across specifications that incorporate common date effects, persistent firm heterogeneity, and observable firm characteristics. This step is central to our research design: comparing these specifications helps assess how much predictable variation is associated with persistent firm differences and observable firm characteristics, and whether attention and sentiment differ in this respect.

\begin{center}
[Insert Table~\ref{tab:r2_decomposition} About Here]
\end{center}

Table~\ref{tab:r2_decomposition} Panel A compares the in-sample $R^2$ across a sequence of linear specifications. The first two specifications include date fixed effects alone and together with industry fixed effects, respectively. The third replaces industry fixed effects with firm fixed effects, and the fourth adds the 415 firm characteristics to the date- and firm-fixed-effect specification. The results reveal a striking contrast between attention and sentiment. Fixed effects and firm characteristics account for a substantial share of variation in social-media attention, but a much smaller share of variation in sentiment.

Panel A shows that persistent differences across firms account for much of the predictable variation in attention. The specification with date and firm fixed effects explains 38.4\% of Guba attention and 43.7\% of Xueqiu attention. Adding the 415 characteristics raises these values to 65.5\% on both platforms, an increase of 27.1 and 21.8 percentage points, respectively. Observable changes in firm characteristics therefore contribute explanatory power beyond persistent firm differences and common date effects. The corresponding full-model $R^2$ values for sentiment are only 14.6\% on Guba and 10.5\% on Xueqiu. These in-sample comparisons motivate the rolling out-of-sample tests, which assess whether the contrast persists when predictions are evaluated on observations not used to estimate the model.

One concern is that the relatively low explanatory power for sentiment may reflect misspecification of the linear model rather than inherently limited predictability. To assess this possibility, we replace the linear specification with a range of machine-learning models, including the regularized Elastic Net and the nonlinear Random Forest, Gradient Boosting, and XGBoost. We evaluate each model strictly out of sample using the rolling-window procedure described in Appendix~\ref{app:rolling_window}. This analysis therefore examines whether more flexible functional forms materially increase the share of variation in attention and sentiment explained by observable firm characteristics.

The results, as reported in Table~\ref{tab:r2_decomposition} Panel B, show that the main conclusion from the linear decomposition is robust across alternative functional forms. For attention, the out-of-sample $R^2$ ranges from 45.2\% to 49.1\% for Guba and from 46.6\% to 49.7\% for Xueqiu. Gradient Boosting and XGBoost provide modest improvements over Random Forest, but no model materially changes the overall explanatory power. These results indicate that firm characteristics and estimated firm fixed effects explain approximately one-half of the out-of-sample variation in attention across both platforms. By contrast, the corresponding explanatory power for sentiment remains substantially lower. Across the alternative models, the out-of-sample $R^2$ ranges from 7.7\% to 8.2\% for Guba and from 1.4\% to 1.6\% for Xueqiu. The out-of-sample results therefore show that the contrast between attention and sentiment is not confined to in-sample fit. Observable firm characteristics and estimated firm effects retain substantial predictive content for attention in unseen observations, whereas sentiment remains difficult to predict even under more flexible nonlinear specifications.

Taken together, Table~\ref{tab:r2_decomposition} provides two key insights. First, attention and sentiment are systematically related to observed firm characteristics. A substantial share of variation, especially in attention, is associated with date effects, persistent firm differences, and observed firm characteristics. Second, attention and sentiment have different economic content. Attention appears to be largely driven by firm visibility, firm characteristics, and persistent discussion intensity. Sentiment contains a larger residual component, consistent with the idea that tone reflects more subjective interpretation, disagreement, or platform-specific investor behavior.

This evidence motivates our return-predictability analysis. Raw attention and sentiment combine characteristic-driven discussion, persistent firm-level heterogeneity, common date-specific factors, and residual online activity. The variance-decomposition results show that these components are empirically important. We therefore decompose each attention or sentiment measure into a characteristic-explained component and a residual component, and then examine which component carries the return-predictive content.

The characteristic-explained components capture how each platform systematically maps observable firm characteristics into social-media attention and sentiment. Specifically, these components represent the level of attention or sentiment predicted by a platform-specific mapping function $f_p(\cdot)$, where $p$ denotes the platform. A high characteristic-explained attention indicates that, conditional on a firm's observable characteristics, the stock is expected to receive greater attention from investors on that platform. Similarly, a high characteristic-explained sentiment indicates that the platform tends to assign a more positive sentiment to firms with that particular set of characteristics. Because the mapping functions $f_p(\cdot)$ are platform-specific, the same observable characteristics can generate different predicted attention and sentiment across platforms.

\section{Return Predictability}\label{sec:return_predictability_framework}
\subsection{Next-Day Returns} 
We first examine next-day return predictability. Before estimation, we winsorize each decomposed signal at the 1st and 99th percentiles within each daily cross-section and then standardize it to have a cross-sectional mean of zero and standard deviation of one. This transformation is performed separately for attention and sentiment and separately for the two platforms. Thus, the standardized characteristic-explained and residual measures used in the subsequent regressions represent within-platform, within-day cross-sectional deviations in units of standard deviations. This normalization allows us to compare economic magnitudes across platforms, measures, and decomposition components. We also winsorize return outcomes at the 1st and 99th percentiles within each daily cross-section to limit the influence of outliers.

We examine the return implications of the decomposed attention and sentiment using the Fama--MacBeth approach. Accordingly, we estimate the following cross-sectional regression for each trading day:

\begin{equation}
\begin{aligned}
AR_{i,t+1}
={}&\alpha_t
+\sum_{p\in\{\mathrm{Guba},\mathrm{Xueqiu}\}}
\Big[
\beta_{1,t}^{p}Attention_{i,t}^{Char,p}
+\beta_{2,t}^{p}Attention_{i,t}^{FE,p}
+\beta_{3,t}^{p}Attention_{i,t}^{Res,p}\\
&+\beta_{4,t}^{p}Sentiment_{i,t}^{Char,p}
+\beta_{5,t}^{p}Sentiment_{i,t}^{FE,p}
+\beta_{6,t}^{p}Sentiment_{i,t}^{Res,p}\\
&+\sum_{\ell=1}^{10}\delta_{\ell,t}^{p}\,
\textit{Attention}_{i,t-\ell}^{p}
+\sum_{\ell=1}^{10}\phi_{\ell,t}^{p}\,
\textit{Sentiment}_{i,t-\ell}^{p}
\Big]
+u_{i,t+1}.
\end{aligned}
\label{eq:return_predictability}
\end{equation}

$AR_{i,t+1}$ denotes stock $i$'s abnormal return, defined as the stock's open-to-open return from trading day $t+1$ to trading day $t+2$ minus the corresponding open-to-open return on the CSI 500 Index over the same period. We refer to this market-adjusted return as the \emph{abnormal return}, while factor-adjusted portfolio alphas are reported separately. Following \cite{cookson2024social}, we control for the first ten lags of attention and sentiment to account for their autocorrelation.

As defined in Section~\ref{sec:ml_decomposition}, the characteristic-explained components $Attention_{i,t}^{Char,p}$ and $Sentiment_{i,t}^{Char,p}$ capture the fitted contribution of the 415 firm characteristics, while the fixed-effect components $Attention_{i,t}^{FE,p}$ and $Sentiment_{i,t}^{FE,p}$ capture the estimated intercept and firm fixed-effect contribution. The residual components $Attention_{i,t}^{Res,p}$ and $Sentiment_{i,t}^{Res,p}$ are defined as the differences between the observed attention and sentiment measures and their corresponding full out-of-sample fitted values, capturing variation not explained by firm characteristics or fixed effects.

As attention and sentiment enter the regressions jointly, the platform-specific regressions are restricted to firm-days with at least one post on the corresponding platform. When a firm receives no posts on platform $p$ on day $t$, its attention is zero, but its sentiment is missing, and the observation therefore does not enter the platform-specific regression. The cross-platform specification, which includes the attention and sentiment components from both platforms, further requires at least one post on both platforms on the same firm-day. Thus, our results are conditional on the presence of posting activity on the relevant platform(s).

Table~\ref{tab:fmb_social_signals} reports the results. We first establish a benchmark using raw signals from both platforms, then examine the decomposed signals separately for each platform before assessing their conditional return predictability in a cross-platform specification. The reported coefficients are the time-series averages of the daily cross-sectional coefficient estimates, with Newey--West standard errors. 

\begin{center}
[Insert Table~\ref{tab:fmb_social_signals} About Here]
\end{center}

Column (1) provides the benchmark using raw attention and sentiment from both platforms. Raw attention predicts next-day abnormal returns in opposite directions across the two platforms. The coefficient on raw Guba attention is -0.049, whereas that on raw Xueqiu attention is 0.027, with both statistically significant at the 1\% level. The return predictability of raw sentiment is similar across platforms. Both raw Guba and raw Xueqiu sentiment positively and significantly predict next-day returns, with a one-standard-deviation increase predicting 1.3 and 1.6 basis points higher returns, respectively.

Columns (2) and (3) replace the raw measures with their fixed-effect ($FE$), characteristic-explained ($Char$), and residual components and examine their return predictability separately on each platform. On Guba, a one-standard-deviation increase in the FE, characteristic-explained, and residual components of attention predicts 1.7, 4.5, and 2.4 basis points lower next-day returns, respectively. On Xueqiu, characteristic-explained attention predicts 2.4 basis points lower next-day returns, while FE and residual attention positively predict next-day returns by 1.8 and 1.7 basis points, respectively. For sentiment, characteristic-explained sentiment negatively predicts next-day returns on Guba ($-2.0$ basis points) but has little predictive power on Xueqiu. Residual sentiment, in contrast, positively predicts next-day returns on both platforms, by 2.4 basis points on Guba and 2.0 basis points on Xueqiu. The FE sentiment component is insignificant on Guba but positively predicts next-day returns on Xueqiu (1.5 basis points).

As attention and sentiment may contain both common and platform-specific information, examining each platform separately may provide an incomplete picture of their return implications \citep{cookson2024social}. We therefore include the decomposed measures from both platforms jointly in Column (4).

The cross-platform estimates reveal differences that are less apparent when the platforms are examined separately. For attention, the characteristic-explained component has limited next-day return predictability: its coefficient is insignificant on Guba ($-1.8$ basis points) and only marginally positive on Xueqiu ($2.4$ basis points, significant at the 10\% level). In contrast, residual attention remains significantly negative on Guba ($-3.6$ basis points) and positive on Xueqiu ($2.8$ basis points), with both coefficients significant at the 1\% level. The FE component is insignificant on Guba ($-0.9$ basis points) and positive on Xueqiu ($1.9$ basis points, significant at the 5\% level). The attention results therefore provide less evidence of a strong next-day association in the observable-characteristic component than in the residual component.

For sentiment, Column (4) reveals two notable patterns. First, although the model explains only a small fraction of sentiment variation out of sample, the characteristic-explained components have substantially larger standardized return coefficients in absolute value than the residual components: $-9.9$ versus $3.2$ basis points on Guba and $7.6$ versus $1.8$ basis points on Xueqiu. Second, the characteristic-explained sentiment coefficients have opposite signs across platforms ($t=-8.02$ on Guba and $t=7.32$ on Xueqiu), whereas residual sentiment is positively associated with next-day returns on both. The FE sentiment coefficients are much smaller and positive on both platforms ($0.5$ basis points, insignificant, and $1.0$ basis points, significant at the 5\% level). These results show that the strong sentiment--return associations are not confined to unexplained social-media activity: economically large standardized coefficients also arise from the component constructed entirely from observable firm characteristics. Moreover, the opposite signs of that component across platforms point to different characteristic-to-sentiment mappings across investor communities.

\subsection{Return Dynamics}\label{sec:return_dynamics}
To examine whether the next-day return predictability persists over longer horizons, we re-estimate Equation~\ref{eq:return_predictability}, replacing next-day abnormal returns with cumulative abnormal returns (CARs) from day $t+1$ through day $t+h$, for $h=1,\ldots,60$. Figure~\ref{fig:car_social_signals} plots the resulting coefficient estimates.

Figure~\ref{fig:car_social_signals} shows that the cross-platform divergence in characteristic-explained measures persists beyond the next trading day. In Panel~(\subref{fig:CAR_Char_Attention_charonly}), higher characteristic-explained attention on Guba predicts increasingly \textit{negative} CARs, reaching approximately -1.00\% by day 60. In contrast, the Xueqiu characteristic-explained attention coefficients remain close to zero and show no sustained statistically significant association with future returns. 

Panel~(\subref{fig:CAR_Char_Sentiment_charonly}) shows striking cross-platform divergence. Higher characteristic-explained sentiment on Guba predicts negative CARs at shorter horizons but positive CARs at longer horizons. In contrast, higher characteristic-explained sentiment on Xueqiu initially predicts slightly positive CARs, which subsequently turn negative and become increasingly pronounced. These longer-horizon patterns reinforce the contrasting return implications of how different investor communities map observable firm characteristics into sentiment.

Panels~(\subref{fig:CAR_Resid_Attention_charonly}) and~(\subref{fig:CAR_Resid_Sentiment_charonly}) show that the residual components exhibit broadly similar longer-horizon return patterns across the two platforms, although the short-horizon dynamics differ for residual attention. Guba residual attention predicts negative cumulative abnormal returns from the shortest horizon onward. Xueqiu residual attention initially predicts positive cumulative abnormal returns, but the association becomes statistically insignificant at $h=8$ and turns negative from $h=15$ onward. Residual sentiment predicts positive cumulative abnormal returns on both platforms, with substantially larger magnitudes on Guba.

\begin{center}
[Insert Figure~\ref{fig:car_social_signals} About Here]
\end{center}

These CAR patterns show that the associations between decomposed social-media signals and subsequent returns extend to longer horizons. To further characterize these return dynamics, we examine their associations with contemporaneous abnormal returns. Specifically, we re-estimate Equation~\ref{eq:return_predictability}, replacing the dependent variable with same-day abnormal returns ($AR_{i,t}$). Table~\ref{tab:fmb_social_signals_sameday} reports the results. We focus on Column (4), which separates the characteristic-explained components from firm fixed effects, consistent with the specification underlying Figure~\ref{fig:car_social_signals}.

For attention, which captures which stocks investors discuss, the contemporaneous and subsequent return patterns differ across platforms. On Guba, higher characteristic-explained attention is associated with higher same-day abnormal returns (13.6 basis points), followed by increasingly negative CARs, consistent with subsequent reversal. This pattern suggests that the stocks attracting greater characteristic-related attention on Guba tend to experience contemporaneous price appreciation followed by weaker subsequent performance. On Xueqiu, by contrast, higher characteristic-explained attention is associated with lower same-day abnormal returns (-24.6 basis points), while subsequent CARs remain close to zero. These differences suggest that the two investor communities direct attention toward stocks with different contemporaneous price movements. They are also consistent with the differences in platform participation: Guba's predominantly retail discussion environment and Xueqiu's follower-based network with greater participation by sophisticated investors.

For sentiment, which captures how investors evaluate the stocks they discuss, the cross-platform differences are more striking. A one-standard-deviation increase in characteristic-explained sentiment is associated with a 263.2 basis points higher same-day abnormal return on Guba, but a 77.6 basis points lower return on Xueqiu. Thus, more positive sentiment on Guba tends to accompany contemporaneous price increases, whereas more positive sentiment on Xueqiu tends to accompany price declines. Combined with the dynamic CAR patterns, these results suggest short-term reversals on both platforms, followed by longer-horizon return associations that turn in the direction of the contemporaneous price movements. These patterns are consistent with different investor communities placing different weights on observable firm characteristics when evaluating stocks. In particular, Guba's predominantly retail discussions associate more positive characteristic-explained sentiment with stocks experiencing contemporaneous price appreciation and subsequent short-term reversal, whereas Xueqiu's environment associates more positive characteristic-explained sentiment with stocks experiencing contemporaneous price declines and subsequent short-term rebound. At longer horizons, the return associations shift toward continuation of the respective contemporaneous price movements. Together, these findings suggest that the asset-pricing implications of expressed sentiment depend not only on its direction, but also on how different investor communities translate observable firm and market information into sentiment.

\begin{center}
[Insert Table~\ref{tab:fmb_social_signals_sameday} About Here]
\end{center}

\subsection{Robustness and Alternative Explanations}
In this section, we evaluate the robustness of our return-predictability findings and examine several alternative explanations.

\subsubsection{Predictive Content Beyond Characteristic-Based Return Forecasts}\label{sec:return_horse_race}

An alternative explanation is that characteristic-explained attention and sentiment predict returns only because they inherit the direct return-predictive content of the underlying firm characteristics. To examine this, we construct a generic characteristic-based return predictor using Elastic Net. Specifically, at the beginning of each test quarter, we use a rolling four-year window of past data. Within each window, the first 39 months are used for model estimation, and the following 9 months are used for validation and tuning. The selected Elastic Net model is then re-estimated using the full 48-month window and used to generate out-of-sample predicted returns for stocks in the next month. This procedure ensures that the predicted return is available in real time and avoids look-ahead bias. We then include this Elastic Net predicted return as a horse-race control in the Fama--MacBeth regressions. The specification below illustrates the test for a generic characteristic-explained attention or sentiment measure; the table reports the separate and joint specifications. The initial estimation and test date is December 2012. January 2016 is the first test month with the full intended 48-month estimation window. Results are reported in Table~\ref{tab:fmb_social_signals_horserace}.

\begin{equation}
\widehat{R}^{X,EN}_{i,t+1}
=
\widehat{\alpha}_{q(i,t)}
+
\widehat{\mu}_{i,q(i,t)}
+
\widetilde{X}_{i,t}^{\prime}
\widehat{\boldsymbol{\beta}}_{q(i,t)}^{EN},
\label{eq:return_prediction_en}
\end{equation}

\begin{equation}
\widehat{\boldsymbol{\beta}}_q^{EN}
=
\arg\min_{\boldsymbol{\beta}}
\left\{
\sum_{(i,\tau)\in\mathcal{T}^{train}_q}
\left(
\widetilde R_{i,\tau+1}
-
\widetilde X_{i,\tau}^{\prime}\boldsymbol{\beta}
\right)^2
+
\lambda_q
\left[
\rho\|\boldsymbol{\beta}\|_1
+
\frac{1-\rho}{2}\|\boldsymbol{\beta}\|_2^2
\right]
\right\},
\label{eq:return_elasticnet}
\end{equation}

\begin{equation}
\begin{aligned}
AR_{i,t+1}
={}&\alpha_t
+\sum_{p\in\{\mathrm{Guba},\mathrm{Xueqiu}\}}
\Big[
\beta_{1,t}^{p}Attention_{i,t}^{Char,p}
+\beta_{2,t}^{p}Attention_{i,t}^{FE,p}
+\beta_{3,t}^{p}Attention_{i,t}^{Res,p}\\
&+\beta_{4,t}^{p}Sentiment_{i,t}^{Char,p}
+\beta_{5,t}^{p}Sentiment_{i,t}^{FE,p}
+\beta_{6,t}^{p}Sentiment_{i,t}^{Res,p}\\
&+\sum_{\ell=1}^{10}\delta_{\ell,t}^{p}\,
\textit{Attention}_{i,t-\ell}^{p}
+\sum_{\ell=1}^{10}\phi_{\ell,t}^{p}\,
\textit{Sentiment}_{i,t-\ell}^{p}
\Big]\\
&+\gamma_t\widehat{R}^{X,EN}_{i,t+1}
+\boldsymbol{\theta}_t^{\prime}\mathbf{Controls}_{i,t}
+u_{i,t+1}.
\end{aligned}
\label{eq:return_predictability_controls}
\end{equation}

$\widehat{R}^{X,EN}_{i,t+1}$ denotes the out-of-sample predicted raw stock return for firm $i$ on trading day $t+1$, constructed using the 415 firm characteristics and estimated firm fixed effects. The subscript $q(i,t)$ indexes the monthly rolling estimation window used to generate the prediction for firm $i$ on day $t$. The terms $\widehat{\alpha}_{q}$ and $\widehat{\mu}_{i,q}$ represent the estimated intercept and firm fixed effect, respectively, while $\widetilde{X}_{i,t}$ denotes the vector of firm characteristics adjusted for fixed effects. The coefficient vector $\widehat{\boldsymbol{\beta}}_{q}^{EN}$ is estimated using Elastic Net regression, where $\widetilde{R}_{i,\tau+1}$ and $\widetilde{X}_{i,\tau}$ denote stock returns and firm characteristics residualized with respect to firm and date fixed effects in the estimation sample. The set $\mathcal{T}^{train}_q$ denotes the training observations in rolling window $q$, while $\lambda_q$ controls the overall regularization strength and $\rho$ determines the relative weight of the $L_1$ and $L_2$ penalties. The final out-of-sample prediction combines the estimated intercept, firm fixed effect, and characteristic-based fitted value, excluding date fixed effects.

\begin{center}
[Insert Table~\ref{tab:fmb_social_signals_horserace} About Here]
\end{center}

Column (4) of Table~\ref{tab:fmb_social_signals_horserace} reveals distinct return associations across the two platforms, even after controlling for the characteristic-based return forecast. For attention, the characteristic-explained component has limited return predictability on Guba ($-0.6$ basis points, insignificant), while it positively predicts next-day returns on Xueqiu ($2.1$ basis points, significant at the 10\% level). The FE-explained attention component is insignificant on Guba but positively associated with subsequent returns on Xueqiu ($1.9$ basis points, significant at the 5\% level). Residual attention remains negatively predictive on Guba ($-3.6$ basis points) but positively predictive on Xueqiu ($1.9$ basis points), both statistically significant at the 1\% level. Residual sentiment is also positively associated with subsequent returns on both platforms ($2.5$ and $1.8$ basis points, respectively).

For sentiment, Column (4) reveals that the characteristic-explained components remain strongly predictive of subsequent returns, with coefficients of $-6.9$ basis points on Guba and $5.3$ basis points on Xueqiu, both statistically significant at the 1\% level, whereas the FE-explained sentiment components are statistically insignificant on both platforms. The characteristic-explained sentiment coefficients thus exhibit opposite signs across platforms, while residual sentiment remains positively associated with subsequent returns on both. Notably, these relationships persist even after controlling for an out-of-sample return forecast constructed from the same 415 firm characteristics. This suggests that the characteristic-explained components of social-media signals, particularly sentiment, capture incremental return-relevant information beyond the direct predictive content of firm characteristics for future returns. Such information may reflect how investors on different platforms interpret and respond to the same underlying firm fundamentals, rather than merely reproducing the expected-return signals embedded in those characteristics.

\subsubsection{Alternative Decomposition Models}\label{sec:nonlinear_horse_race}

As a robustness exercise, we replace the baseline Elastic Net decomposition with alternative linear and nonlinear models. For each platform $p$, we estimate the mapping from fixed-effect-adjusted firm characteristics to the attention or sentiment measure:

\begin{align}
Y_{i,t}^{\,\mathrm{FE,ML},p}&=\widehat{\mu}_{t}^{\,p}+\widehat{\alpha}_{i,t}^{\,p},\\
Y_{i,t}^{\,\mathrm{Char,ML},p}&=\widehat{f}_{t}^{\,p}\!\left(\widetilde{\boldsymbol{X}}_{i,t}\right),\\
Y_{i,t}^{\,\mathrm{Res,ML},p}&=Y_{i,t}^{\,p}-\widehat{\mu}_{t}^{\,p}-\widehat{\alpha}_{i,t}^{\,p}-\widehat{f}_{t}^{\,p}\!\left(\widetilde{\boldsymbol{X}}_{i,t}\right).
\end{align}

where $\widehat{\mu}_{t}^{\,p}$ and $\widehat{\alpha}_{i,t}^{\,p}$ are the intercept and firm fixed effect estimated from the rolling estimation sample, $\widetilde{\boldsymbol{X}}_{i,t}$ denotes the fixed-effect-adjusted firm characteristics, and $\widehat{f}_{t}^{\,p}(\cdot)$ is the linear or nonlinear model estimated using information available prior to the test period. As in the baseline decomposition, the fitted value does not include a test-date fixed effect for the dependent variable, as the out-of-sample prediction is constructed without using contemporaneous realizations of attention or sentiment.

We examine the return-predictive content of the three components using:

\begin{equation}
\begin{aligned}
AR_{i,t+1}={}&\alpha_t+\sum_p\Big[
\beta_{1,t}^{p}Attention_{i,t}^{\,\mathrm{FE,ML},p}
+\beta_{2,t}^{p}Attention_{i,t}^{\,\mathrm{Char,ML},p}
+\beta_{3,t}^{p}Attention_{i,t}^{\,\mathrm{Res,ML},p}\\
&+\beta_{4,t}^{p}Sentiment_{i,t}^{\,\mathrm{FE,ML},p}
+\beta_{5,t}^{p}Sentiment_{i,t}^{\,\mathrm{Char,ML},p}
+\beta_{6,t}^{p}Sentiment_{i,t}^{\,\mathrm{Res,ML},p}\\
&+\sum_{\ell=1}^{10}\delta_{\ell,t}^{p}\,\textit{Attention}_{i,t-\ell}^{p}
+\sum_{\ell=1}^{10}\phi_{\ell,t}^{p}\,\textit{Sentiment}_{i,t-\ell}^{p}
\Big]+e_{i,t+1}.
\end{aligned}
\end{equation}

This exercise evaluates whether the return-predictive content documented in the baseline analysis depends on the particular choice of decomposition model. Similar return-predictive patterns across the linear and nonlinear specifications would indicate that the results capture a broader alignment between firm characteristics and attention and sentiment rather than an artifact of a specific functional form. Unlike the main specification, we restrict the sample to observations with a complete 48-month estimation window. All five specifications use a common sample beginning in January 2016, with non-missing components for both Guba and Xueqiu attention and sentiment.  The results are reported in Table~\ref{tab:horse_race_social_models}.

\begin{center}
[Insert Table~\ref{tab:horse_race_social_models} About Here]
\end{center}

Table~\ref{tab:horse_race_social_models} shows that the opposing return associations of the characteristic-explained components persist across the five decomposition models. For attention, the Guba coefficients range from $-7.0$ to $-1.3$ basis points, while the Xueqiu coefficients range from $1.3$ to $4.6$ basis points, although their magnitudes and statistical significance vary across models. The pattern is more robust for sentiment: the Guba coefficients range from $-10.2$ to $-6.6$ basis points and the Xueqiu coefficients from $2.0$ to $7.6$ basis points, with all estimates statistically significant at the 5\% level or better. The residual components also exhibit consistent return-predictive patterns across models. Residual attention negatively predicts subsequent returns for Guba and positively predicts subsequent returns for Xueqiu, while residual sentiment positively predicts subsequent returns on both platforms. All residual coefficients are statistically significant at the 1\% level.

The fixed-effect components exhibit relatively consistent positive return associations for Xueqiu attention and sentiment, whereas the corresponding Guba coefficients are less robust across models. Moreover, the average daily cross-sectional $R^2$ is similar across the five specifications, ranging from 0.145 to 0.147, with no systematic improvement from using more flexible nonlinear models. Overall, the evidence supports the robustness of the cross-platform contrasts in the characteristic-explained components, particularly for sentiment, as well as the return-predictive relationships of the residual components.

\subsubsection{Residual Components and Contemporaneous Market Reaction}

Another way to assess the economic content of the residual components is to examine whether they are related to contemporaneous market conditions. If residual attention captures abnormal discussion intensity beyond that predicted by firm characteristics, it should vary with same-day price movements, trading activity, and volatility. Similarly, if residual sentiment captures abnormal directional tone, it should be positively associated with contemporaneous stock returns. These tests do not establish the direction of causality between market activity and online discussion, but they help characterize the type of market activity reflected in the residual components.

\begin{equation}
\mathrm{Attention}_{i,t}^{\mathrm{Res},p}
=
\alpha_i+\delta_t
+\beta_1 |AR_{i,t}|
+\beta_2 \mathrm{Turnover}_{i,t}
+\beta_3 \mathrm{Volatility}_{i,t}
+\boldsymbol{\theta}'\mathbf{Controls}_{i,t}
+\varepsilon_{i,t}.
\end{equation}

The specifications include firm and date fixed effects, and the platform-specific lag controls reported in Table~\ref{tab:residual_contemporaneous_reaction}. All continuous variables are standardized within date, and standard errors are two-way clustered by stock and date.

\begin{center}
[Insert Table~\ref{tab:residual_contemporaneous_reaction} About Here]
\end{center}
Table~\ref{tab:residual_contemporaneous_reaction} reports the results. Residual attention is positively associated with the magnitude of contemporaneous price movements on both platforms. A one-standard-deviation increase in absolute abnormal returns is associated with a 0.054-standard-deviation increase in Guba residual attention and a 0.075-standard-deviation increase in Xueqiu residual attention. In contrast, residual attention is negatively associated with Parkinson volatility on both platforms, with coefficients of $-0.014$ for Guba and $-0.027$ for Xueqiu. These findings suggest that residual attention is more closely associated with large market-adjusted price movements than with intraday high--low price variation, conditional on other market conditions.

Conditional on price movements and volatility, turnover is negatively associated with residual attention on both platforms. The coefficient is larger in magnitude for Guba ($-0.252$) than for Xueqiu ($-0.169$). Thus, higher residual attention is associated with larger absolute abnormal returns but lower contemporaneous trading turnover, after accounting for other market conditions and fixed effects. This suggests that unusually high social-media attention does not necessarily coincide with greater trading activity.

Residual sentiment shows a different pattern. Contemporaneous abnormal returns are positively associated with residual sentiment on both platforms, with coefficients of 0.016 for Guba and 0.017 for Xueqiu. Thus, stocks with higher contemporaneous abnormal returns are associated with more positive discussion than predicted by firm characteristics. This result is consistent with the residual-sentiment component capturing directional variation in contemporaneous online discussion beyond that explained by observable firm characteristics.

\section{Economic Interpretation}\label{sec:economic_interpretation}
This section examines the economic interpretation of the cross-platform differences in characteristic-explained attention and sentiment and their return implications. We show that different firm-characteristic groups contribute differently to attention and sentiment across Guba and Xueqiu and account for their divergent return predictability. In addition, the cross-platform divergence cannot be explained simply by opposite responses to recent stock returns or by persistent firm-level differences.

\subsection{Cross-Platform Differences} \label{sec:charact_cross_platform_differences}

To understand the divergent return predictability of characteristic-explained attention and sentiment across Guba and Xueqiu, we first examine how different groups of firm characteristics contribute to the cross-platform difference in the characteristic-explained component.

We re-estimate the Elastic Net models for Guba and Xueqiu on an identical sample, using the same transformed predictors and outcomes and common hyperparameters across the two platforms. This keeps the sample, variable transformations, and model tuning fixed across platforms, so that the comparison isolates differences in the estimated mappings from firm characteristics into attention and sentiment.

For each characteristic $j$, we define its contribution to the cross-platform characteristic-explained difference as:
\begin{equation}
\Delta Char_{i,t}^{j}
=
X_{i,t}^{j}
\left(
\widehat{\beta}_{j}^{Xueqiu}
-
\widehat{\beta}_{j}^{Guba}
\right).
\end{equation}

where $X_{i,t}^{j}$ denotes the transformed predictor used in the estimation in Equation~\ref{eq:signal_mapping}. We then aggregate these contributions within the six characteristic groups of \cite{hou2017replicating}: Intangibles, Investment, Momentum, Profitability, Trading Frictions, and Value,

\begin{equation}
\Delta Char_{i,t}^{g} = \sum_{j\in g} X_{i,t}^{j} \left( \widehat{\beta}_{j}^{Xueqiu} - \widehat{\beta}_{j}^{Guba} \right).
\end{equation}

The six group contributions therefore reconstruct the difference between the characteristic-explained components, but not the difference in the full fitted values, which also include differences in the fitted intercepts and firm fixed effects. Thus, $\Delta Char_{i,t}^{g}$ measures the contribution of characteristic group $g$ to the difference between the Xueqiu and Guba characteristic-explained measures for a given stock-day. The cross-sectional dispersion of $\Delta Char_{i,t}^{g}$ indicates the extent to which each characteristic group contributes to differences in the relative rankings of stocks across the two platforms. $X$ denotes the transformed predictor used in estimation \ref{eq:signal_mapping}.

\begin{equation}
\sum_g \Delta Char_{i,t}^{g} = \widehat{Char}_{i,t}^{Xueqiu} - \widehat{Char}_{i,t}^{Guba}.
\end{equation}

\begin{figure}
\centering
\captionsetup{}
\caption{Characteristic Contributions to Cross-Platform Differences in Attention and Sentiment}
\caption*{\footnotesize
Notes: This figure decomposes cross-platform differences in the characteristic-explained components of attention and sentiment into contributions from six groups of firm characteristics. Following \citet{hou2017replicating}, we group the characteristics into intangibles, investment, momentum, profitability, trading frictions, and value. For firm $i$ on trading day $t$, the contribution of group $g$ is
$\Delta Char_{i,t}^{g}=\sum_{j\in g}X_{i,t}^{j}\bigl(\widehat{\beta}_{j}^{\mathrm{Xueqiu}}-\widehat{\beta}_{j}^{\mathrm{Guba}}\bigr)$,
where $X_{i,t}^{j}$ denotes the transformed characteristic used in estimation and $\widehat{\beta}_{j}^{p}$ is its estimated Elastic Net coefficient on platform $p$. The platform-specific models use a common sample, variable transformations, and hyperparameters. Positive values indicate a larger contribution on Xueqiu than on Guba; negative values indicate the reverse. The six group contributions sum to the cross-platform difference in the characteristic-explained component, excluding fitted intercepts and firm fixed effects. Subfigures (a) and (b) report results for attention and sentiment, respectively. Each box plot summarizes group contributions pooled across firms and trading days. The center line of each box represents the median, the lower and upper edges correspond to the 25th and 75th percentiles, and the whiskers extend to the 5th and 95th percentiles.}
\vspace{10pt}
\begin{subfigure}[t]{0.48\textwidth}
    \centering
    \includegraphics[width=\textwidth]{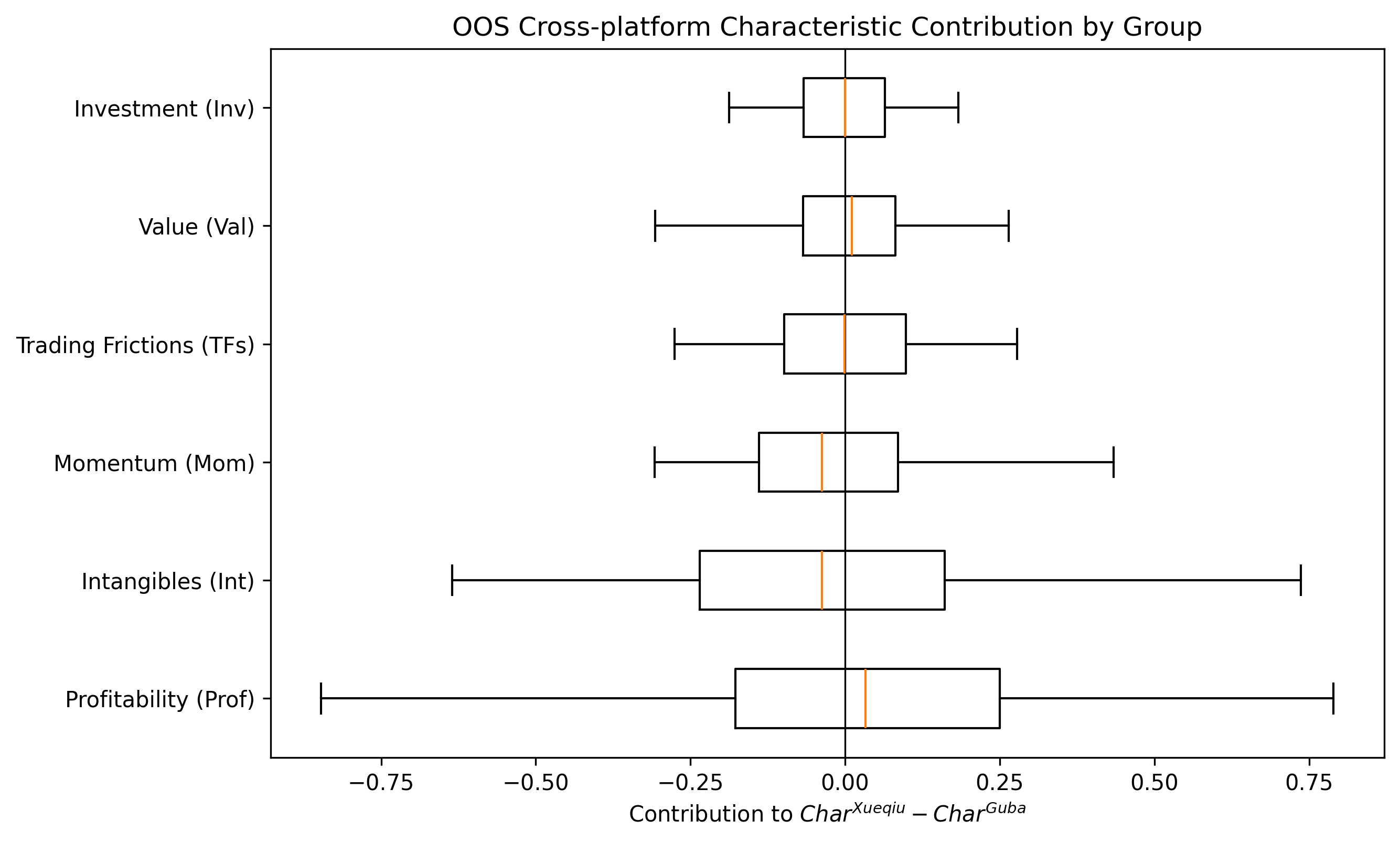}
    \caption{Attention}
    \label{fig:char_contribution_attention}
\end{subfigure}
\hfill
\begin{subfigure}[t]{0.48\textwidth}
    \centering
    \includegraphics[width=\textwidth]{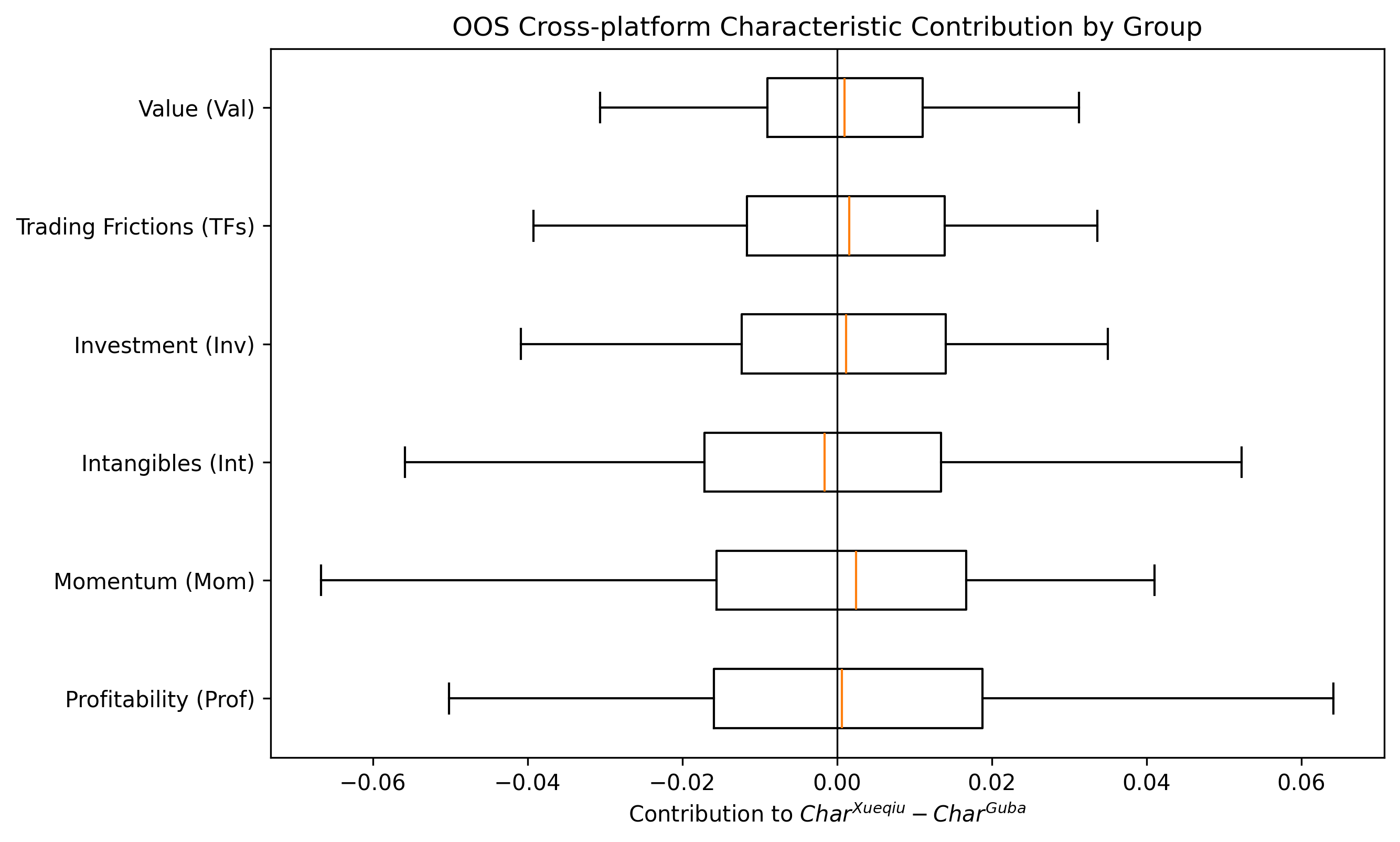}
    \caption{Sentiment}
    \label{fig:char_contribution_sentiment}
\end{subfigure}

\label{fig:group_contribution_difference}
\end{figure}

\begin{center}
[Insert Figure~\ref{fig:group_contribution_difference} About Here]
\end{center}

Figure \ref{fig:group_contribution_difference} reports the distributions of the out-of-sample group-level contributions to cross-platform differences in the characteristic-explained components. For attention, profitability and intangibles exhibit the greatest dispersion, followed by momentum, whereas investment, value, and trading frictions are more tightly concentrated around zero. Despite these relatively small differences in their medians, profitability and intangibles exhibit substantial heterogeneity across stock-days, with contributions extending in both positive and negative directions. For sentiment, profitability also exhibits the greatest dispersion in cross-platform contributions, followed by momentum and intangibles. Investment and trading frictions display more moderate dispersion, while value is the most tightly concentrated group. However, because group contributions may covary or offset one another, the dispersion of an individual group's contributions does not directly measure its share of the variance of the total cross-platform difference. We next examine whether these group-level contributions are associated with differences in the return predictability of attention and sentiment across the two platforms.

\subsection{Characteristic Groups and Returns}\label{sec:charact_return_predictability}

The preceding analysis identifies which characteristic groups contribute most to differences in characteristic-explained attention and sentiment across Guba and Xueqiu. We now examine which characteristic groups account for the divergent return predictability of these measures across the two platforms. To do so, we decompose the characteristic-explained component of each fitted attention and sentiment measure into the same six characteristic groups: Intangibles, Investment, Momentum, Profitability, Trading Frictions, and Value. We retain the coefficients from the full 415-characteristic Elastic Net model and assign each characteristic's fitted contribution to its corresponding group, so that the six group components add up exactly to the characteristic-explained component of the fitted measure.

For each return horizon from 1 to 60 trading days, we regress CARs on the group-specific components of attention and sentiment from both platforms. The regressions also include the corresponding fixed-effect and residual components and the lagged social-media controls from our baseline specification. We report Fama--MacBeth average coefficients scaled to represent the change in CARs associated with a one-standard-deviation increase in each group component. Appendix Section~\ref{app:characteristic_components} provides details on the implementation and regression specification.

\begin{center}
[Insert Figure~\ref{fig:decomposed_char_CAR} About Here]
\end{center}

Figure~\ref{fig:decomposed_char_CAR} reveals substantial heterogeneity across characteristic groups in the return predictability of attention. On Guba, profitability-related attention exhibits by far the largest negative coefficients, with the magnitude increasing substantially over longer horizons and reaching approximately -1.5 percentage points by day 60. Intangibles-, investment-, and trading-friction-related attention also exhibit negative associations with subsequent returns, although their magnitudes are considerably smaller. In contrast, momentum-related attention is positively associated with future returns, while the value component exhibits relatively small coefficients. On Xueqiu, intangibles-related attention displays the strongest negative association, followed by momentum- and value-related attention. Profitability-related attention also exhibits negative coefficients, but with substantially smaller magnitudes than on Guba. Investment-related attention remains close to zero or slightly positive. Thus, the negative return predictability associated with Guba attention is particularly concentrated in its profitability-related component, whereas the negative group-level associations on Xueqiu are distributed across several characteristic dimensions, especially intangibles, momentum, and value.

The cross-platform differences are also pronounced for sentiment. On Guba, investment-related sentiment exhibits persistently negative coefficients, while intangibles-, trading-friction-, and value-related sentiment show increasingly positive associations with subsequent returns. Profitability-related sentiment initially exhibits negative coefficients but gradually turns positive over longer horizons, indicating that its association varies with the return horizon. On Xueqiu, the patterns differ substantially. Value-related sentiment exhibits the strongest negative association with future returns, with the coefficient becoming increasingly negative over longer horizons. In contrast, momentum-related sentiment displays a pronounced positive association, while investment-related sentiment also exhibits positive coefficients. Profitability-related sentiment is positively associated with returns over intermediate horizons, but its coefficients decline toward zero at longer horizons. Intangibles-related sentiment exhibits modest negative coefficients, whereas the trading-friction component remains relatively close to zero.

Overall, these results reveal substantial heterogeneity in the return associations of characteristic-explained social-media signals across firm-characteristic groups and investor communities. Importantly, even the same characteristic group can exhibit opposite return associations across communities, highlighting how the asset-pricing implications of social-media signals depend on how different investor communities map firm characteristics into attention and sentiment.

\subsection{Alternative Explanations}
\subsubsection{Recent Stock Performance}\label{sec:past_returns}

One possible explanation for the divergent return dynamics across Guba and Xueqiu is that attention and sentiment on the two platforms respond differently to recent stock returns. For example, differences in subsequent return patterns could reflect different sensitivities of attention and expressed sentiment to recent price appreciation. We examine this possibility by relating each decomposed attention or sentiment measure on day $t$ to abnormal returns over the preceding 20 trading days.

\begin{figure}
\centering
\captionsetup{}
\caption{Lagged Stock Returns and Decomposed Attention and Sentiment}
\caption*{\footnotesize
Notes: This figure examines how decomposed attention and sentiment relate to lagged stock returns and whether these associations differ between Guba and Xueqiu. For each platform, we regress each attention or sentiment component measured on trading day $t$ on the stock's daily abnormal returns over the preceding 20 trading days, including all 20 lags jointly. Each point reports the estimated coefficient on the abnormal return from trading day $t-k$, where $k=1,\ldots,20$. Positive (negative) coefficients indicate that higher abnormal returns $k$ trading days earlier are associated with higher (lower) values of the corresponding component on day $t$, holding returns at the other lags fixed. Subfigures (a) and (b) report results for characteristic-explained attention and sentiment, respectively, while subfigures (c) and (d) report results for the corresponding residual components.
}
    \label{fig:lag}

\vspace{10pt}
\begin{subfigure}[t]{0.45\textwidth}
    \centering
    \includegraphics[width=\textwidth]{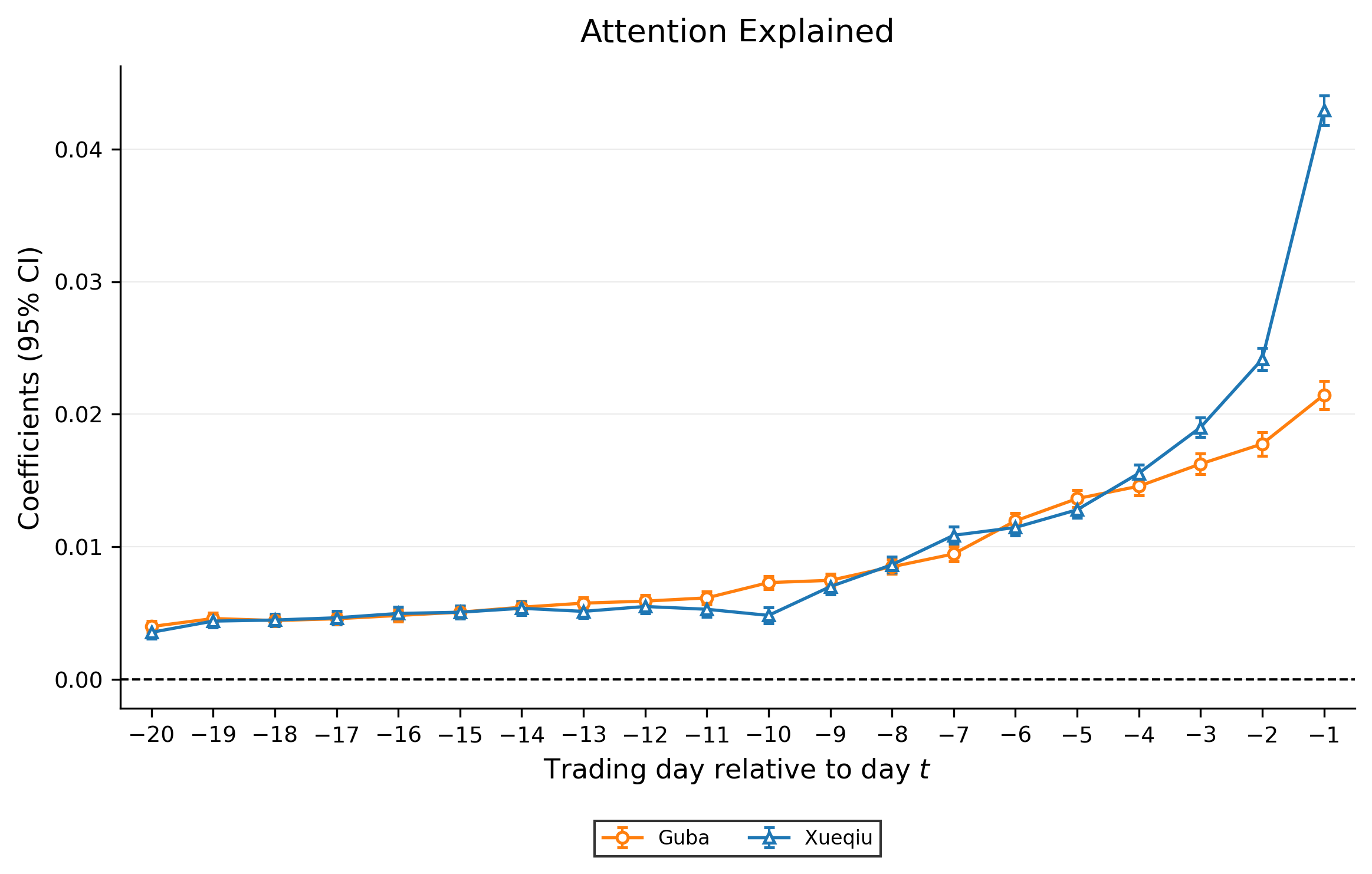}
    \caption{Char.-explained Attention}
    \label{fig:Lagged_Char_Attention}
\end{subfigure}
\hfill
\begin{subfigure}[t]{0.45\textwidth}
    \centering
    \includegraphics[width=\textwidth]{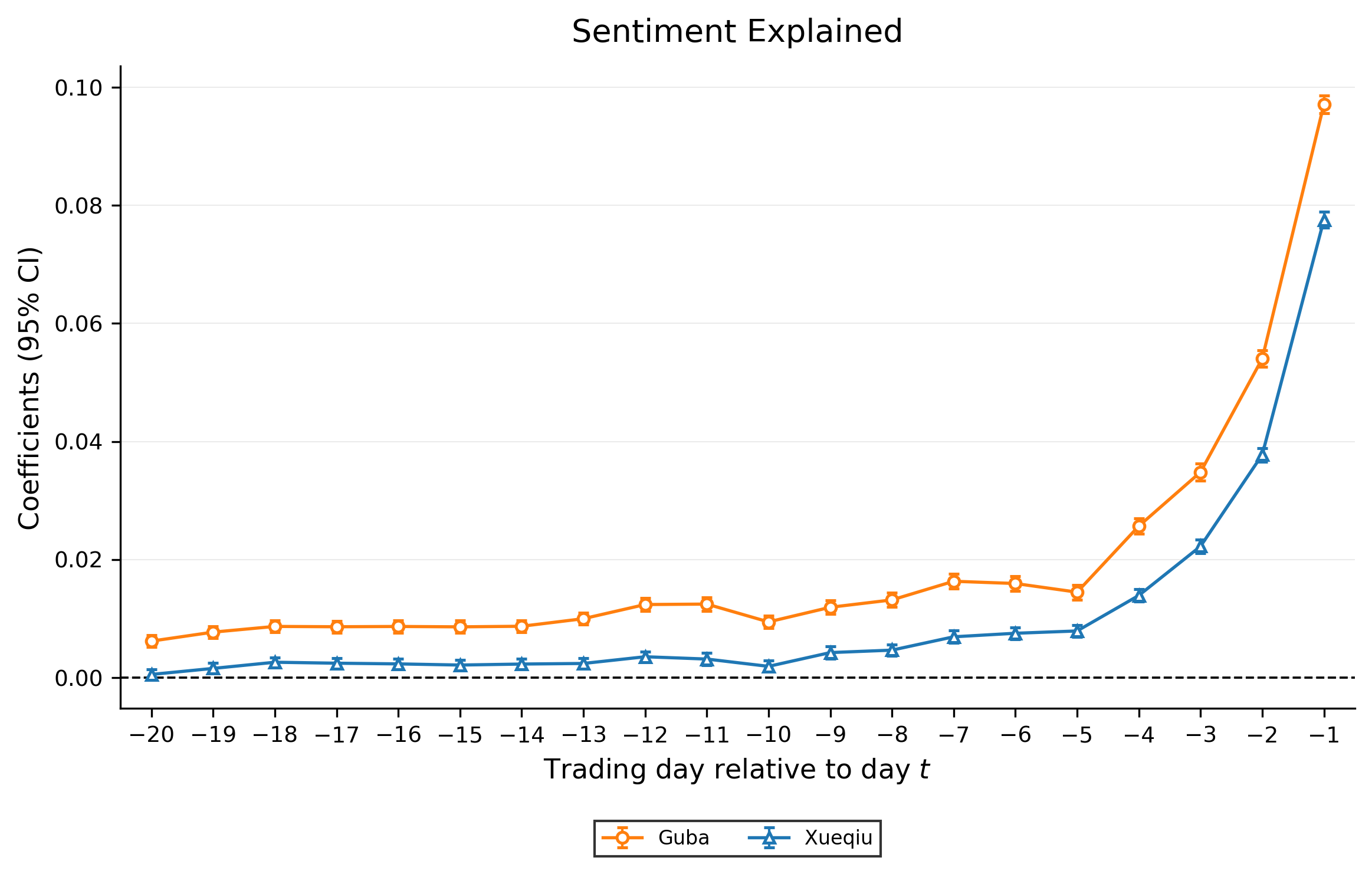}
    \caption{Char.-explained Sentiment}
    \label{fig:Lagged_Char_Sentiment}
\end{subfigure}
\vspace{10pt}
\begin{subfigure}[t]{0.45\textwidth}
    \centering
    \includegraphics[width=\textwidth]{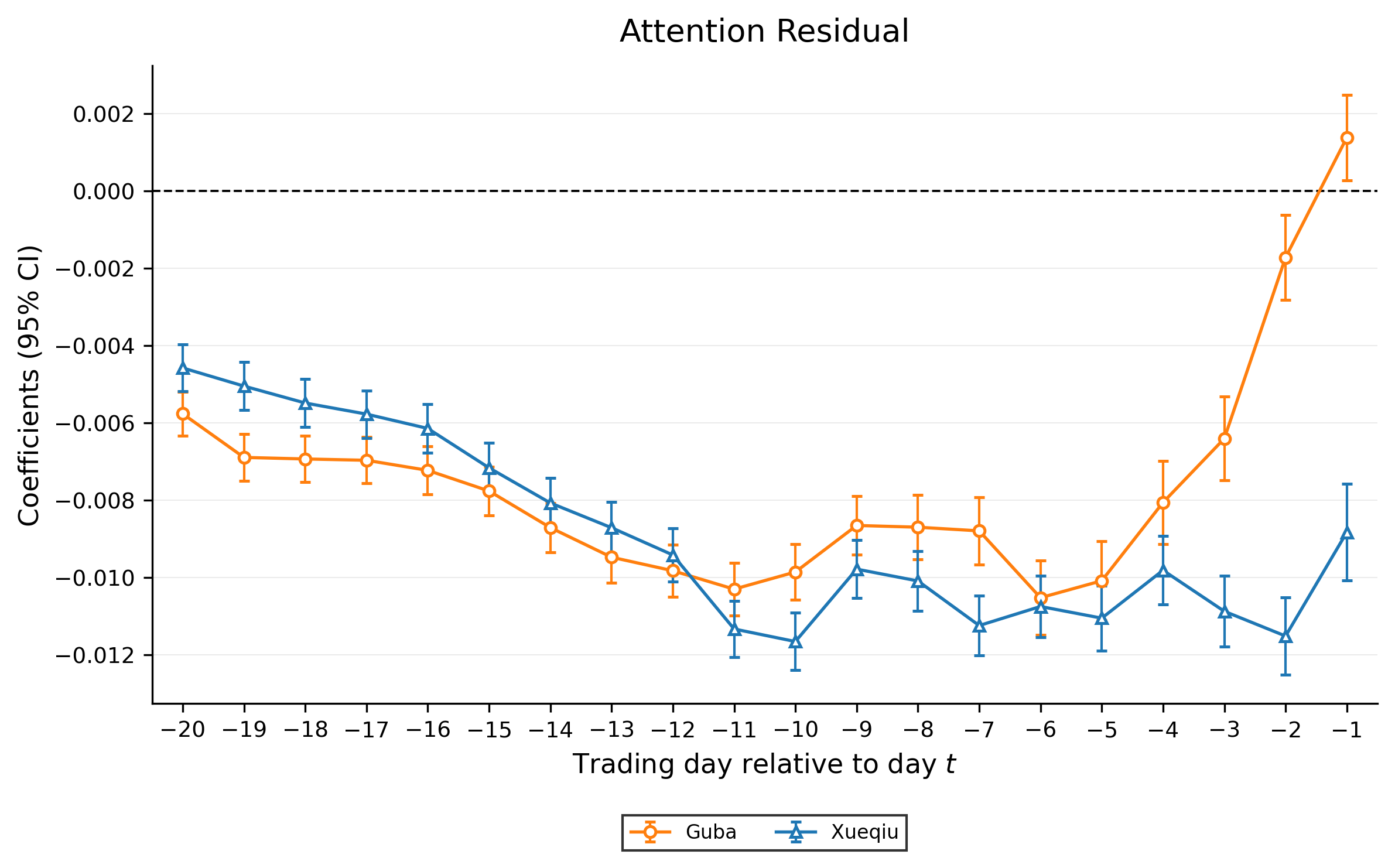}
    \caption{Residual Attention}
    \label{fig:Lagged_Resid_Attention}
\end{subfigure}
\hfill
\begin{subfigure}[t]{0.45\textwidth}
    \centering
    \includegraphics[width=\textwidth]{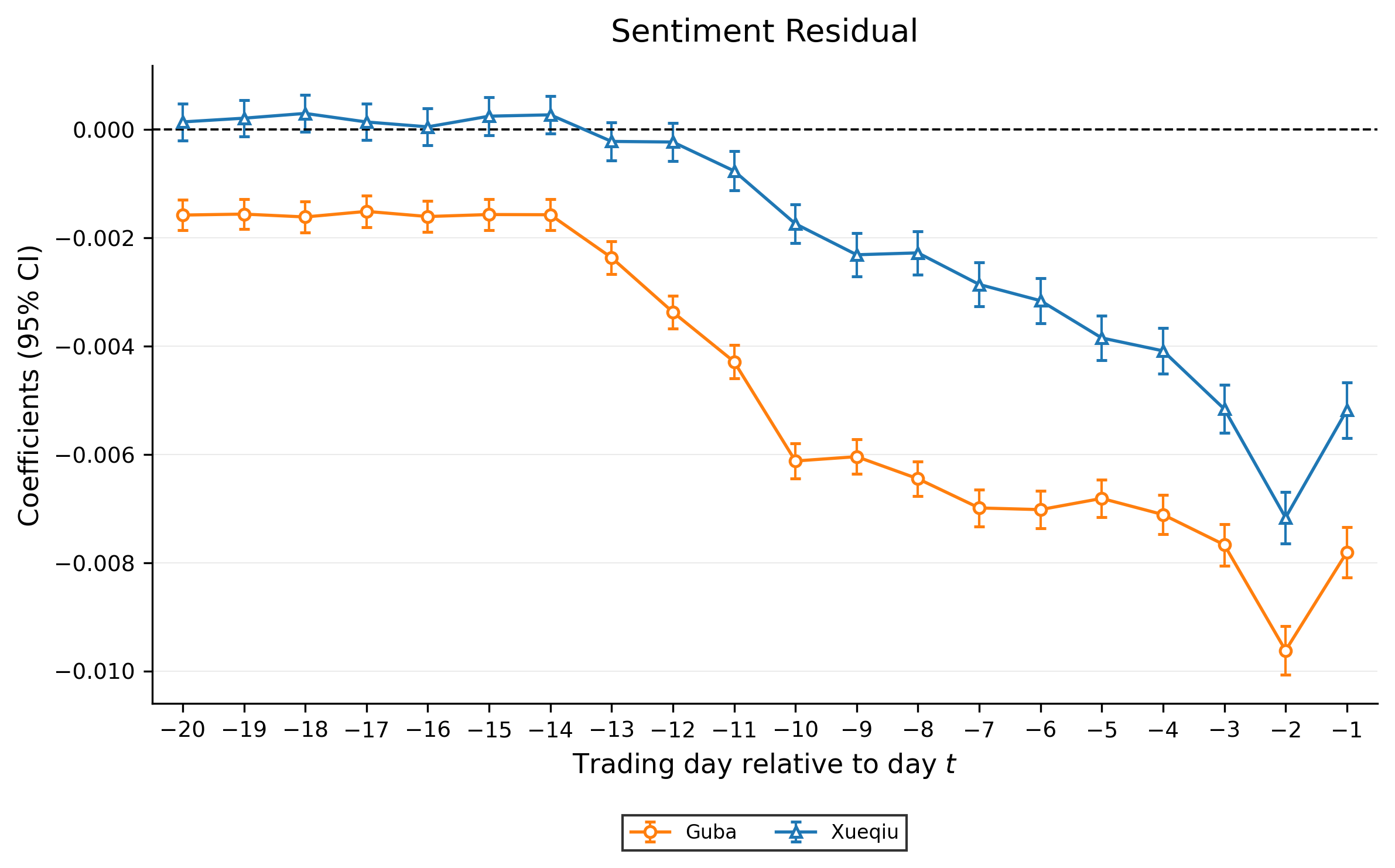}
    \caption{Residual Sentiment}
    \label{fig:Lagged_Resid_Sentiment}
\end{subfigure}

\end{figure}

\begin{center}
[Insert Figure~\ref{fig:lag} About Here]
\end{center}

Figure~\ref{fig:lag} shows that characteristic-explained attention and sentiment are positively associated with prior abnormal returns on both Guba and Xueqiu, with the associations generally becoming stronger as day $t$ approaches. Thus, the contrasting subsequent return trajectories documented in Section~\ref{sec:return_dynamics} coexist with a common positive association between characteristic-explained signals and prior stock performance on both platforms. This evidence weakens an explanation based solely on the two platforms responding in opposite directions to past returns, while leaving open differences in the magnitude, timing, or functional form of those responses.

\section{Conclusion}\label{sec:conclusion}

This paper examines how firm and market information are reflected in investor attention and sentiment and how the resulting social-media signals relate to subsequent stock returns. Using Guba and Xueqiu, two investor communities with distinct user bases and platform architectures but discussing the same equity market, we compare how a common set of firm characteristics maps into attention and sentiment across the two communities and whether these mappings carry different return implications.

Our evidence connects the return-predictive content of social-media measures to the firm information embedded in them. Attention is substantially more predictable from observed characteristics, yet its fitted component adds little to the characteristic-based return forecast in joint regressions. The smaller characteristic-explained component of sentiment retains opposite conditional return associations across communities. These differences can be traced to economically meaningful dimensions of firm information: in particular, profitability- and investment-related sentiment predicts lower subsequent returns on Guba but higher subsequent returns on Xueqiu. These patterns are not explained simply by opposite responses to recent stock returns or by persistent differences across firms. 

Our findings highlight the importance of looking beyond the aggregate level of social-media signals when interpreting their asset-pricing content. Similar measured social signals can reflect different combinations of observable firm information across investor communities and, in turn, carry different implications for subsequent returns. Social media therefore offers more than another source of return predictors: it provides a large-scale record of how firm information is reflected in the collective attention and expressed views of different investor communities. The predictive content of investor social signals depends not only on the level of attention or the direction of sentiment, but also on the firm information reflected in these signals and how different investor communities interpret that information.

\newpage
\singlespacing
\bibliography{reference}
\bibliographystyle{apalike}

\newpage
\section*{Figures \& Tables}

\clearpage

\clearpage


\clearpage

\begin{figure}
\centering
\captionsetup{}
    \caption{Cumulative Abnormal Returns associated with Attention and Sentiment}
\caption*{\footnotesize
Notes: This figure reports Fama--MacBeth coefficients relating the decomposed attention and sentiment measures on day $t$ to cumulative abnormal returns (CARs) from day $t+1$ through day $t+h$, for horizons $h=1,\ldots,60$. The fixed-effect, characteristic-explained, and residual components from Guba and Xueqiu enter each regression jointly, together with the lagged controls in Table~\ref{tab:fmb_social_signals}. Each dot in the subfigure represents the time-series average of the daily cross-sectional coefficients for the corresponding component. All components are standardized within each trading day, so the coefficients measure the CAR difference associated with a one-standard-deviation increase in the respective component. The horizontal axis indicates the return horizon $h$, and error bars show 90\% confidence intervals. Subfigures (a) and (b) report results for characteristic-explained attention and sentiment, respectively, while subfigures (c) and (d) report results for their residual components. Blue denotes Xueqiu, and orange denotes Guba. The fixed-effect components of attention and sentiment are reported separately in Figure~\ref{app:car_social_signals_fe}.
}
\label{fig:car_social_signals}
\vspace{10pt}
\begin{subfigure}[t]{0.49\textwidth}
    \centering
    \includegraphics[width=\textwidth]{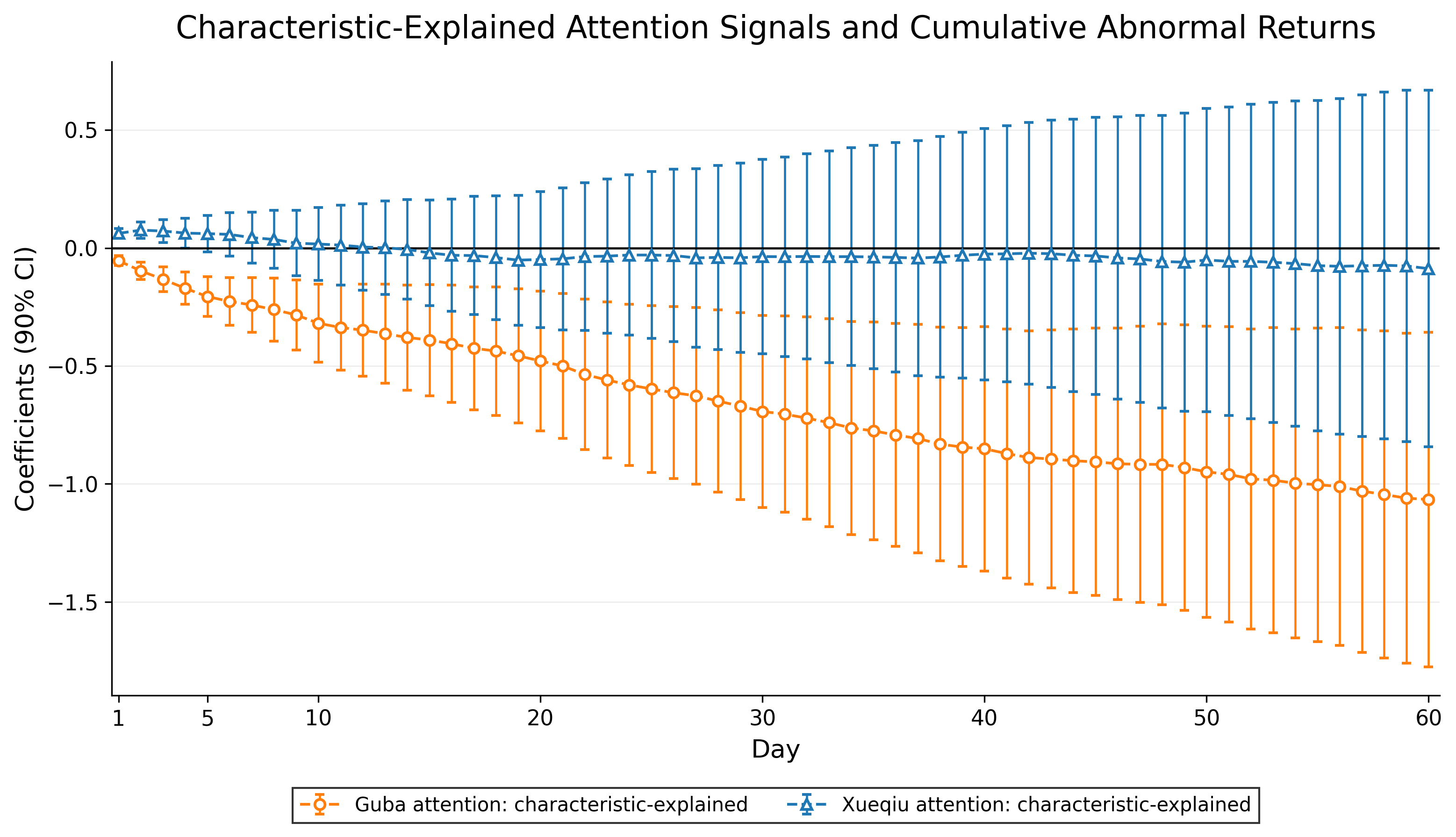}
    \caption{Char.-explained Attention}
    \label{fig:CAR_Char_Attention_charonly}
\end{subfigure}
\begin{subfigure}[t]{0.49\textwidth}
    \centering
    \includegraphics[width=\textwidth]{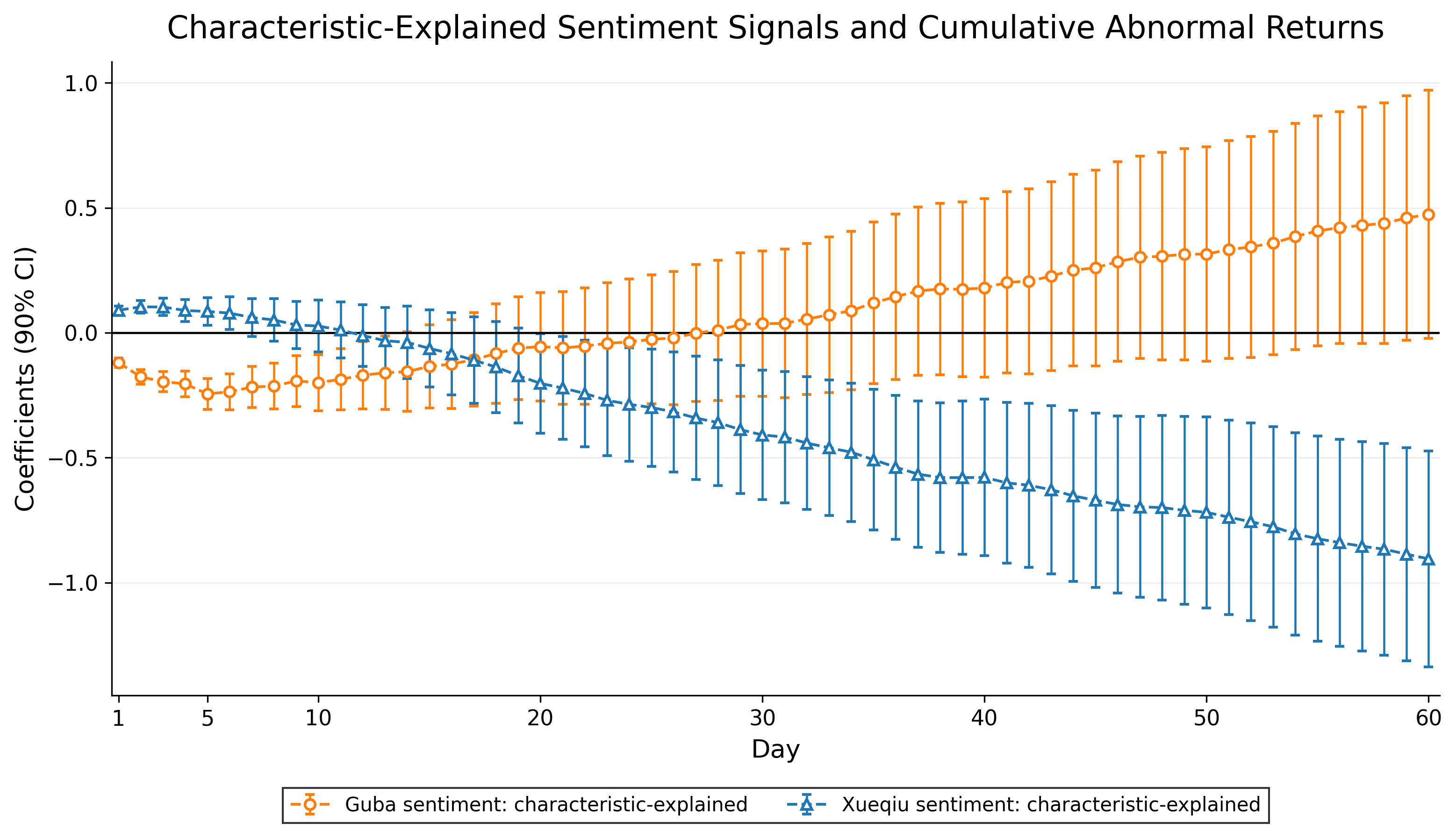}
    \caption{Char.-explained Sentiment}
    \label{fig:CAR_Char_Sentiment_charonly}
\end{subfigure}

\begin{subfigure}[t]{0.49\textwidth}
    \centering
    \includegraphics[width=\textwidth]{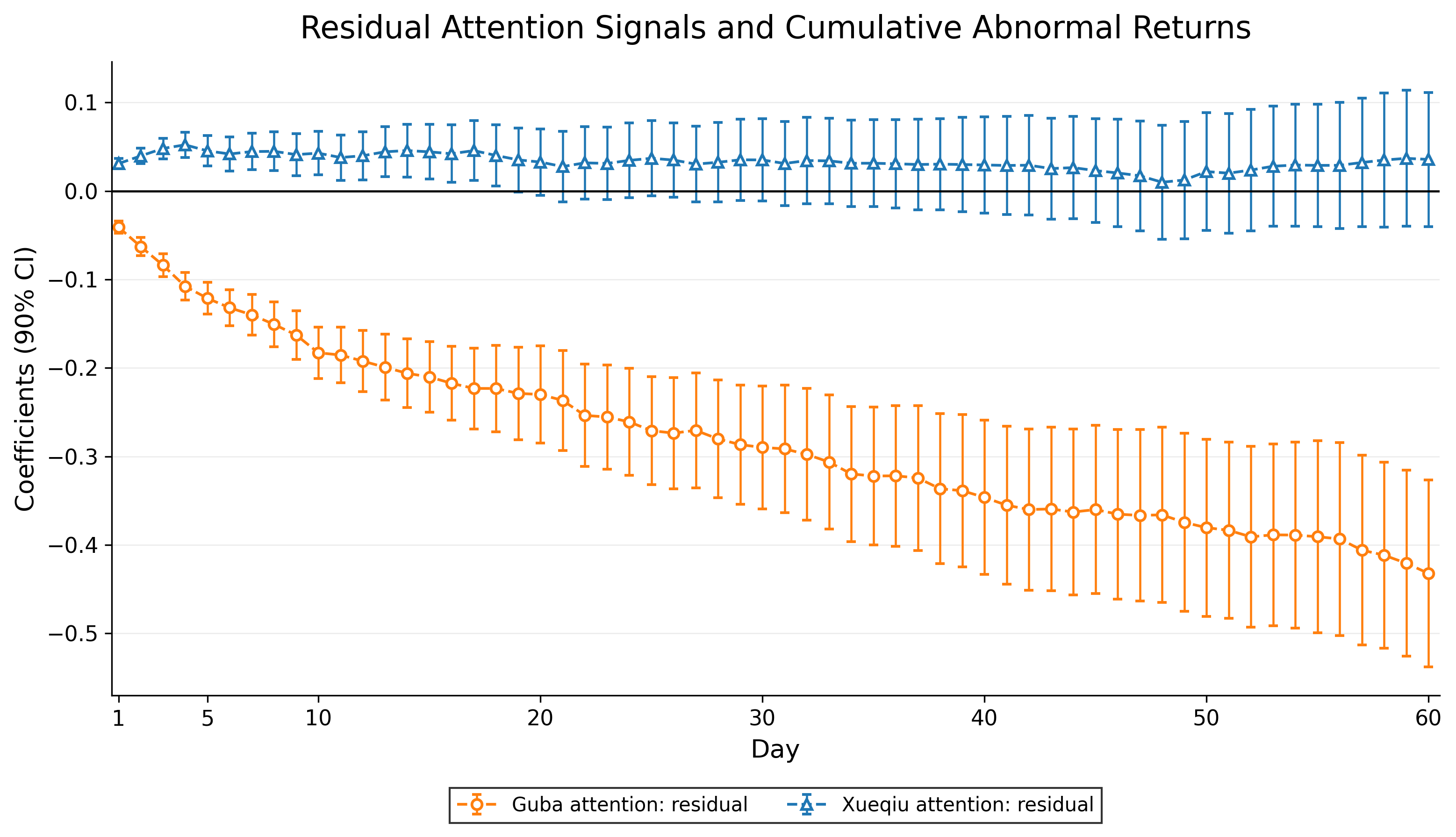}
    \caption{Residual Attention}
    \label{fig:CAR_Resid_Attention_charonly}
\end{subfigure}
\begin{subfigure}[t]{0.49\textwidth}
    \centering
    \includegraphics[width=\textwidth]{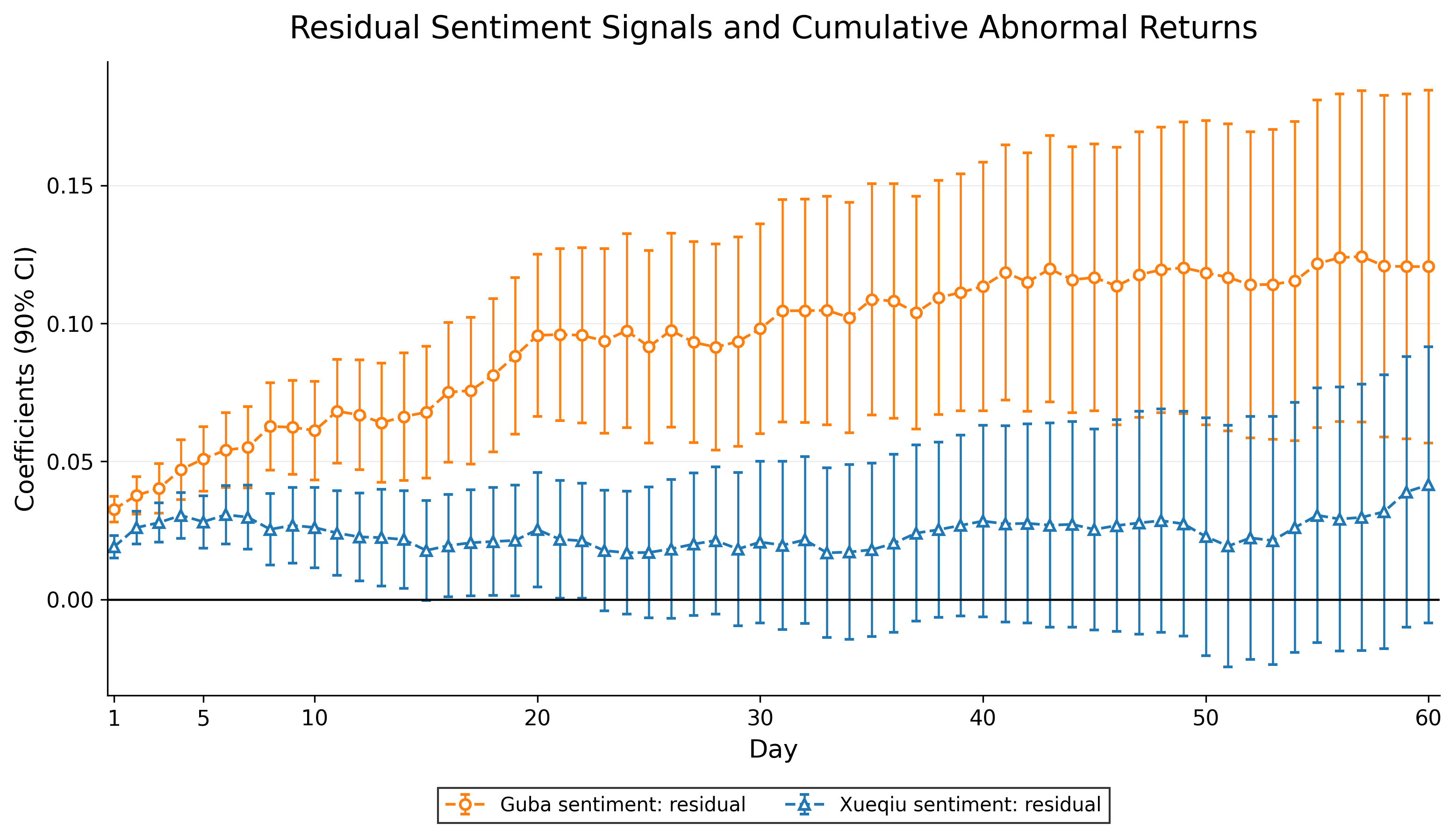}
    \caption{Residual Sentiment}
    \label{fig:CAR_Resid_Sentiment_charonly}
\end{subfigure}

\end{figure}
\clearpage

\clearpage

\begin{figure}
\centering
\captionsetup{}
\caption{Return Predictability of Characteristic-Explained Attention and Sentiment by Characteristic Group}
\caption*{\footnotesize
Notes: This figure examines the return predictability of the portions of attention and sentiment associated with different groups of firm characteristics. The analysis proceeds in two steps. First, separately for each platform and measure (attention/sentiment), we regress attention or sentiment on all 415 firm characteristics jointly using the rolling Elastic Net procedure, after removing firm and date fixed effects. We then partition the out-of-sample characteristic-explained component into six components by summing the fitted contributions of characteristics within each group, retaining the coefficients from the full model. Following \citet{hou2017replicating}, the six groups are intangibles, investment, momentum, profitability, trading frictions, and value. Second, for each horizon $h=1,\ldots,60$, we regress cumulative abnormal returns (CARs) from day $t+1$ through day $t+h$ on all 24 day-$t$ group components jointly: six groups for each of two measures on two platforms. These daily cross-sectional regressions also include the four corresponding fixed-effect components, the four residual components, and ten lags of attention and sentiment from both platforms. Each line plots the average Fama--MacBeth coefficient from the second step for one group component across return horizons, scaled to represent a one-standard-deviation increase in that component. The coefficients describe conditional return associations and do not add up to the coefficient on the aggregate fitted measure. Subfigures (a) and (b) report results for Guba and Xueqiu attention, respectively, while subfigures (c) and (d) report results for Guba and Xueqiu sentiment. Shaded areas indicate 90\% confidence intervals.
}
\vspace{10pt}
\begin{subfigure}[t]{0.48\textwidth}
    \centering
    \includegraphics[width=\textwidth]{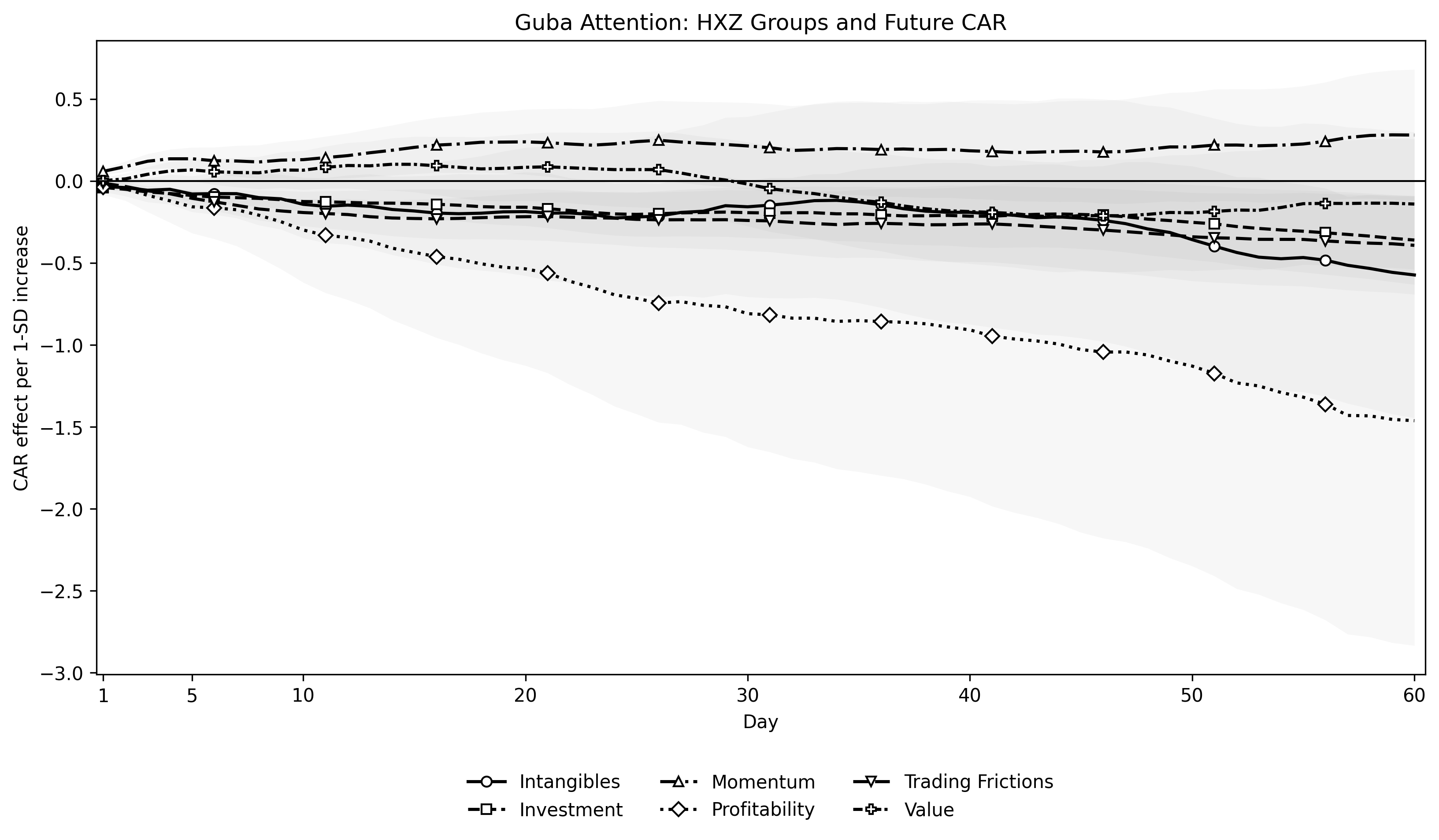}
    \caption{Char.-explained Attention(Guba)}
    \label{fig:CAR_HXZ_guba_attention}
\end{subfigure}
\hfill
\begin{subfigure}[t]{0.48\textwidth}
    \centering
    \includegraphics[width=\textwidth]{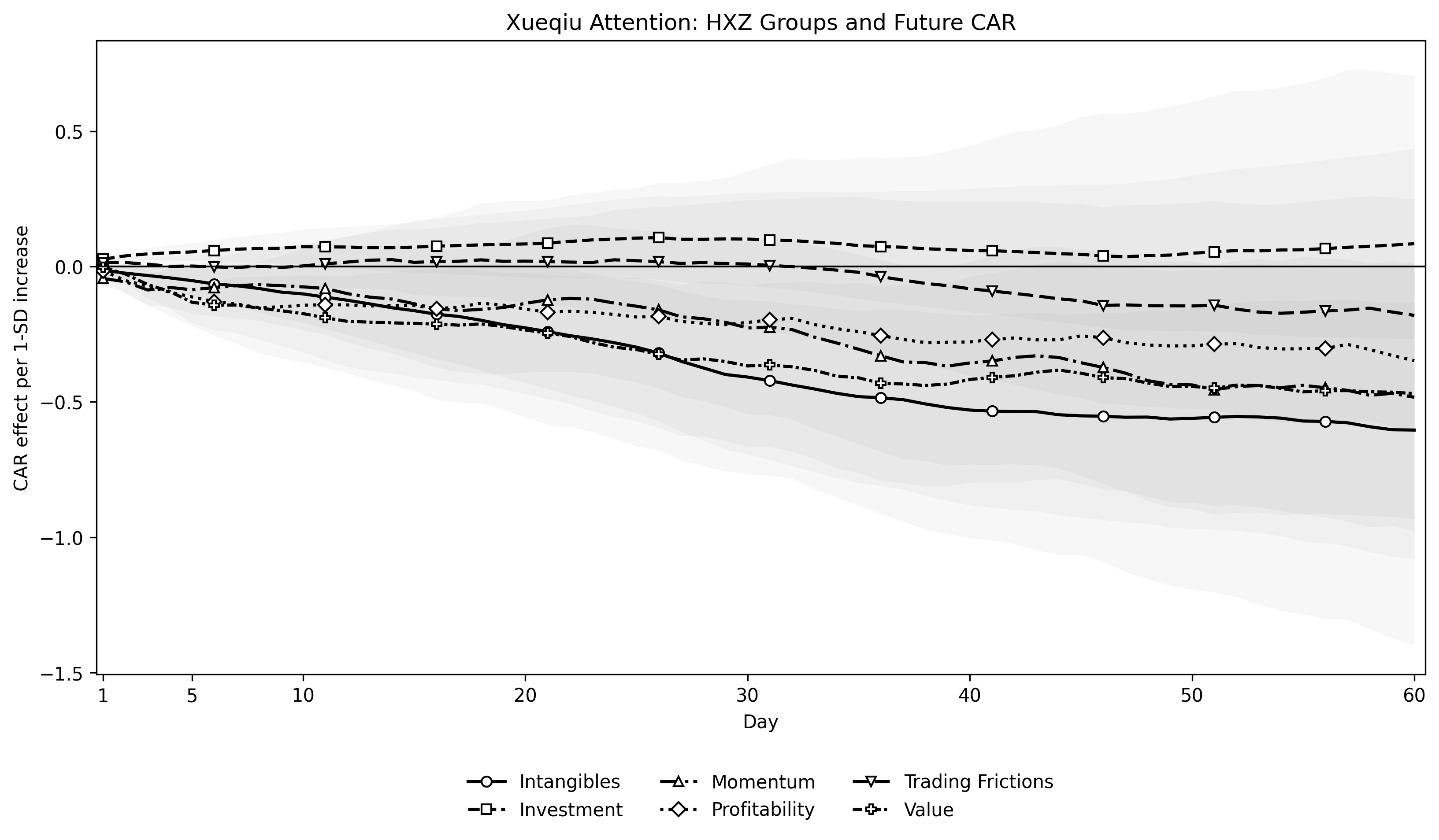}
    \caption{Char.-explained Attention(Xueqiu)}
    \label{fig:CAR_HXZ_xueqiu_attentionddcn}
\end{subfigure}
\begin{subfigure}[t]{0.48\textwidth}
    \centering
    \includegraphics[width=\textwidth]{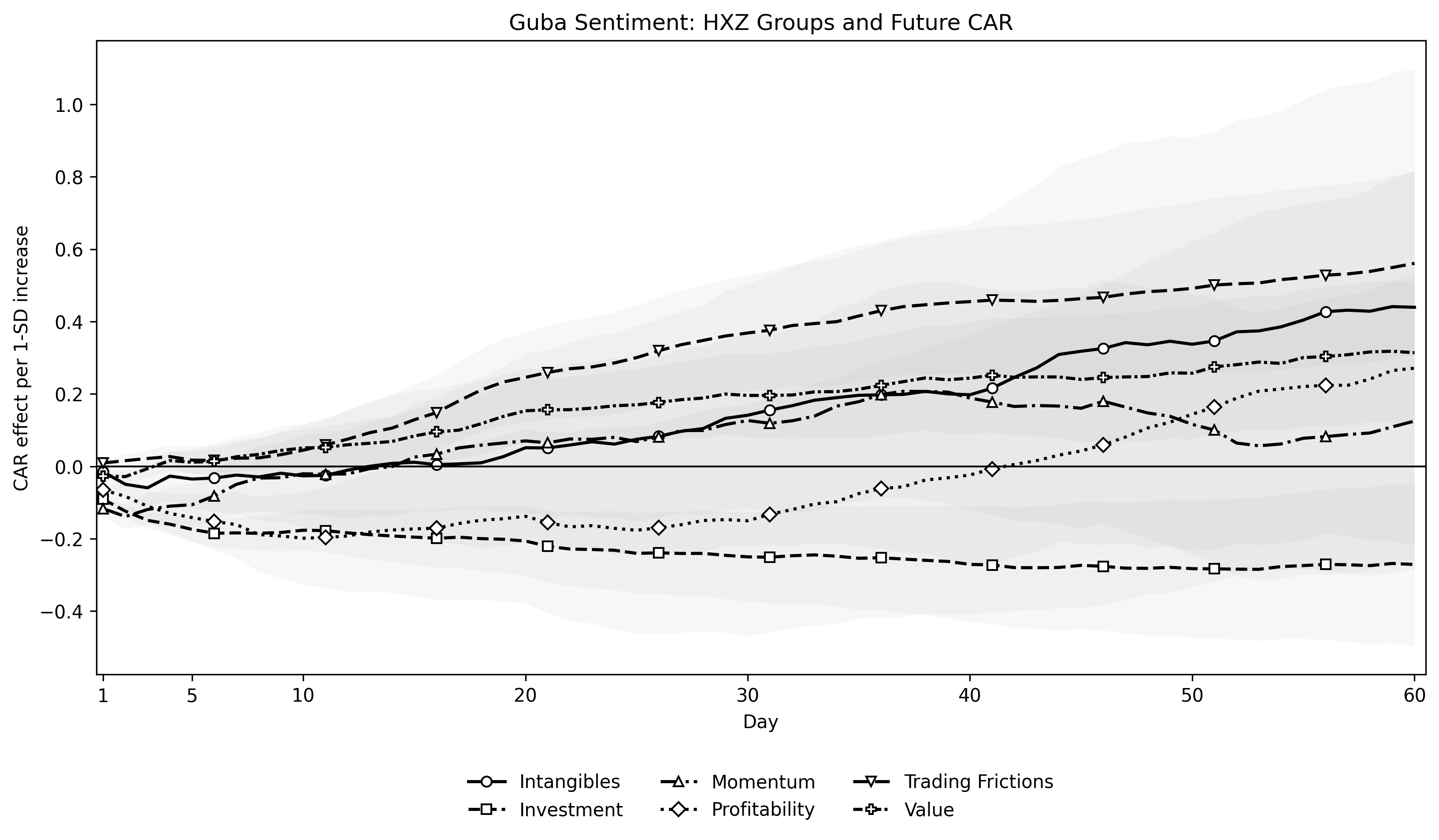}
    \caption{Char.-explained Sentiment(Guba)}
    \label{fig:CAR_HXZ_guba_sentiment}
\end{subfigure}
\hfill
\begin{subfigure}[t]{0.48\textwidth}
    \centering
    \includegraphics[width=\textwidth]{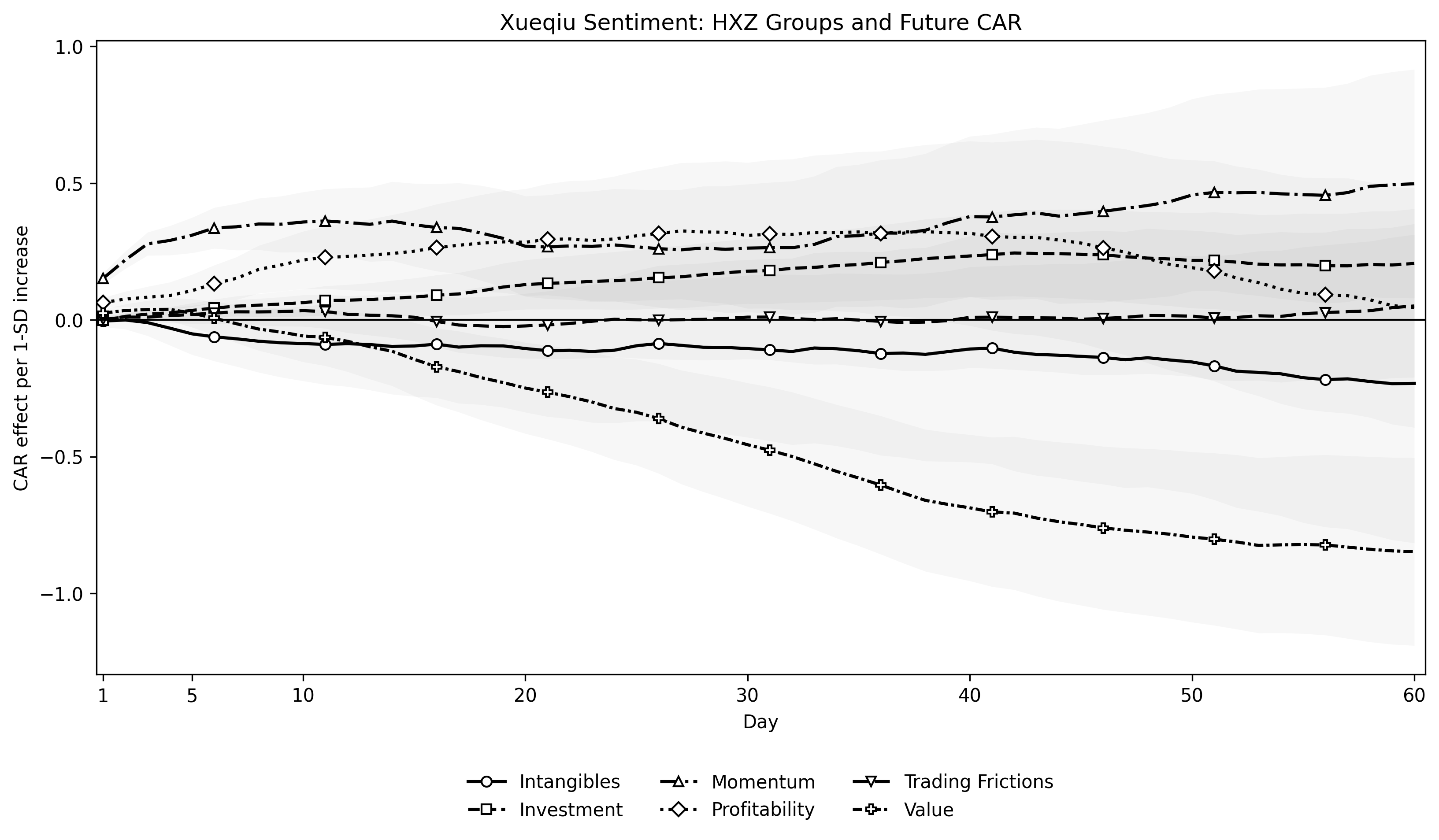}
    \caption{Char.-explained Sentiment(Xueqiu)}
    \label{fig:CAR_HXZ_xueqiu_sentiment}
\end{subfigure}

\label{fig:decomposed_char_CAR}
\end{figure}
\clearpage

\clearpage

\begin{table}[htbp]
\centering
\fontsize{9.5}{11}\selectfont
\caption{Summary Statistics of Social-Media Data}
\caption*{\footnotesize
Notes: This table summarizes platform coverage, user participation, and post engagement on Guba and Xueqiu, together with the firm-day social-media measures used in the empirical analysis. Panel A describes the full platform datasets over the common coverage periods of the two platform between January 2012 and October 2024. Panel A.1 reports coverage and posting activity. An active user is a user who posts at least once during the relevant coverage period. Aggregate post counts count each distinct post once, including posts referencing multiple firms. For firm-day statistics, a post referencing multiple firms is assigned to each referenced firm, and each posting user is counted once within each firm-day. Panel A.2 summarizes posting activity and user characteristics. Posts per active user are calculated over the relevant platform's coverage period. Post length, account age, influence level, and follower count are observed at the time of posting and averaged within each user-day before their distributions are summarized. Panel A.3 reports post-level engagement through read, reply, forward, like, and favorite counts. Dashes indicate that the corresponding variable is not available for that platform. P90 denotes the 90th percentile. Panel B reports statistics pooled across firms and trading days in the empirical sample from January 2012 through October 2024. The sample includes firms with at least one post on either platform during this period and excludes financial firms, observations at or after a stock's first ST or *ST designation, non-trading days, and firm-day observations without matched firm-characteristic data. For platform $p\in\{\mathrm{Guba},\mathrm{Xueqiu}\}$, $N_{i,t}^{p}$ denotes the number of posts about firm $i$ on trading day $t$. Attention is measured as $\log(1+N_{i,t}^{p})$. Sentiment is the difference between positive and negative post counts divided by the total number of posts. Firm-days with no posts on a platform have zero post counts and attention, while sentiment is treated as missing. The column labeled $N$ reports the number of non-missing firm-day observations for each variable.
}
\label{tab:summary_statistics_social_media}
\setlength{\tabcolsep}{3pt}
\begin{tabular}{lcccccccc}
\toprule
\multicolumn{9}{l}{Panel A: Social Media Platform Characteristics} \\
\midrule
\multicolumn{9}{l}{A.1: Platform Coverage and Activity} \\

Variable & Guba& Xueqiu \\
 \hline
Number of total posts (million) & 455.40 &  58.66 \\
Number of unique active users (million) & 11.31 & 1.53 \\
Number of stocks & 5,683 & 5,682 \\
\midrule
\multicolumn{9}{l}{A.2: User Characteristics} \\
 & \multicolumn{3}{c}{Guba} & \multicolumn{3}{c}{Xueqiu} \\
\hline
Variable & Mean & Median & P90 & Mean & Median & P90 \\
\hline
Post length (\# characters) & 83.48 & 23.00 & 120.00 & 320.11 & 55.00 & 751.00 \\
Posts per active user & 34.63 & 3.00 & 48.00 & 38.44 & 3.00 & 58.00 \\
User account age at posting (\# days) & 794.75 & 401.00 & 2,331.00 & 841.80 & 456.00 & 2377.00 \\
User influence level (0-10) & 1.21 & 0.00 & 4.00 & -- & -- & -- \\
Follower count & -- & -- & -- & 329.91 & 2.00 & 53.00 \\
\midrule
\multicolumn{9}{l}{A.3: Post Engagement} \\
& \multicolumn{3}{c}{Guba} & \multicolumn{3}{c}{Xueqiu} \\
\hline
Variable & Mean & Median & P90 & Mean & Median & P90 \\
\hline
Read count per post & 1319.66 & 381.00 & 2895.00 & -- & -- & -- \\
Reply count per post & 1.48 & 0.00 & 4.00 & 2.39 & 0.00 & 6.00 \\
Forward count per post & -- & -- & -- & 0.34 & 0.00 & 1.00 \\
Like count per post & -- & -- & -- & 2.27 & 0.00 & 5.00 \\
Favorite count per post & -- & -- & -- & 0.65 & 0.00 & 1.00 \\
\hline
\multicolumn{9}{l}{Panel B: Firm-Day Post Counts, Attention, and Sentiment} \\
\midrule
Variable & N & Mean & Std. Dev. & Min & $25^{th}$ Pctl & $50^{th}$ Pctl & $75^{th}$ Pctl & Max \\
\midrule
$Post_{i,t}^{Guba}$ & 10,487,930 & 35.59 & 82.39 & 0.00 & 7.00 & 17.00 & 37.00 & 24,161.00 \\
$Post_{i,t}^{Xueqiu}$ & 10,470,664 & 9.05 & 39.90 & 0.00 & 0.00 & 2.00 & 6.00 & 16,701.00 \\
$Sentiment_{i,t}^{Guba}$ & 10,246,548 & -0.21 & 0.36 & -1.00 & -0.44 & -0.24 & 0.00 & 1.00 \\
$Sentiment_{i,t}^{Xueqiu}$ & 7,175,780 & 0.26 & 0.62 & -1.00 & 0.00 & 0.33 & 0.83 & 1.00 \\
$Attention_{i,t}^{Guba}$ & 10,487,930 & 2.87 & 1.18 & 0.00 & 2.08 & 2.89 & 3.64 & 10.09 \\
$Attention_{i,t}^{Xueqiu}$ & 10,470,664 & 1.23 & 1.21 & 0.00 & 0.00 & 1.10 & 1.95 & 9.72 \\
\bottomrule
\end{tabular}
\vspace{0.2cm}
\footnotesize
\end{table}
\clearpage

\begin{table}[!htbp]
\caption{In-Sample Fit and Out-of-Sample Predictability of Attention and Sentiment}
\caption*{\footnotesize
Notes: This table examines how well fixed effects and firm characteristics explain and predict investor attention and sentiment on Guba and Xueqiu. Attention is measured as $\log(1+N)$, where $N$ is the number of posts for a given firm-day-platform. Sentiment is the difference between positive and negative post counts divided by the total number of posts. All models are estimated separately for each platform and measure. Panel A reports in-sample $R^2$ from four linear specifications: date fixed effects alone; date and industry fixed effects; date and firm fixed effects; and date and firm fixed effects together with all 415 firm characteristics. Panel B reports pooled out-of-sample $R^2$ from rolling monthly predictions using linear regression, Elastic Net, Random Forest, Gradient Boosting, and XGBoost. Before fitting each model, firm and date fixed effects are removed from both the dependent variable and the characteristics. The full out-of-sample prediction combines the characteristic-based prediction with the intercept and firm fixed effect estimated from the preceding estimation window. The dependent variable's test-date fixed effect is set to zero because it cannot be estimated without observing the outcome being predicted. Thus, the reported out-of-sample $R^2$ incorporates the predictive contribution of estimated firm fixed effects. The standard 48-month estimation window uses the first 39 months for training and the final nine months for validation. The selected model and fixed effects are then re-estimated on the full window to predict the following month. Out-of-sample performance is evaluated using the full predictions, with prediction errors pooled across test months.
}
\label{tab:r2_decomposition}
\centering
\footnotesize
\setlength{\tabcolsep}{5pt}
\begin{tabularx}{\textwidth}{Xcccc}
\toprule
& \multicolumn{2}{c}{Attention} & \multicolumn{2}{c}{Sentiment} \\
\cmidrule(lr){2-3} \cmidrule(lr){4-5}
Model & Guba & Xueqiu & Guba & Xueqiu \\
\midrule
\multicolumn{5}{l}{Panel A. Linear variance decomposition (In-Sample)} \\
\midrule
Date FE 
    & 0.081 & 0.127 & 0.025 & 0.033 \\
Date FE + Industry FE 
    & 0.153 & 0.232 & 0.028 & 0.040 \\
Date FE + Firm FE 
    & 0.384 & 0.437 & 0.047 & 0.067 \\
Date FE + Firm FE + Characteristics 
    & 0.655 & 0.655 & 0.146 & 0.105 \\
\midrule
\multicolumn{5}{l}{Panel B. Prediction models (Out-of-Sample)} \\
\midrule
Linear model& 0.484&0.480&0.078& 0.015\\
Elastic Net&0.483& 0.479&0.077 & 0.015\\
Random Forest& 0.452 & 0.466 & 0.077 & 0.014\\
Gradient Boosting& 0.479 & 0.491 & 0.081 &0.016\\
XGBoost&0.491&0.497&0.082&0.016\\
\bottomrule
\end{tabularx}
\end{table}
\clearpage

\begin{table}[!htbp]
\centering
\footnotesize
\caption{Return Predictability of Raw and Decomposed Attention and Sentiment}
\caption*{\fontsize{8.5}{10}\selectfont
Notes: This table examines whether the characteristic-explained, fixed-effect-explained, and residual components of attention and sentiment predict subsequent stock returns, using the raw measures as a benchmark. We report time-series averages of coefficients from daily Fama--MacBeth cross-sectional regressions. The dependent variable, $AR_{i,t+1}$, is the stock's open-to-open return from trading day $t+1$ to trading day $t+2$, minus the corresponding open-to-open return on the CSI 500 Index over the same period, expressed in percentage points. Explanatory social-media measures are dated $t$. The out-of-sample prediction from the rolling Elastic Net model is decomposed into the contribution of the 415 firm characteristics (Char.-explained) and the estimated intercept and firm fixed effect (FE). The residual component is the observed measure minus the full prediction. Column (1) jointly includes raw attention and sentiment from Guba and Xueqiu. Columns (2) and (3) separately include the FE, characteristic-explained, and residual components of attention and sentiment from Guba and Xueqiu, respectively. Column (4) jointly includes all twelve components from both platforms. Each specification controls for the first ten lags of raw attention and sentiment from the included platform(s). All continuous explanatory variables are winsorized at the 1st and 99th percentiles within each trading day and then standardized to have a cross-sectional mean of zero and standard deviation of one; $(z)$ denotes these standardized variables. The dependent variable is also winsorized at the same daily percentiles. Coefficients therefore measure the difference in next-day abnormal returns, in percentage points, associated with a one-standard-deviation increase in the corresponding explanatory variable. Newey--West-adjusted $t$-statistics are reported in parentheses. $^{*}$, $^{**}$, and $^{***}$ denote significance at the 10\%, 5\%, and 1\% levels, respectively. Corresponding two-way fixed-effects estimates are reported in Table~\ref{tab:twfe_social_signals_current_future} in Appendix~\ref{app:twfe}.
}
\label{tab:fmb_social_signals}
\fontsize{8.5}{10}\selectfont
\setlength{\tabcolsep}{3pt}
\renewcommand{\arraystretch}{0.4}
\begin{tabular}{lcccc}
\toprule
& \multicolumn{4}{c}{Dependent variable: $AR_{i,t+1}$ (\%)} \\
\cmidrule(lr){2-5}
Variable & (1) & (2) & (3) & (4) \\
\midrule

\multicolumn{5}{l}{\textit{Attention:}} \\
\cmidrule(lr){1-1}

Raw$^{Guba}$ $(z)$
& $-0.049^{***}$ & & & \\
& $(-5.34)$ & & & \\

Raw$^{Xueqiu}$ $(z)$
& $0.027^{***}$ & & & \\
& $(3.79)$ & & & \\

\hspace{2em}FE$^{Guba}$ $(z)$
& & $-0.017^{***}$ & & $-0.009$ \\
& & $(-2.86)$ & & $(-1.18)$ \\

\hspace{2em}Char.-explained$^{Guba}$ $(z)$
& & $-0.045^{***}$ & & $-0.018$ \\
& & $(-8.14)$ & & $(-1.40)$ \\

\hspace{2em}Residual$^{Guba}$ $(z)$
& & $-0.024^{***}$ & & $-0.036^{***}$ \\
& & $(-7.80)$ & & $(-9.23)$ \\

\hspace{2em}FE$^{Xueqiu}$ $(z)$
& & & $0.018^{**}$ & $0.019^{**}$ \\
& & & $(2.30)$ & $(2.52)$ \\

\hspace{2em}Char.-explained$^{Xueqiu}$ $(z)$
& & & $-0.024^{***}$ & $0.024^{*}$ \\
& & & $(-3.81)$ & $(1.89)$ \\

\hspace{2em}Residual$^{Xueqiu}$ $(z)$
& & & $0.017^{***}$ & $0.028^{***}$ \\
& & & $(4.04)$ & $(7.34)$ \\

\midrule
\multicolumn{5}{l}{\textit{Sentiment:}} \\
\cmidrule(lr){1-1}

Raw$^{Guba}$ $(z)$
& $0.013^{***}$ & & & \\
& $(2.60)$ & & & \\

Raw$^{Xueqiu}$ $(z)$
& $0.016^{***}$ & & & \\
& $(4.30)$ & & & \\

\hspace{2em}FE$^{Guba}$ $(z)$
& & $0.005$ & & $0.005$ \\
& & $(1.40)$ & & $(1.45)$ \\

\hspace{2em}Char.-explained$^{Guba}$ $(z)$
& & $-0.020^{***}$ & & $-0.099^{***}$ \\
& & $(-2.75)$ & & $(-8.02)$ \\

\hspace{2em}Residual$^{Guba}$ $(z)$
& & $0.024^{***}$ & & $0.032^{***}$ \\
& & $(16.07)$ & & $(10.68)$ \\

\hspace{2em}FE$^{Xueqiu}$ $(z)$
& & & $0.015^{***}$ & $0.010^{**}$ \\
& & & $(2.98)$ & $(2.17)$ \\

\hspace{2em}Char.-explained$^{Xueqiu}$ $(z)$
& & & $-0.001$ & $0.076^{***}$ \\
& & & $(-0.14)$ & $(7.32)$ \\

\hspace{2em}Residual$^{Xueqiu}$ $(z)$
& & & $0.020^{***}$ & $0.018^{***}$ \\
& & & $(7.91)$ & $(7.30)$ \\

\midrule
Lag controls & Yes & Yes & Yes & Yes \\
Observation days & 2,760 & 2,863 & 2,599 & 2,599 \\
Avg.\ daily observations & 1,188 & 3,110 & 1,279 & 1,255 \\
\bottomrule
\end{tabular}
\vspace{0.2cm}
\end{table}
\clearpage

\begin{table}[!htbp]
\centering
\caption{Contemporaneous Relations between Attention, Sentiment, and Stock Returns}
\vspace{-1em}
\caption*{\footnotesize{Notes: This table examines how the characteristic-explained, fixed-effect-explained, and residual components of attention and sentiment are associated with contemporaneous stock returns, using the raw measures as a benchmark. We report time-series averages of coefficients from daily Fama--MacBeth cross-sectional regressions. The dependent variable, $AR_{i,t}$, is the stock's open-to-open return from trading day $t$ to trading day $t+1$, minus the corresponding open-to-open return on the CSI 500 Index over the same period, expressed in percentage points. All social-media measures are dated $t$. Because the day-$t$ posting window overlaps the return interval, the estimates describe contemporaneous associations rather than future return predictability. The out-of-sample prediction from the rolling Elastic Net model is decomposed into the contribution of the 415 firm characteristics (Char.-explained) and the estimated intercept and firm fixed effect (FE). The residual component is the observed measure minus the full prediction. Column (1) jointly includes raw attention and sentiment from Guba and Xueqiu. Columns (2) and (3) separately include the FE, characteristic-explained, and residual components of attention and sentiment from Guba and Xueqiu, respectively. Column (4) jointly includes all twelve components from both platforms. Each specification controls for the first ten lags of raw attention and sentiment from the included platform(s). All continuous explanatory variables are winsorized at the 1st and 99th percentiles within each trading day and then standardized to have a cross-sectional mean of zero and standard deviation of one; $(z)$ denotes these standardized variables. The dependent variable is also winsorized at the same daily percentiles. Coefficients therefore measure the difference in contemporaneous abnormal returns, in percentage points, associated with a one-standard-deviation increase in the corresponding explanatory variable. Missing sentiment observations are not imputed with zero. Newey--West-adjusted $t$-statistics are reported in parentheses. $^{*}$, $^{**}$, and $^{***}$ denote significance at the 10\%, 5\%, and 1\% levels, respectively.}}
\vspace{-0.5em}
\label{tab:fmb_social_signals_sameday}
\fontsize{8}{8}\selectfont
\setlength{\tabcolsep}{2pt}
\renewcommand{\arraystretch}{0.4}
\setlength{\extrarowheight}{-4pt}
\begin{tabular}{lcccc}
\toprule
& \multicolumn{4}{c}{Dependent variable: $AR_{i,t}$ (\%)} \\
\cmidrule(lr){2-5}
Variable & (1) & (2) & (3) & (4) \\
\midrule

\multicolumn{5}{l}{\textit{Attention:}} \\
\cmidrule(lr){1-1}

Raw$^{Guba}$ $(z)$
& $-0.482^{***}$ & & & \\
& $(-21.93)$ & & & \\

Raw$^{Xueqiu}$ $(z)$
& $1.169^{***}$ & & & \\
& $(46.19)$ & & & \\

\hspace{2em}FE$^{Guba}$ $(z)$
& & $-0.038^{***}$ & & $-0.177^{***}$ \\
& & $(-4.87)$ & & $(-22.47)$ \\

\hspace{2em}Char.-explained$^{Guba}$ $(z)$
& & $0.051^{***}$ & & $0.136^{***}$ \\
& & $(4.74)$ & & $(8.54)$ \\

\hspace{2em}Residual$^{Guba}$ $(z)$
& & $-0.034^{***}$ & & $-0.089^{***}$ \\
& & $(-7.55)$ & & $(-16.69)$ \\

\hspace{2em}FE$^{Xueqiu}$ $(z)$
& & & $0.427^{***}$ & $0.353^{***}$ \\
& & & $(33.95)$ & $(48.43)$ \\

\hspace{2em}Char.-explained$^{Xueqiu}$ $(z)$
& & & $0.796^{***}$ & $-0.246^{***}$ \\
& & & $(51.02)$ & $(-15.46)$ \\

\hspace{2em}Residual$^{Xueqiu}$ $(z)$
& & & $0.262^{***}$ & $0.201^{***}$ \\
& & & $(27.74)$ & $(37.21)$ \\

\midrule
\multicolumn{5}{l}{\textit{Sentiment:}} \\
\cmidrule(lr){1-1}

Raw$^{Guba}$ $(z)$
& $1.033^{***}$ & & & \\
& $(75.32)$ & & & \\

Raw$^{Xueqiu}$ $(z)$
& $0.346^{***}$ & & & \\
& $(53.01)$ & & & \\

\hspace{2em}FE$^{Guba}$ $(z)$
& & $0.213^{***}$ & & $0.235^{***}$ \\
& & $(58.47)$ & & $(61.81)$ \\

\hspace{2em}Char.-explained$^{Guba}$ $(z)$
& & $1.793^{***}$ & & $2.632^{***}$ \\
& & $(90.15)$ & & $(82.48)$ \\

\hspace{2em}Residual$^{Guba}$ $(z)$
& & $0.112^{***}$ & & $0.163^{***}$ \\
& & $(36.32)$ & & $(39.70)$ \\

\hspace{2em}FE$^{Xueqiu}$ $(z)$
& & & $0.204^{***}$ & $0.080^{***}$ \\
& & & $(49.16)$ & $(26.39)$ \\

\hspace{2em}Char.-explained$^{Xueqiu}$ $(z)$
& & & $1.392^{***}$ & $-0.776^{***}$ \\
& & & $(88.97)$ & $(-35.20)$ \\

\hspace{2em}Residual$^{Xueqiu}$ $(z)$
& & & $0.130^{***}$ & $0.067^{***}$ \\
& & & $(35.02)$ & $(27.97)$ \\

\midrule
Lag controls & Yes & Yes & Yes & Yes \\
Observation days & 2,760 & 2,863 & 2,599 & 2,599 \\
Avg.\ daily observations & 1,188 & 3,110 & 1,279 & 1,255 \\
\bottomrule
\end{tabular}
\vspace{0.15cm}
\end{table}
\clearpage

\begin{table}[!htbp]
\centering
\renewcommand{\arraystretch}{0.88}
\scriptsize
\caption{Return Predictability of Attention and Sentiment: Controlling for a Characteristic-Based Return Forecast}
\vspace{-1em}
\caption*{\scriptsize
Notes: This table examines whether raw and decomposed attention and sentiment retain predictive content for next-day returns after controlling for a characteristic-based return forecast. The forecast is an out-of-sample Elastic Net prediction of next-day abnormal returns constructed from the same 415 firm characteristics used in the attention and sentiment decomposition, using rolling estimation windows and information available before each prediction period. We report time-series averages of coefficients from daily Fama--MacBeth cross-sectional regressions. The dependent variable, $AR_{i,t+1}$, is the stock's open-to-open return from trading day $t+1$ to trading day $t+2$, minus the corresponding open-to-open return on the CSI 500 Index over the same period, expressed in percentage points. Social-media measures are dated $t$. The out-of-sample prediction from the rolling Elastic Net model is decomposed into the contribution of the 415 firm characteristics (Char.-explained) and the estimated intercept and firm fixed effect (FE). The residual component is the observed measure minus the full prediction. Column (1) jointly includes raw attention and sentiment from Guba and Xueqiu. Columns (2) and (3) separately include the FE, characteristic-explained, and residual components of attention and sentiment from Guba and Xueqiu, respectively. Column (4) jointly includes all twelve components from both platforms. Every specification includes the Elastic Net return forecast and the first ten lags of raw attention and sentiment from the included platform(s). All social-media variables are standardized within each trading day to have a cross-sectional mean of zero and standard deviation of one; $(z)$ denotes these standardized variables. Their coefficients therefore measure percentage-point differences in next-day abnormal returns associated with a one-standard-deviation increase in the corresponding measure. The return forecast is expressed in percentage points. Fama--MacBeth $t$-statistics are reported in parentheses. $^{*}$, $^{**}$, and $^{***}$ denote significance at the 10\%, 5\%, and 1\% levels, respectively.
}
\label{tab:fmb_social_signals_horserace}
\fontsize{8}{9}\selectfont
\setlength{\tabcolsep}{3pt}
\renewcommand{\arraystretch}{0.4}
\begin{tabular}{lcccc}
\toprule
& \multicolumn{4}{c}{Dependent variable: $AR_{i,t+1}$ (\%)} \\
\cmidrule(lr){2-5}
Variable & (1) & (2) & (3) & (4) \\
\midrule

\multicolumn{5}{l}{\textit{Attention:}} \\
\cmidrule(lr){1-1}

Raw$^{Guba}$ $(z)$
& $-0.046^{***}$ & & & \\
& $(-6.38)$ & & & \\

Raw$^{Xueqiu}$ $(z)$
& $0.021^{***}$ & & & \\
& $(3.28)$ & & & \\

\hspace{2em}FE$^{Guba}$ $(z)$
& & $-0.019^{***}$ & & $-0.003$ \\
& & $(-3.29)$ & & $(-0.42)$ \\

\hspace{2em}Char.-explained$^{Guba}$ $(z)$
& & $-0.034^{***}$ & & $-0.006$ \\
& & $(-5.24)$ & & $(-0.46)$ \\

\hspace{2em}Residual$^{Guba}$ $(z)$
& & $-0.034^{***}$ & & $-0.036^{***}$ \\
& & $(-11.56)$ & & $(-9.90)$ \\

\hspace{2em}FE$^{Xueqiu}$ $(z)$
& & & $0.016^{**}$ & $0.019^{**}$ \\
& & & $(2.06)$ & $(2.52)$ \\

\hspace{2em}Char.-explained$^{Xueqiu}$ $(z)$
& & & $-0.007$ & $0.021^{*}$ \\
& & & $(-1.01)$ & $(1.67)$ \\

\hspace{2em}Residual$^{Xueqiu}$ $(z)$
& & & $0.008^{**}$ & $0.019^{***}$ \\
& & & $(2.32)$ & $(5.96)$ \\

\midrule
\multicolumn{5}{l}{\textit{Sentiment:}} \\
\cmidrule(lr){1-1}

Raw$^{Guba}$ $(z)$
& $0.010^{***}$ & & & \\
& $(2.98)$ & & & \\

Raw$^{Xueqiu}$ $(z)$
& $0.015^{***}$ & & & \\
& $(5.63)$ & & & \\

\hspace{2em}FE$^{Guba}$ $(z)$
& & $0.001$ & & $-0.002$ \\
& & $(0.29)$ & & $(-0.73)$ \\

\hspace{2em}Char.-explained$^{Guba}$ $(z)$
& & $-0.016^{**}$ & & $-0.069^{***}$ \\
& & $(-2.22)$ & & $(-6.17)$ \\

\hspace{2em}Residual$^{Guba}$ $(z)$
& & $0.019^{***}$ & & $0.025^{***}$ \\
& & $(15.65)$ & & $(10.45)$ \\

\hspace{2em}FE$^{Xueqiu}$ $(z)$
& & & $0.008^{*}$ & $0.006$ \\
& & & $(1.74)$ & $(1.47)$ \\

\hspace{2em}Char.-explained$^{Xueqiu}$ $(z)$
& & & $-0.002$ & $0.053^{***}$ \\
& & & $(-0.24)$ & $(5.01)$ \\

\hspace{2em}Residual$^{Xueqiu}$ $(z)$
& & & $0.019^{***}$ & $0.018^{***}$ \\
& & & $(8.51)$ & $(8.22)$ \\

\midrule
\multicolumn{5}{l}{\textit{Horse-race control:}} \\
\cmidrule(lr){1-1}

Elastic Net return forecast (\%)
& $0.234^{***}$ & $0.189^{***}$ & $0.217^{***}$ & $0.192^{***}$ \\
& $(10.59)$ & $(9.88)$ & $(9.88)$ & $(9.84)$ \\

\midrule
Lag controls & Yes & Yes & Yes & Yes \\
Observation days & 2,133 & 2,148 & 2,133 & 2,133 \\
Avg.\ daily observations & 1,405 & 3,473 & 1,433 & 1,405 \\
\bottomrule
\end{tabular}
\vspace{0.2cm}
\end{table}
\clearpage

\begin{table}[!htbp]
\centering
\footnotesize
\caption{Return Predictability across Decomposition Models}
\caption*{\footnotesize
Notes: This table examines whether the return predictability of decomposed attention and sentiment is robust to the choice of decomposition model. Columns (1)--(5) construct the components using linear regression, Elastic Net, Random Forest, Gradient Boosting, and XGBoost, respectively. Each model is estimated separately for attention and sentiment on each platform using the same set of 415 firm characteristics and the same approach to fixed-effect adjustments. Hyperparameters are selected using a 39-month training sample and a nine-month validation sample. The out-of-sample prediction is decomposed into the contribution of the 415 firm characteristics (Char.-explained) and the estimated intercept and firm fixed effect (FE). The residual component is the observed measure minus the full prediction. The table reports time-series averages of coefficients from daily Fama--MacBeth cross-sectional regressions. The dependent variable, $AR_{i,t+1}$, is the stock's open-to-open return from trading day $t+1$ to trading day $t+2$, minus the corresponding open-to-open return on the CSI 500 Index over the same period, expressed in percentage points. Each specification jointly includes all twelve attention and sentiment components from Guba and Xueqiu, measured on day $t$, and controls for the first ten lags of raw attention and sentiment from both platforms. All columns use a common sample beginning in January 2016, when a full 48-month estimation window first becomes available. All continuous explanatory variables are winsorized at the 1st and 99th percentiles within each trading-day cross-section and then standardized to have a mean of zero and a standard deviation of one; $(z)$ denotes standardized variables. The dependent variable is also winsorized at the same daily percentiles. Coefficients therefore measure percentage-point differences in next-day abnormal returns associated with a one-standard-deviation increase in the corresponding component. $R^2$ and adjusted $R^2$ are averaged across daily cross-sectional regressions. $t$-statistics based on Newey--West standard errors with five lags are reported in parentheses. $^{*}$, $^{**}$, and $^{***}$ denote significance at the 10\%, 5\%, and 1\% levels, respectively.
}
\label{tab:horse_race_social_models}
\fontsize{8}{9}\selectfont
\setlength{\tabcolsep}{3pt}
\renewcommand{\arraystretch}{0.4}
\begin{tabular}{lccccc}
\toprule
& \multicolumn{5}{c}{Dependent variable: $AR_{i,t+1}$ (\%)} \\
\cmidrule(lr){2-6}
Variable
& Linear & Elastic Net & Random Forest & Gradient Boosting & XGBoost\\
& (1) & (2) & (3) & (4) & (5) \\
\midrule
\multicolumn{6}{l}{\textit{Attention:}}\\
\cmidrule(lr){1-1}
FE$^{Guba}$ $(z)$
& -0.004 & -0.005 & -0.022$^{***}$ & -0.013$^{*}$ & -0.013$^{*}$\\
& (-0.54) & (-0.61) & (-2.78) & (-1.72) & (-1.75)\\

Char.-explained$^{Guba}$ $(z)$
& -0.018 & -0.013 & -0.070$^{***}$ & -0.031$^{**}$ & -0.041$^{***}$\\
& (-1.20) & (-0.92) & (-5.34) & (-2.32) & (-3.12)\\

Residual$^{Guba}$ $(z)$
& -0.034$^{***}$ & -0.035$^{***}$ & -0.048$^{***}$ & -0.043$^{***}$ & -0.043$^{***}$\\
& (-8.69) & (-8.78) & (-11.34) & (-10.75) & (-10.81)\\

FE$^{Xueqiu}$ $(z)$
& 0.025$^{***}$ & 0.027$^{***}$ & 0.031$^{***}$ & 0.028$^{***}$ & 0.027$^{***}$\\
& (2.73) & (2.95) & (3.52) & (3.20) & (3.10)\\

Char.-explained$^{Xueqiu}$ $(z)$
& 0.013 & 0.014 & 0.046$^{***}$ & 0.014 & 0.022$^{*}$\\
& (0.87) & (0.98) & (3.61) & (1.10) & (1.72)\\

Residual$^{Xueqiu}$ $(z)$
& 0.020$^{***}$ & 0.021$^{***}$ & 0.023$^{***}$ & 0.023$^{***}$ & 0.021$^{***}$\\
& (5.90) & (6.25) & (6.36) & (6.69) & (6.39)\\

\midrule
\multicolumn{6}{l}{\textit{Sentiment:}}\\
\cmidrule(lr){1-1}
FE$^{Guba}$ $(z)$
& 0.005 & 0.006$^{*}$ & 0.006$^{*}$ & 0.006$^{*}$ & 0.006$^{*}$\\
& (1.47) & (1.71) & (1.72) & (1.87) & (1.80)\\

Char.-explained$^{Guba}$ $(z)$
& -0.089$^{***}$ & -0.102$^{***}$ & -0.066$^{***}$ & -0.070$^{***}$ & -0.068$^{***}$\\
& (-7.77) & (-8.39) & (-5.65) & (-6.63) & (-6.89)\\

Residual$^{Guba}$ $(z)$
& 0.021$^{***}$ & 0.021$^{***}$ & 0.021$^{***}$ & 0.021$^{***}$ & 0.021$^{***}$\\
& (10.68) & (11.03) & (10.82) & (11.22) & (11.05)\\

FE$^{Xueqiu}$ $(z)$
& 0.011$^{**}$ & 0.012$^{***}$ & 0.012$^{***}$ & 0.011$^{**}$ & 0.011$^{**}$\\
& (2.44) & (2.64) & (2.65) & (2.51) & (2.48)\\

Char.-explained$^{Xueqiu}$ $(z)$
& 0.065$^{***}$ & 0.076$^{***}$ & 0.020$^{**}$ & 0.036$^{***}$ & 0.032$^{***}$\\
& (6.31) & (7.05) & (1.97) & (4.01) & (4.08)\\

Residual$^{Xueqiu}$ $(z)$
& 0.015$^{***}$ & 0.015$^{***}$ & 0.017$^{***}$ & 0.016$^{***}$ & 0.016$^{***}$\\
& (8.19) & (8.17) & (9.09) & (8.91) & (8.81)\\

\midrule
Lag controls & \multicolumn{5}{c}{Yes}\\
Observation days & \multicolumn{5}{c}{2,112}\\
Average daily observations & \multicolumn{5}{c}{1,409}\\
$R^2$ & 0.147 & 0.146 & 0.145 & 0.145 & 0.145\\
Adjusted $R^2$ & 0.106 & 0.106 & 0.104 & 0.105 & 0.104\\
\bottomrule
\end{tabular}
\end{table}
\clearpage

\begin{table}[!htbp]
\centering
\footnotesize
\caption{Residual Components and Contemporaneous Market Conditions}
\caption*{\footnotesize
Notes: This table examines how residual attention and sentiment relate to contemporaneous stock-price movements, trading activity, and volatility. Residual components equal the observed social-media measures minus their full out-of-sample fitted values from the baseline Elastic Net models, including the estimated intercepts and firm fixed effects. The first two columns regress residual attention on absolute abnormal returns, $|AR_{i,t}|$, turnover, and Parkinson volatility, jointly, for Guba and Xueqiu, respectively. The last two columns regress residual sentiment on signed abnormal returns, $AR_{i,t}$, for Guba and Xueqiu, respectively. Abnormal returns are defined as stock returns from the open of trading day $t$ to the open of trading day $t+1$, minus the corresponding open-to-open return on the CSI 500 Index over the same period. Parkinson volatility measures intraday price variation using the daily high--low price range. All specifications include lagged social-media controls from the corresponding platform, firm fixed effects, and date fixed effects. All continuous variables, including the dependent variables, are standardized within each trading day to have a mean of zero and a standard deviation of one; $(z)$ denotes standardized variables. Standard errors, reported in parentheses, are two-way clustered by firm and date. $^{*}$, $^{**}$, and $^{***}$ denote significance at the 10\%, 5\%, and 1\% levels, respectively.
}
\label{tab:residual_contemporaneous_reaction}
\begin{tabular}{lcccc}
\toprule
& \multicolumn{2}{c}{$Attention_{i,t}$} & \multicolumn{2}{c}{$Sentiment_{i,t}$} \\
\cmidrule(lr){2-3}\cmidrule(lr){4-5}
Variable & Residual$^{\mathrm{Guba}}$ $(z)$ & Residual$^{\mathrm{Xueqiu}}$ $(z)$ & Residual$^{\mathrm{Guba}}$ $(z)$ & Residual$^{\mathrm{Xueqiu}}$ $(z)$ \\
\midrule
$|AR_{i,t}|$ & 0.054*** & 0.075*** & & \\
& (0.001) & (0.002) & & \\
$Turnover_{i,t}$ & -0.252*** & -0.169*** & & \\
& (0.003) & (0.004) & & \\
$Parkinson-volatility_{i,t}$ & -0.014*** & -0.027*** & & \\
& (0.002) & (0.003) & & \\
$AR_{i,t}$ & & & 0.016*** & 0.017*** \\
& & & (0.001) & (0.001) \\
\midrule
Lag controls & Yes & Yes & Yes & Yes \\
Firm fixed effects & Yes & Yes & Yes & Yes \\
Date fixed effects & Yes & Yes & Yes & Yes \\
Observations & 8,952,301 & 3,466,516 & 8,912,921 & 3,328,397 \\
$R^2$ & 0.278 & 0.279 & 0.034 & 0.066 \\
Within $R^2$ & 0.225 & 0.194 & 0.029 & 0.048 \\
\bottomrule
\end{tabular}
\end{table}
\clearpage

\appendix
\onehalfspacing

\setcounter{figure}{0}
\renewcommand{\thefigure}{A.\arabic{figure}}

\setcounter{table}{0}
\renewcommand{\thetable}{A.\arabic{table}}

\section{Appendix}\label{app:additional_analyses}

\subsection{Discussion interface}
\begin{figure}[H]
\caption{Discussion interface}
\label{Discussion_interface}
\centering
\begin{subfigure}[t]{0.8\textwidth}
    \centering
    \includegraphics[width=\textwidth]{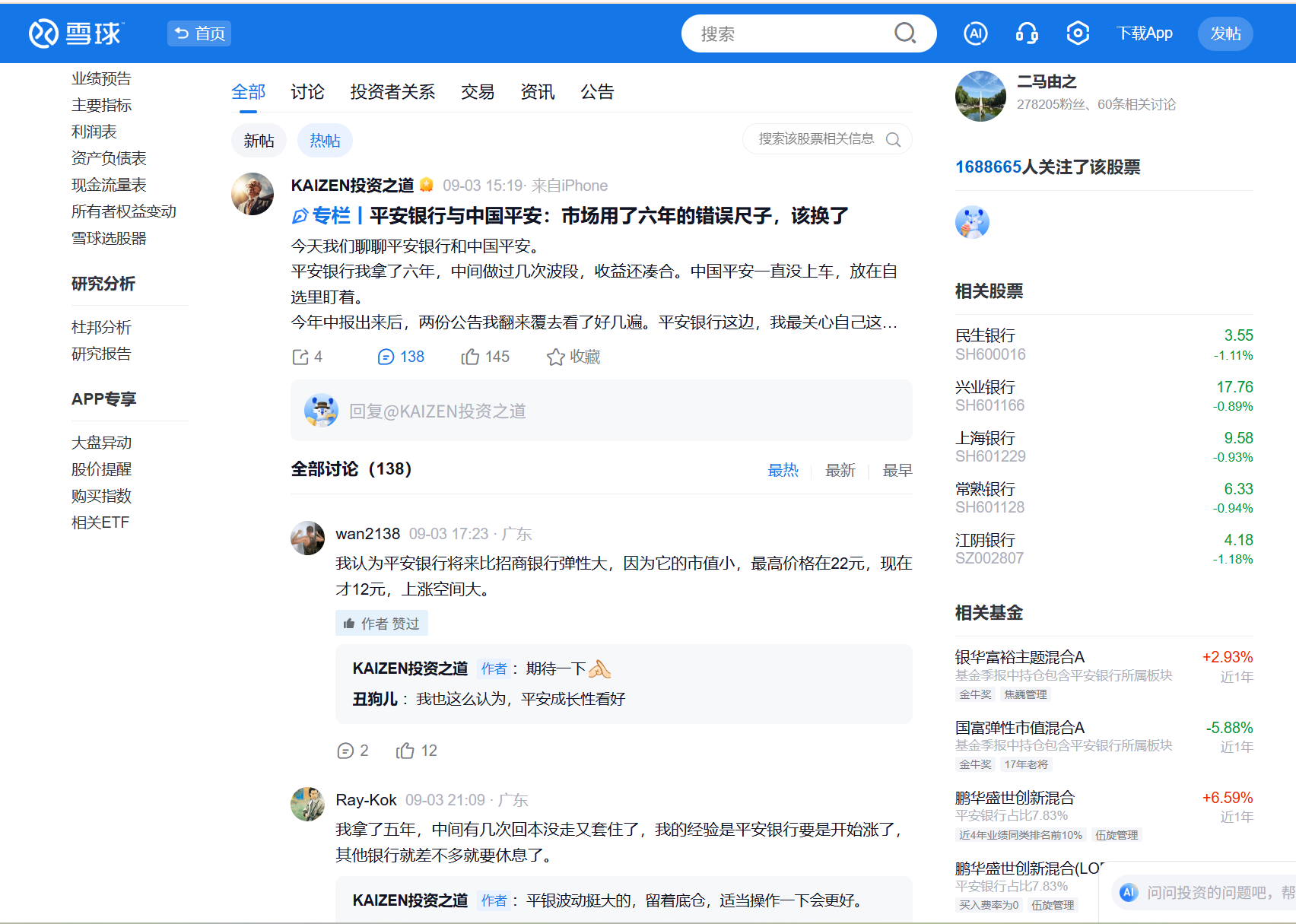}
    \caption{Xueqiu Discussion}
    \label{fig:Xueqiu Discussion}
\end{subfigure}
\begin{subfigure}[t]{0.8\textwidth}
    \centering
    \includegraphics[width=\textwidth]{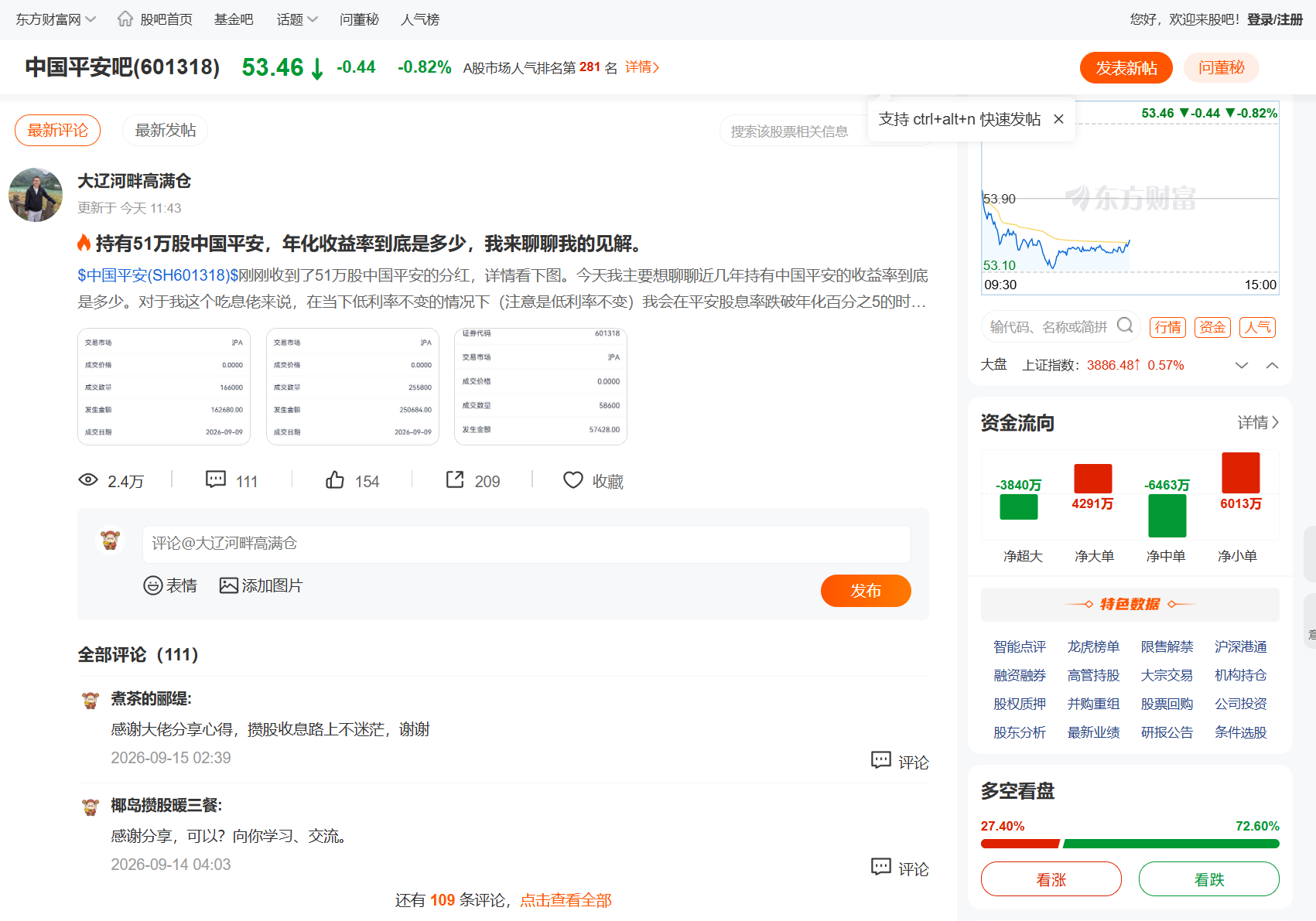}
    \caption{Guba Discussion}
    \label{fig:Guba Discussion}
\end{subfigure}
\end{figure}
\clearpage

\clearpage

\subsection{Number of Characteristics }\label{app:number of characteristics }

\begin{figure}[!htbp]
\centering
    \captionsetup{ }
    \caption{Number of Characteristics}
    \caption*{\footnotesize This figure reports the number of firm characteristics in each of the six HXZ characteristic categories used in the empirical analysis, with counts displayed above the bars.}
    \vspace{8pt}
    \label{fig:number_of_characteristics}
    \includegraphics[width=0.88\textwidth]{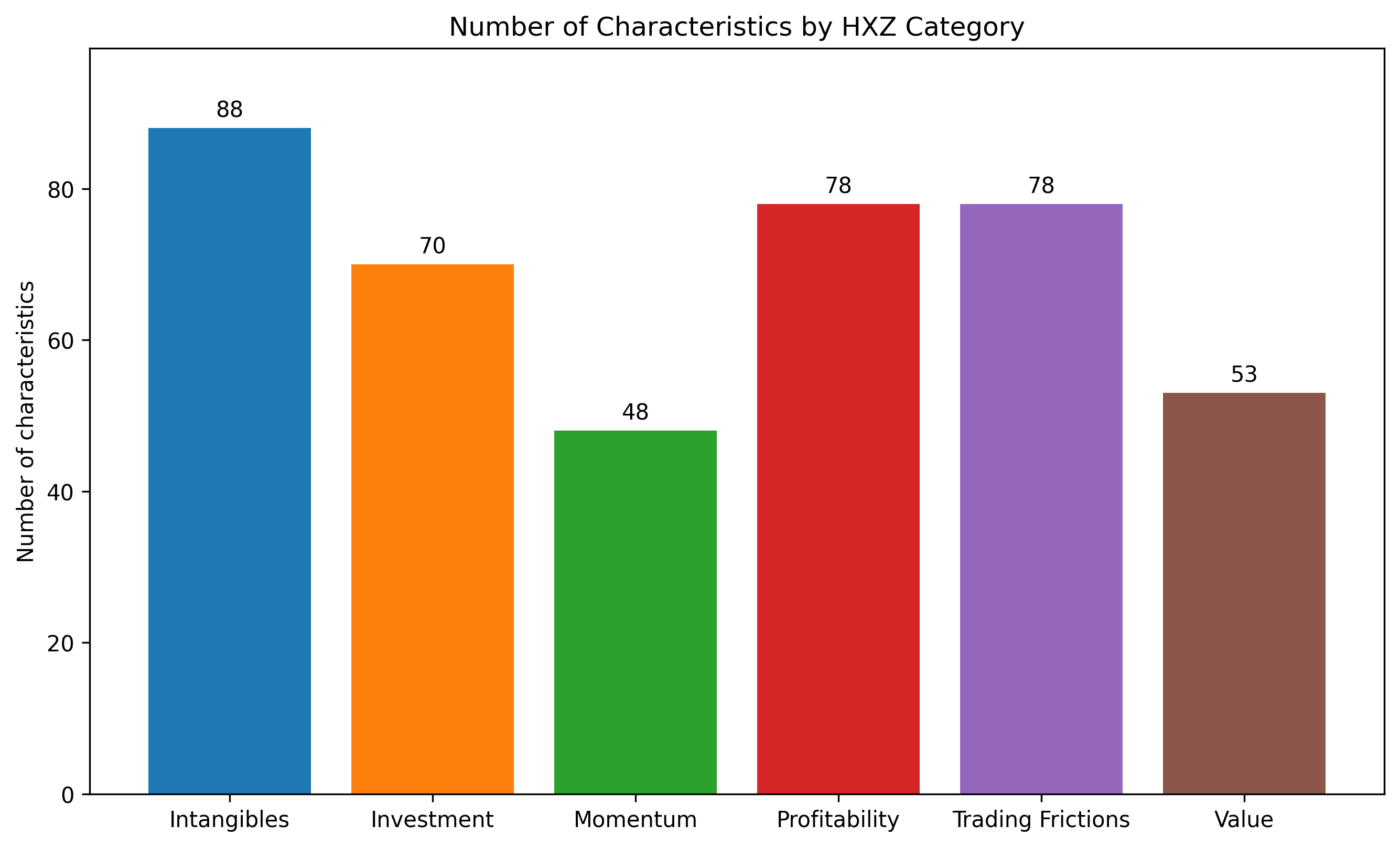}
    \vspace{8pt}
\end{figure}
\clearpage

\subsection{Rolling-Window Estimation}\label{app:rolling_window}

We decompose each attention and sentiment measure into four components: a platform-specific intercept, firm fixed effects, a component explained by firm characteristics, and an unexplained residual. The intercept and firm fixed effects are estimated using historical data, while the characteristic-explained component is obtained from a rolling out-of-sample Elastic Net model updated monthly. Our input panel begins on January 4, 2012. For each test month, we use up to 48 months of preceding observations, with the most recent nine months reserved for validation and the preceding 39 months for training. After selecting the optimal hyperparameters, we re-estimate the model using the combined training and validation samples to generate out-of-sample predictions for the test month.

To retain observations early in the sample, we allow shorter initial training windows while keeping the nine-month validation window fixed. We require at least 50,000 stock-day observations for training and 10,000 for validation, which allows the first out-of-sample decomposition in December 2012. The training window then gradually expands until January 2016, when the full 48 months of historical data first become available. Specifically, the January 2016 prediction uses January 2012–March 2015 for training and April–December 2015 for validation. From that point onward, we maintain a 39-month rolling training window and a nine-month validation window.

The social-media models are updated monthly, whereas the characteristic-based return forecast in Section~\ref{sec:return_horse_race} is updated quarterly. Both procedures use 39 months for training and nine months for validation before refitting on the full estimation window. The initial estimation and test dates are December 2012. January 2016 is the first test month with the full intended 48-month estimation window.

A signal observed on trading day $t$ predicts the open-to-open return from the open of day $t+1$ to the open of day $t+2$; hence, its return label becomes observable only at the open of day $t+2$. The rolling estimation sample therefore includes only observations whose return labels are observable by the relevant estimation date.

\begin{itemize}
    \item Step 1: Select parameter pair
\end{itemize}
Within the training window, we first remove firm and date fixed effects from both the dependent variable and each firm characteristic. Specifically, for the measure $Y^{p}_{i,d}$, we estimate:

\begin{equation} Y^{p}_{i,d}=\mu+\alpha_i+\delta_d+\widetilde{Y^{p}_{i,d}}, 
\end{equation}

where $\alpha_i$ and $\delta_d$ denote firm and date fixed effects, respectively. We apply the same two-way fixed-effect transformation separately to each characteristic $X_{j,i,d}$:

\begin{equation} X_{j,i,d}=\mu_j+\alpha_{j,i}+\delta_{j,d}+\widetilde{X}_{j,i,d}, \qquad j=1,\ldots,J. \end{equation}

The firm characteristics are standardized cross-sectionally by trading day before the fixed-effect transformation. We do not apply any additional standardization to the residualized characteristics $\widetilde{X}_{j,i,d}$, thereby preserving their scale after removing firm and date fixed effects. This avoids altering the relative regularization penalties through a further rescaling of the regressors.

We then fit an Elastic Net model relating the fixed-effect residuals of the measures to the fixed-effect residuals of characteristics:

\begin{equation} \widehat{\boldsymbol{\beta}}(\lambda,\rho)=\arg\min_{\boldsymbol{\beta}}\left\{\frac{1}{N_{\mathrm{train}}}\sum_{(i,d)\in\mathcal{T}_t}\left(\widetilde{Y}_{i,d}-\widetilde{\boldsymbol{X}}_{i,d}^{\prime}\boldsymbol{\beta}\right)^2+\lambda\left[\rho\lVert\boldsymbol{\beta}\rVert_1+\frac{1-\rho}{2}\lVert\boldsymbol{\beta}\rVert_2^2\right]\right\}. \end{equation}

$\lambda$ controls the overall degree of regularization, while $\rho$ determines the relative weighting of the L1 and L2 penalties. $\mathcal{T}_t$ denote the 39-month training sample, 

We select ($\lambda,\rho$) using the subsequent 9-month validation sample. For each candidate parameter pair, validation observations are transformed using fixed-effect estimates obtained exclusively from the training window, and prediction errors are evaluated in the original scale of the dependent variable. The selected parameter pair minimizes the validation mean-squared error.

For each candidate parameter pair, the predicted attention or sentiment measure in the validation sample is:

\begin{equation} \widehat{Y}_{i,d}^{\,p,\mathrm{val}}(\lambda,\rho)=\widehat{\mu}^{\,\mathrm{train}}+\widehat{\alpha}_{i}^{\,\mathrm{train}}+\widetilde{\boldsymbol{X}}_{i,d}^{\,\mathrm{val}\prime}\widehat{\boldsymbol{\beta}}(\lambda,\rho), \qquad (i,d)\in\mathcal{V}_t. \end{equation}

For each candidate pair $(\lambda,\rho)$, we transform the characteristics in the validation sample using information available at the prediction date. Specifically, the intercept and firm fixed effects of each characteristic are estimated exclusively from the training sample. Because the characteristics dated $d$ are constructed from information available by the close of the preceding trading day, their cross-sectional realizations are observable when the measure for date $d$ is predicted. We therefore also remove the validation-date fixed effect from each characteristic (For both X and Y, we assign a zero firm fixed effect to firms that are not observed in the estimation sample, effectively treating them as having the average firm-specific effect.). Formally:

\begin{equation}
\widetilde{\mathbf X}_{i,d}^{\,\mathrm{val}}
=\mathbf X_{i,d}^{\,\mathrm{val}}
-\widehat{\boldsymbol{\mu}}_{X}^{\,\mathrm{train}}
-
\widehat{\boldsymbol{\alpha}}_{i,X}^{\,\mathrm{train}}
-
\widehat{\boldsymbol{\delta}}_{d,X}^{\,\mathrm{val}},
\qquad
(i,d)\in\mathcal{V}_t .
\label{eq:x_val_transform}
\end{equation}

where $\mathcal{V}_t$ denotes the subsequent 9-month validation sample. 

\begin{itemize}
    \item Step 2: Re-estimate the Final Model
\end{itemize}
After selecting the hyperparameter pair $(\widehat{\lambda}_t,\widehat{\rho}_t)$, we combine the training and validation samples to form the 48-month final estimation sample, $\mathcal{E}_t=\mathcal{T}_t\cup\mathcal{V}_t$. Using $\mathcal{E}_t$, we re-estimate the two-way fixed effects for both the measure and each firm characteristic. Specifically, for the measure we estimate

\begin{equation}
Y_{i,d}^{p} = \mu_{t}^{\mathcal{E}} + \alpha_{i,t}^{\mathcal{E}} + \delta_{d,t}^{\mathcal{E}} + \widetilde{Y}_{i,d,t}^{p,\mathcal{E}}, \qquad (i,d)\in\mathcal{E}_t .
\end{equation}

\begin{equation}
X_{j,i,d} = \mu_{j,t}^{\mathcal{E}} + \alpha_{j,i,t}^{\mathcal{E}} + \delta_{j,d,t}^{\mathcal{E}} + \widetilde{X}_{j,i,d,t}^{\mathcal{E}}, \qquad j=1,\ldots,J, \quad (i,d)\in\mathcal{E}_t .
\end{equation}

We then re-estimate the Elastic Net coefficients on the fixed-effect residuals
over $\mathcal{E}_t$, holding the selected hyperparameters fixed:

\begin{equation}
\widehat{\boldsymbol{\beta}}_{t}^{\,\mathcal{E}}
=
\arg\min_{\boldsymbol{\beta}}
\left\{
\frac{1}{N_{\mathcal{E}_t}}
\sum_{(i,d)\in\mathcal{E}_t}
\left(
\widetilde{Y}_{i,d,t}^{p,\mathcal{E}}
-
\widetilde{\boldsymbol{X}}_{i,d,t}^{\mathcal{E}\prime}
\boldsymbol{\beta}
\right)^2
+
\widehat{\lambda}_t
\left[
\widehat{\rho}_t\|\boldsymbol{\beta}\|_1
+
\frac{1-\widehat{\rho}_t}{2}
\|\boldsymbol{\beta}\|_2^2
\right]
\right\}.
\end{equation}

\begin{itemize}
    \item Step 3: Out-of-Sample Decomposition of Attention and Sentiment
\end{itemize}

We next apply the final model to the immediately following one-month out-of-sample test set, denoted by $\mathcal{O}_t$. For each test-date observation, we first construct the fixed-effect-adjusted characteristic vector using the intercept and firm fixed effects estimated from $\mathcal{E}_t$. Because the characteristics dated $d$ are known at the prediction date, their test-date fixed effects can be computed from the contemporaneously observable cross section of characteristics. Thus,

\begin{equation}
\widetilde{\boldsymbol{X}}_{i,d,t}^{\,\mathrm{test}}
=
\boldsymbol{X}_{i,d}^{\,\mathrm{test}}
-
\widehat{\boldsymbol{\mu}}_{X,t}^{\,\mathcal{E}}
-
\widehat{\boldsymbol{\alpha}}_{i,X,t}^{\,\mathcal{E}}
-
\widehat{\boldsymbol{\delta}}_{d,X,t}^{\,\mathrm{test}},
\qquad
(i,d)\in\mathcal{O}_t .
\end{equation}

The out-of-sample characteristic-explained component of the measure is therefore:

\begin{equation}
\widehat{Y}_{i,d,t}^{\,p,\mathrm{Char}}
=
\widehat{\mu}_{y,t}^{\,\mathcal{E}}
+
\widehat{\alpha}_{i,y,t}^{\,\mathcal{E}}
+
\widetilde{\boldsymbol{X}}_{i,d,t}^{\,\mathrm{test}\prime}
\widehat{\boldsymbol{\beta}}_{t}^{\,\mathcal{E}},
\qquad
(i,d)\in\mathcal{O}_t .
\end{equation}

The test date fixed effect of the dependent variable is not included. Unlike the characteristics, the contemporaneous cross-section of the measure is unavailable at the prediction date, so its test-date fixed effect cannot be estimated without using information from the outcome being predicted. We therefore set the out-of-sample measure date effect to zero.

The residual component is the realized measure minus the full out-of-sample fitted value, including its estimated intercept and firm fixed effect:

\begin{equation}
Y_{i,d,t}^{\,p,\mathrm{Res}}
=
Y_{i,d}^{\,p,\mathrm{Raw}}
-
\widehat{Y}_{i,d,t}^{\,p,\mathrm{Char}},
\qquad
(i,d)\in\mathcal{O}_t .
\end{equation}

We then advance the entire procedure by one month and repeat the three steps throughout the sample. Consequently, both the characteristic-explained and residual components used in the subsequent asset-pricing tests are generated strictly out of sample: neither the test-month measure nor any future information enters fixed-effect estimation, hyperparameter selection, or Elastic Net estimation.

Note: Before implementing the rolling procedure, we impute missing values in the 415 firm characteristics using contemporaneous industry means, proceeding sequentially from the six-digit to the four-digit and two-digit industry classifications, and then using the contemporaneous market mean for any remaining missing observations. Each platform--measure model is estimated on its own maximum available sample rather than on the common intersection of Guba and Xueqiu attention and sentiment observations. Financial firms and firm-day observations from a firm's first ST or *ST designation onward, including periods after the designation is lifted, are excluded from the training, validation, and test samples.

\clearpage

\subsection{Two-Way Fixed-Effects Estimates}\label{app:twfe}
Equation~\eqref{eq:twfe_regression} presents the two-way fixed-effects (TWFE) specification used in the empirical analysis:

\begin{equation}
\begin{aligned}
AR_{i,t+1}
={}&\gamma_t+\lambda_i
+\sum_{p\in\{\mathrm{Guba},\mathrm{Xueqiu}\}}
\Big[
\beta_{1}^{p}Attention_{i,t}^{Char,p}
+\beta_{2}^{p}Attention_{i,t}^{FE,p}
+\beta_{3}^{p}Attention_{i,t}^{Res,p}\\
&+\beta_{4}^{p}Sentiment_{i,t}^{Char,p}
+\beta_{5}^{p}Sentiment_{i,t}^{FE,p}
+\beta_{6}^{p}Sentiment_{i,t}^{Res,p}\\
&+\sum_{\ell=1}^{10}\delta_{\ell}^{p}\,
\textit{Attention}_{i,t-\ell}^{p}
+\sum_{\ell=1}^{10}\phi_{\ell}^{p}\,
\textit{Sentiment}_{i,t-\ell}^{p}
\Big]
+\epsilon_{i,t+1}.
\end{aligned}
\label{eq:twfe_regression}
\end{equation}

Here, $\gamma_t$ and $\lambda_i$ denote date and firm fixed effects, respectively. The regression jointly includes the characteristic-explained, fixed-effect, and residual components of attention and sentiment from Guba and Xueqiu, together with the first ten lags of the raw attention and sentiment measures from both platforms. Unlike the daily Fama--MacBeth regressions in Equation~\eqref{eq:return_predictability}, the TWFE specification estimates common slope coefficients across trading days while controlling for time-invariant firm heterogeneity and market-wide shocks. All remaining variables are defined as in Equation~\eqref{eq:return_predictability}.




\begin{table}[!htbp]
\centering
\scriptsize
\caption{Contemporaneous and Predictive Relations between Attention and Sentiment and Returns (TWFE)}
\caption*{\scriptsize Notes: This table reports TWFE regressions examining the contemporaneous and predictive relations between raw and decomposed attention and sentiment and abnormal returns. Columns (1)--(4) use same-day abnormal return, $AR_{i,t}$, as the dependent variable, while Columns (5)--(8) use next-day abnormal return, $AR_{i,t+1}$. Abnormal returns are calculated as stock open-to-open returns minus the corresponding open-to-open returns on the CSI 500 Index and are expressed in percentage points. Within each set of four columns, the first specification includes raw attention and sentiment from both Guba and Xueqiu; the second and third separately include decomposed attention and sentiment from Guba and Xueqiu; and the fourth jointly includes the decomposed components from both platforms. The out-of-sample prediction from the rolling Elastic Net model is decomposed into the contribution of the 415 firm characteristics (Char.-explained) and the estimated intercept and firm fixed effect (FE). The residual component equals the observed measure minus its full fitted value. All explanatory variables are standardized within each trading day. All regressions include firm and date fixed effects and ten lags of attention and sentiment from the corresponding platform(s). Standard errors are two-way clustered by firm and trading date and reported in parentheses. *, **, and *** denote significance at the 10\%, 5\%, and 1\% levels, respectively.}
\label{tab:twfe_social_signals_current_future}
\fontsize{8}{8}\selectfont
\setlength{\tabcolsep}{3pt}
\renewcommand{\arraystretch}{0.4}
\resizebox{\textwidth}{!}{
\begin{tabular}{lcccccccc}
\toprule
& \multicolumn{4}{c}{Contemporaneous Return: $AR_{i,t}$ (\%)} & \multicolumn{4}{c}{Next-Day Return: $AR_{i,t+1}$ (\%)}\\
\cmidrule(lr){2-5}\cmidrule(lr){6-9}
Variable & (1) & (2) & (3) & (4) & (5) & (6) & (7) & (8)\\
\midrule

\multicolumn{9}{l}{\textit{Attention:}}\\
\cmidrule(lr){1-1}

Raw$^{Guba}$ $(z)$
& $-0.069^{***}$ & & & & $-0.069^{***}$ & & &\\
& $(0.012)$ & & & & $(0.012)$ & & &\\

Raw$^{Xueqiu}$ $(z)$
& $0.004$ & & & & $0.004$ & & &\\
& $(0.009)$ & & & & $(0.009)$ & & &\\

\hspace{2em}FE$^{Guba}$ $(z)$
& & $-0.042^{***}$ & & $-0.211^{***}$ & & $-0.072^{***}$ & & $-0.038^{***}$\\
& & $(0.008)$ & & $(0.014)$ & & $(0.007)$ & & $(0.012)$\\

\hspace{2em}Char.-explained$^{Guba}$ $(z)$
& & $0.020^{**}$ & & $0.212^{***}$ & & $-0.053^{***}$ & & $-0.027$\\
& & $(0.010)$ & & $(0.018)$ & & $(0.008)$ & & $(0.020)$\\

\hspace{2em}Residual$^{Guba}$ $(z)$
& & $-0.068^{***}$ & & $-0.153^{***}$ & & $-0.032^{***}$ & & $-0.049^{***}$\\
& & $(0.005)$ & & $(0.007)$ & & $(0.004)$ & & $(0.006)$\\

\hspace{2em}FE$^{Xueqiu}$ $(z)$
& & & $0.481^{***}$ & $0.476^{***}$ & & & $-0.089^{***}$ & $-0.068^{***}$\\
& & & $(0.013)$ & $(0.014)$ & & & $(0.010)$ & $(0.012)$\\

\hspace{2em}Char.-explained$^{Xueqiu}$ $(z)$
& & & $0.756^{***}$ & $-0.308^{***}$ & & & $-0.022^{**}$ & $0.031$\\
& & & $(0.012)$ & $(0.018)$ & & & $(0.009)$ & $(0.020)$\\

\hspace{2em}Residual$^{Xueqiu}$ $(z)$
& & & $0.207^{***}$ & $0.196^{***}$ & & & $0.011^{**}$ & $0.027^{***}$\\
& & & $(0.006)$ & $(0.005)$ & & & $(0.005)$ & $(0.005)$\\

\midrule
\multicolumn{9}{l}{\textit{Sentiment:}}\\
\cmidrule(lr){1-1}

Raw$^{Guba}$ $(z)$
& $0.013^{**}$ & & & & $0.013^{**}$ & & &\\
& $(0.005)$ & & & & $(0.005)$ & & &\\

Raw$^{Xueqiu}$ $(z)$
& $0.012^{***}$ & & & & $0.012^{***}$ & & &\\
& $(0.003)$ & & & & $(0.003)$ & & &\\

\hspace{2em}FE$^{Guba}$ $(z)$
& & $0.253^{***}$ & & $0.314^{***}$ & & $-0.011^{**}$ & & $0.009$\\
& & $(0.005)$ & & $(0.008)$ & & $(0.005)$ & & $(0.007)$\\

\hspace{2em}Char.-explained$^{Guba}$ $(z)$
& & $1.795^{***}$ & & $2.718^{***}$ & & $-0.023^{***}$ & & $-0.105^{***}$\\
& & $(0.009)$ & & $(0.020)$ & & $(0.008)$ & & $(0.017)$\\

\hspace{2em}Residual$^{Guba}$ $(z)$
& & $0.124^{***}$ & & $0.192^{***}$ & & $0.022^{***}$ & & $0.034^{***}$\\
& & $(0.002)$ & & $(0.004)$ & & $(0.002)$ & & $(0.003)$\\

\hspace{2em}FE$^{Xueqiu}$ $(z)$
& & & $0.278^{***}$ & $0.144^{***}$ & & & $-0.005$ & $-0.012^{**}$\\
& & & $(0.008)$ & $(0.008)$ & & & $(0.007)$ & $(0.006)$\\

\hspace{2em}Char.-explained$^{Xueqiu}$ $(z)$
& & & $1.536^{***}$ & $-0.734^{***}$ & & & $-0.010$ & $0.076^{***}$\\
& & & $(0.011)$ & $(0.017)$ & & & $(0.009)$ & $(0.015)$\\

\hspace{2em}Residual$^{Xueqiu}$ $(z)$
& & & $0.175^{***}$ & $0.107^{***}$ & & & $0.022^{***}$ & $0.019^{***}$\\
& & & $(0.004)$ & $(0.003)$ & & & $(0.003)$ & $(0.003)$\\

\midrule
Lag controls & Yes & Yes & Yes & Yes & Yes & Yes & Yes & Yes\\
Firm fixed effects & Yes & Yes & Yes & Yes & Yes & Yes & Yes & Yes\\
Date fixed effects & Yes & Yes & Yes & Yes & Yes & Yes & Yes & Yes\\
\midrule
Observations & 3,281,231 & 8,903,443 & 3,324,628 & 3,262,209 & 3,281,231 & 8,902,545 & 3,323,958 & 3,261,513\\
Trading days & 2,855 & 2,863 & 2,606 & 2,606 & 2,855 & 2,863 & 2,606 & 2,606\\
$R^2$ & 0.0474 & 0.5248 & 0.3984 & 0.5662 & 0.0474 & 0.0687 & 0.0473 & 0.0479\\
Adjusted $R^2$ & 0.0450 & 0.5243 & 0.3970 & 0.5651 & 0.0450 & 0.0679 & 0.0450 & 0.0455\\
\bottomrule
\end{tabular}}
\vspace{0.2cm}
\end{table}
The joint TWFE estimates preserve the opposing next-day $t+1$ associations of characteristic-explained sentiment: the coefficients are $-0.105$ percentage points on Guba and $0.076$ percentage points on Xueqiu, both significant at the 1\% level. The corresponding characteristic-explained attention coefficients are statistically insignificant. Thus, the robustness evidence is strongest for the cross-platform contrast in sentiment.

\clearpage

\subsection{Linear and Nonlinear Decomposition Models}
\label{app:nonlinear_models}

We examine whether nonlinear decomposition models provide incremental return-predictive information beyond the baseline Elastic Net decomposition. Specifically, we compare the out-of-sample characteristic-explained components from Elastic Net with those from three nonlinear models: Random Forest, Gradient Boosting, and XGBoost. Unlike Table~\ref{tab:horse_race_social_models}, which replaces the decomposition model one at a time to assess the robustness of the baseline findings, the present analysis jointly examines the baseline linear decomposition and the additional predictive information captured by nonlinear models.

A direct comparison of the characteristic-explained and residual components from both models introduces a multicollinearity problem. For each platform $p$ and social-media measure $s$, the two decompositions satisfy
\begin{equation}
\begin{aligned}
Y_{i,t}^{p,s}
&=Y_{i,t}^{FE,p,s}+Y_{i,t}^{Char,Lin,p,s}+Y_{i,t}^{Res,Lin,p,s}\\
&=Y_{i,t}^{FE,p,s}+Y_{i,t}^{Char,m,p,s}+Y_{i,t}^{Res,m,p,s},
\end{aligned}
\label{eq:horse_race_identity}
\end{equation}
where $p\in\{\mathrm{Guba},\mathrm{Xueqiu}\}$, $s\in\{Attention,Sentiment\}$, and $m\in\{RF,GB,XGB\}$ denotes the nonlinear decomposition model. The fixed-effect component, which includes the estimated intercept and firm fixed effect, is identical across decomposition models. Consequently, including the characteristic-explained and residual components from both models simultaneously creates exact linear dependence. Although separately winsorizing these components may break the accounting identity, substantial near-collinearity can remain.

To address this issue, we retain the fixed-effect, characteristic-explained, and residual components from the baseline Elastic Net model and construct an incremental nonlinear prediction for each platform and measure. We first calculate the difference between the nonlinear and linear characteristic-explained components:
\begin{equation}
D_{i,t}^{m,p,s}=Y_{i,t}^{Char,m,p,s}-Y_{i,t}^{Char,Lin,p,s}.
\label{eq:nonlinear_increment}
\end{equation}
Since the fixed-effect component is identical across decomposition models, this difference is equivalent to the difference between their full fitted values and captures the additional variation in the characteristic-explained component associated with the nonlinear model.

We then orthogonalize this difference with respect to the twelve Elastic Net components and the lagged social-media controls within each trading-day cross-section. Specifically, we estimate
\begin{equation}
\widetilde{D}_{i,t}^{m,p,s}=a_t^{m,p,s}+\boldsymbol{\pi}_t^{m,p,s\prime}\mathbf{B}_{i,t}+\boldsymbol{\kappa}_t^{m,p,s\prime}\mathbf{L}_{i,t}+v_{i,t}^{m,p,s},
\label{eq:nonlinear_orthogonal}
\end{equation}
where $\widetilde{D}_{i,t}^{m,p,s}$ denotes the winsorized and standardized prediction difference, $\mathbf{B}_{i,t}$ contains the twelve standardized Elastic Net fixed-effect, characteristic-explained, and residual components, and $\mathbf{L}_{i,t}$ contains the 40 standardized lagged attention and sentiment controls from both platforms. The residual $v_{i,t}^{m,p,s}$ represents the variation in nonlinear characteristic predictions that cannot be linearly explained by the baseline regressors. We standardize these residuals within each trading day to construct $Attention_{i,t}^{Incremental,m,p}$ and $Sentiment_{i,t}^{Incremental,m,p}$.

Following Equation~\ref{eq:return_predictability}, we augment the baseline return-prediction regression with the incremental nonlinear components:
\begin{equation}
\begin{aligned}
AR_{i,t+1}={}&\alpha_t+\sum_p\Big[
\beta_{1,t}^{p}Attention_{i,t}^{FE,p}
+\beta_{2,t}^{p}Attention_{i,t}^{Char,Lin,p}
+\beta_{3,t}^{p}Attention_{i,t}^{Res,Lin,p}\\
&
+\beta_{4,t}^{p}Sentiment_{i,t}^{FE,p}
+\beta_{5,t}^{p}Sentiment_{i,t}^{Char,Lin,p}
+\beta_{6,t}^{p}Sentiment_{i,t}^{Res,Lin,p}\\
&
+\beta_{7,t}^{m,p}Attention_{i,t}^{Incremental,m,p}
+\beta_{8,t}^{m,p}Sentiment_{i,t}^{Incremental,m,p}\\
&
+\sum_{\ell=1}^{10}\delta_{\ell,t}^{p}\,\textit{Attention}_{i,t-\ell}^{p}
+\sum_{\ell=1}^{10}\phi_{\ell,t}^{p}\,\textit{Sentiment}_{i,t-\ell}^{p}
\Big]+u_{i,t+1}^{m}.
\end{aligned}
\label{eq:nonlinear_horse_race}
\end{equation}
The specification jointly includes Guba and Xueqiu. The first six components for each platform correspond to the baseline Elastic Net decomposition, while the seventh and eighth capture incremental nonlinear characteristic predictions. Since the incremental components are orthogonal to the baseline regressors, their inclusion does not alter the estimated coefficients of the baseline components on the same regression sample. We estimate daily cross-sectional regressions and report the time-series averages of the Fama--MacBeth coefficients, using Newey--West standard errors with five lags. We additionally test whether the four incremental nonlinear coefficients are jointly zero and compare the average daily cross-sectional $R^2$ between the baseline and augmented models. Unlike the main specification, the analysis is restricted to the period starting in January 2016.

\begin{table}[!htbp]
\centering
\fontsize{8}{8}\selectfont
\setlength{\tabcolsep}{3pt}
\renewcommand{\arraystretch}{0.4}
\caption{Incremental Return Predictability of Nonlinear Decomposition Models}
\caption*{\footnotesize Notes: This table reports Fama--MacBeth regressions of next-day abnormal returns on the baseline Elastic Net decomposition and incremental predictions from nonlinear decomposition models. The dependent variable, $AR_{i,t+1}$, is the stock's open-to-open return from trading day $t+1$ to $t+2$ minus the corresponding open-to-open return on the CSI 500 Index, expressed in percentage points. Panel A reports the fixed-effect, characteristic-explained, and residual components from the baseline Elastic Net decomposition. Panel B reports the incremental nonlinear components constructed from Random Forest, Gradient Boosting, and XGBoost, respectively. Each incremental component is obtained by orthogonalizing the difference between nonlinear and Elastic Net characteristic-explained components with respect to all twelve Elastic Net components and 40 lagged social-media controls within each trading day. The fixed-effect component is identical across decomposition models. The dependent variable, baseline explanatory variables, and prediction differences are winsorized at the 1\% and 99\% levels within each trading day. Explanatory variables are standardized within each trading day, while the dependent variable is not standardized. All specifications include the first ten lags of Guba and Xueqiu attention and sentiment as controls and use the same regression sample. Baseline $R^2$ is the mean daily cross-sectional $R^2$ from the Elastic Net decomposition and lagged controls. Full $R^2$ additionally includes the four incremental nonlinear components. $\Delta R^2$ is the difference between these two measures. The joint Wald test evaluates whether the four incremental nonlinear coefficients are jointly zero. $t$-statistics in parentheses are based on Newey--West standard errors with five lags. ***, **, and * denote significance at the 1\%, 5\%, and 10\% levels, respectively.}
\label{tab:horse_race}
\begin{tabular}{lccc}
\toprule
Variable & Random Forest & Gradient Boosting & XGBoost\\
& (1) & (2) & (3)\\
\midrule
\multicolumn{4}{l}{\textit{Panel A: Elastic Net decomposition}}\\
\multicolumn{4}{l}{\textit{Attention:}}\\
\cmidrule(lr){1-1}
FE$^{Guba}$ $(z)$ & -0.002 & -0.002 & -0.002\\
& (-0.25) & (-0.25) & (-0.25)\\
Char.-explained$^{Guba}$ $(z)$ & -0.004 & -0.004 & -0.004\\
& (-0.26) & (-0.26) & (-0.26)\\
Residual$^{Guba}$ $(z)$ & -0.029*** & -0.029*** & -0.029***\\
& (-7.85) & (-7.85) & (-7.85)\\
FE$^{Xueqiu}$ $(z)$ & 0.015* & 0.015* & 0.015*\\
& (1.74) & (1.74) & (1.74)\\
Char.-explained$^{Xueqiu}$ $(z)$ & -0.001 & -0.001 & -0.001\\
& (-0.08) & (-0.08) & (-0.08)\\
Residual$^{Xueqiu}$ $(z)$ & 0.005 & 0.005 & 0.005\\
& (1.51) & (1.51) & (1.51)\\
\multicolumn{4}{l}{\textit{Sentiment:}}\\
\cmidrule(lr){1-1}
FE$^{Guba}$ $(z)$ & 0.004 & 0.004 & 0.004\\
& (1.28) & (1.28) & (1.28)\\
Char.-explained$^{Guba}$ $(z)$ & -0.074*** & -0.074*** & -0.074***\\
& (-6.34) & (-6.34) & (-6.34)\\
Residual$^{Guba}$ $(z)$ & 0.006*** & 0.006*** & 0.006***\\
& (2.78) & (2.78) & (2.78)\\
FE$^{Xueqiu}$ $(z)$ & 0.011** & 0.011** & 0.011**\\
& (2.49) & (2.49) & (2.49)\\
Char.-explained$^{Xueqiu}$ $(z)$ & 0.072*** & 0.072*** & 0.072***\\
& (6.61) & (6.61) & (6.61)\\
Residual$^{Xueqiu}$ $(z)$ & 0.004* & 0.004* & 0.004*\\
& (1.91) & (1.91) & (1.91)\\
\midrule
\multicolumn{4}{l}{\textit{Panel B: Incremental nonlinear predictions}}\\
\multicolumn{4}{l}{\textit{Attention:}}\\
\cmidrule(lr){1-1}
Incremental$^{Guba}$ $(z)$ & 0.005 & 0.012*** & 0.009***\\
& (1.26) & (3.17) & (2.58)\\
Incremental$^{Xueqiu}$ $(z)$ & -0.007* & -0.009*** & -0.003\\
& (-1.74) & (-2.59) & (-0.95)\\
\multicolumn{4}{l}{\textit{Sentiment:}}\\
\cmidrule(lr){1-1}
Incremental$^{Guba}$ $(z)$ & 0.003 & 0.000 & 0.000\\
& (0.75) & (0.11) & (0.05)\\
Incremental$^{Xueqiu}$ $(z)$ & -0.015*** & -0.006** & -0.006**\\
& (-3.91) & (-2.09) & (-2.26)\\
\midrule
Lag controls & Yes & Yes & Yes\\
Observation days & 2,110 & 2,110 & 2,110\\
Average daily observations & 1,410 & 1,410 & 1,410\\
\midrule
Baseline $R^2$ & 0.144 & 0.144 & 0.144\\
Full $R^2$ & 0.154 & 0.153 & 0.152\\
$\Delta R^2$ & 0.011 & 0.009 & 0.009\\
Joint Wald test ($p$-value) & $1.02\times10^{-4}$ & $6.95\times10^{-5}$ & $9.04\times10^{-4}$\\
\bottomrule
\end{tabular}
\end{table}

Table~\ref{tab:horse_race} reports the results of the joint comparison between the baseline Elastic Net decomposition and the incremental characteristic predictions from nonlinear models. The baseline specification achieves an average daily cross-sectional $R^2$ of 0.144. Adding the incremental nonlinear components increases the $R^2$ to 0.154 for Random Forest, 0.153 for Gradient Boosting, and 0.152 for XGBoost, corresponding to improvements of approximately 0.9--1.1 percentage points. Although the four incremental components are jointly statistically significant across all three models, they account for only 5.7\%--6.9\% of the explanatory power of the full specifications. Thus, the baseline Elastic Net decomposition and lagged controls already account for approximately 93\%--94\% of the variation explained by the augmented models, indicating that the additional explanatory contribution of nonlinear models is relatively modest. The improvements in average daily adjusted $R^2$ are also positive but smaller, ranging from 0.6 to 0.8 percentage points.

Examining individual components, the baseline Elastic Net decomposition exhibits particularly large cross-platform differences in the return predictability of characteristic-explained sentiment. The corresponding coefficients are $-0.074$ for Guba and 0.072 for Xueqiu, both statistically significant at the 1\% level. For the incremental nonlinear components, the attention coefficients are positive for Guba and negative for Xueqiu across all three models, although their statistical significance varies across models. For sentiment, the incremental Guba component has small, statistically insignificant coefficients across all three models, whereas the corresponding Xueqiu component consistently has negative, statistically significant coefficients ranging from $-0.015$ to $-0.006$. These findings suggest that nonlinear models capture some additional platform-specific return-relevant variation, although the magnitude of their incremental sentiment coefficients is considerably smaller than that of the baseline characteristic-explained sentiment coefficients.

Overall, the findings indicate that the baseline linear decomposition provides a parsimonious framework for characterizing the return-predictive relationships of social-media attention and sentiment. While nonlinear models identify statistically significant incremental associations, the improvements in cross-sectional explanatory power are modest relative to the baseline specification. This supports retaining Elastic Net as the primary decomposition approach, while more flexible nonlinear models can capture additional information not fully summarized by the linear benchmark.

\clearpage

\subsection{Residual Attention and Sentiment and Next-Day Trading Activity}
\label{app:residual_trading}

The residual components of social-media attention and sentiment capture variation left unexplained by the prediction model, which includes firm characteristics and estimated firm fixed effects. Given that residual components, to some extent, predict subsequent returns, we examine whether residual attention and sentiment are systematically related to subsequent trading activity. Specifically, we estimate the following model:

\begin{equation}
\begin{aligned}
\mathrm{TradingOutcome}_{i,t+1}
={}& \alpha_i+\delta_t +\sum_{p\in\{\mathrm{Guba},\mathrm{Xueqiu}\}}
\left(
\beta_A^p \mathrm{Attention}_{i,t}^{\mathrm{Res},p}
+
\beta_S^p \mathrm{Sentiment}_{i,t}^{\mathrm{Res},p}
\right) \\
&+\sum_{p\in\{\mathrm{Guba},\mathrm{Xueqiu}\}}
\left(
\sum_{\ell=1}^{10}\delta_{\ell,t}\,\textit{Attention}_{i,t-\ell}^{p}
+\sum_{\ell=1}^{10}\phi_{\ell,t}\,\textit{Sentiment}_{i,t-\ell}^{p}
\right) \\
&+\gamma\,\mathrm{TradingOutcome}_{i,t}
+\varepsilon_{i,t+1}.
\end{aligned}
\label{eq:residual_future_trading}
\end{equation}

$\mathrm{TradingOutcome}_{i,t+1}$ denotes next-day turnover, log trading volume, Parkinson volatility, or log Amihud illiquidity. The controls include the first ten lags of attention, sentiment from both platforms, and the contemporaneous value of the corresponding trading outcome, and $\alpha_i$ and $\delta_t$ denote firm and date fixed effects, respectively.

Table~\ref{tab:joint_residual_future_trading} reports the results. Residual attention is positively associated with subsequent trading activity on both platforms. For Guba, a one-standard-deviation increase in residual attention is associated with 0.078 standard deviations higher next-day turnover, 0.073 higher trading volume, and 0.132 higher volatility; the association with illiquidity is much smaller at 0.012. For Xueqiu, the corresponding coefficients are 0.104, 0.059, 0.187, and 0.009.

Residual sentiment is also associated with next-day trading conditions, but with smaller magnitudes. For Guba, a one-standard-deviation increase in residual sentiment is associated with 0.029 standard deviations higher turnover, 0.020 higher volume, and 0.056 higher volatility, while illiquidity decreases by 0.002 standard deviations. The corresponding Xueqiu coefficients are 0.019, 0.010, 0.025, and $-0.006$. Residual sentiment has a weaker effect than residual attention, maybe because sentiment is directional rather than an intensity measure. These results suggest that residual components likely reflect short-run online demand, attention shocks, or sentiment-driven trading. 

In contrast, residual sentiment exhibits generally weaker associations with trading activity. This difference is consistent with attention capturing the intensity of investor engagement, whereas sentiment reflects the direction of expressed views, which may not translate directly into greater trading activity. Overall, these findings suggest that social-media variation unexplained by firm characteristics and estimated firm fixed effects is not necessarily uninformative, but may reflect time-varying investor engagement associated with short-term trading activity and price fluctuations.

Overall, the results show that the residual components, which capture variation in attention and sentiment left unexplained by the prediction model, are systematically related to subsequent market activity, although the magnitude of these relations varies across measures, outcomes, and platforms.

\begin{table}[!htbp]
\centering
\footnotesize
\caption{Residual Attention and Sentiment and Future Trading Activity}
\caption*{\textit{Notes:} This table reports stock-day panel TWFE regressions examining the association between residual attention and sentiment from Guba and Xueqiu and next-day trading activity. All four residual measures enter each specification simultaneously. The dependent variables are next-day turnover, log trading volume, Parkinson volatility, and log Amihud illiquidity. Parkinson volatility is calculated using the daily high and low stock prices as $\sqrt{[\ln(H_{i,t}/L_{i,t})]^2/(4\ln 2)}$, where $H_{i,t}$ and $L_{i,t}$ denote the highest and lowest prices of stock $i$ on day $t$, respectively. All dependent variables and residual attention and sentiment are standardized within date. Each regression includes ten lags of attention and sentiment from both platforms, the contemporaneous value of the corresponding trading-activity outcome, and firm and date fixed effects. Standard errors in parentheses are two-way clustered by stock and date. ***, **, and * denote statistical significance at the 1\%, 5\%, and 10\% levels, respectively.}
\label{tab:joint_residual_future_trading}
\begin{tabular}{lcccc}
\toprule
Variable & Turnover$_{t+1}$ & Volume$_{t+1}$ & Volatility$_{t+1}$ & Illiquidity$_{t+1}$ \\
&(1)&(2)&(3)&(4)\\
\midrule
\multicolumn{5}{l}{\textit{Attention:}} \\
\cmidrule(lr){1-1}
Residual$^{\mathrm{Guba}}$ $(z)$ & 0.078*** & 0.073*** & 0.132*** & 0.012*** \\
& (0.002) & (0.001) & (0.003) & (0.002) \\
Residual$^{\mathrm{Xueqiu}}$ $(z)$ & 0.104*** & 0.059*** & 0.187*** & 0.009*** \\
& (0.002) & (0.001) & (0.003) & (0.001) \\
\multicolumn{5}{l}{\textit{Sentiment:}} \\
\cmidrule(lr){1-1}
Residual$^{\mathrm{Guba}}$ $(z)$ & 0.029*** & 0.020*** & 0.056*** & -0.002* \\
& (0.001) & (0.001) & (0.003) & (0.001) \\
Residual$^{\mathrm{Xueqiu}}$ $(z)$ & 0.019*** & 0.010*** & 0.025*** & -0.006*** \\
& (0.001) & (0.000) & (0.001) & (0.001) \\
\midrule
Lag controls & Yes & Yes & Yes & Yes \\
Contemporaneous outcome control & Yes & Yes & Yes & Yes \\
Firm fixed effects & Yes & Yes & Yes & Yes \\
Date fixed effects & Yes & Yes & Yes & Yes \\
Observations & 2,283,802 & 2,283,802 & 2,261,583 & 2,207,558 \\
$R^2$ & 0.829 & 0.888 & 0.400 & 0.369 \\
Within $R^2$ & 0.719 & 0.764 & 0.262 & 0.113 \\
\bottomrule
\end{tabular}
\end{table}

\clearpage

\subsection{Characteristic Groups and Return Prediction}\label{app:characteristic_components}

This section details the construction of the characteristic-group contributions and their associations with future stock returns.

We group the 415 firm characteristics into six categories following \cite{hou2017replicating}: Intangibles, Investment, Momentum, Profitability, Trading Frictions, and Value. For each platform and measure, we aggregate the fitted contributions of individual characteristics within each group to construct six group-specific components.

Specifically, we use the coefficients estimated from the full 415-characteristic rolling Elastic Net model, rather than estimating separate models for each characteristic group. For stock $i$ on trading day $t$, the out-of-sample fitted contribution of group $g$ is

\begin{equation}
C_{i,t}^{p,s,g}=\sum_{j\in\mathcal{G}_{g}}\widetilde{X}_{j,i,t}^{\,\mathrm{test}}\widehat{\beta}_{j,t}^{\,p,s},
\label{eq:group_yhat}
\end{equation}

where $p\in\{\mathrm{Guba},\mathrm{Xueqiu}\}$ indexes the platform, $s\in\{\mathrm{Attention},\mathrm{Sentiment}\}$ indexes the attention or sentiment measure, and $\mathcal{G}_{g}$ denotes the set of characteristics belonging to group $g$. $\widetilde{X}_{j,i,t}^{\,\mathrm{test}}$ is characteristic $j$ transformed exactly as in the baseline out-of-sample prediction procedure, and $\widehat{\beta}_{j,t}^{\,p,s}$ is the corresponding coefficient estimated from the full 415-characteristic Elastic Net model using the rolling estimation window applicable to date $t$.

The characteristic-explained component in the baseline decomposition also includes the out-of-sample fixed-effect contribution:

\begin{equation}
\widehat{Y}_{i,t}^{\,p,s,\mathrm{Char}}=FEComp_{i,t}^{p,s}+\sum_{g=1}^{6}C_{i,t}^{p,s,g},
\label{eq:group_char_decomposition}
\end{equation}

where

\begin{equation}
FEComp_{i,t}^{p,s}=\widehat{\mu}_{y,t}^{\,p,s,\mathcal{E}}+\widehat{\alpha}_{i,y,t}^{\,p,s,\mathcal{E}}.
\end{equation}

Thus, the six group contributions sum to the characteristic-only portion of the fitted prediction, while the fixed-effect contribution is retained separately. This additive relationship holds for the original group contributions before further standardization.

We next examine whether these characteristic groups have distinct implications for future returns. The specification follows the structure of the joint-platform baseline return-predictability regression in Table~\ref{tab:fmb_social_signals} and the dynamic analysis of Figure~\ref{fig:car_social_signals}, except that each characteristic-only component is replaced by its six group-specific contributions. To facilitate comparisons of economic magnitudes, we standardize all explanatory variables, including the characteristic-group contributions, fixed-effect components, residual components, and lagged social-media controls, within each trading day using the horizon-specific estimation sample. No additional winsorization is applied at this regression stage, and cumulative abnormal returns remain in percentage points.

For example, each characteristic-group contribution is standardized as

\begin{equation}
\mathrm{z}(C_{i,t}^{p,s,g})
=
\frac{
C_{i,t}^{p,s,g}
-\operatorname{Mean}_{i}(C_{i,t}^{p,s,g})
}{
\operatorname{SD}_{i}(C_{i,t}^{p,s,g})
},
\label{eq:group_zscore}
\end{equation}

where the cross-sectional mean and standard deviation are calculated using stocks included in the regression on day $t$ for horizon $h$. The same standardization procedure is applied separately to all other explanatory variables. Importantly, the original group contributions retain their additive relationship with the characteristic-only prediction, whereas their individually standardized counterparts do not necessarily preserve this identity.

We then estimate the following daily cross-sectional regression:

\begin{equation}
\begin{aligned}
CAR_{i,t}^{(h)}={}&a_t^{(h)}
+\sum_{p}\sum_{s}\sum_{g=1}^{6}
\gamma_{g,t}^{p,s,(h)}\mathrm{z}(C_{i,t}^{p,s,g})
+\sum_{p}\sum_{s}\phi_t^{p,s,(h)}\mathrm{z}(FEComp_{i,t}^{p,s})
+\sum_{p}\sum_{s}\rho_t^{p,s,(h)}\mathrm{z}(Y_{i,t}^{p,s,\mathrm{Res}})\\
&+\sum_{p}\sum_{\ell=1}^{10}
\delta_{\ell,t}^{p,(h)}\mathrm{z}(Attention_{i,t-\ell}^{p})
+\sum_{p}\sum_{\ell=1}^{10}
\psi_{\ell,t}^{p,(h)}\mathrm{z}(Sentiment_{i,t-\ell}^{p})
+\epsilon_{i,t}^{(h)}.
\end{aligned}
\label{eq:group_return_prediction}
\end{equation}

The main regression jointly includes the 24 standardized characteristic-group contributions corresponding to six groups for each of the two platforms and two measures, together with the four standardized fixed-effect components, four standardized residual components, and 40 standardized platform-specific lagged attention and sentiment controls.

For each horizon $h$, we follow the Fama--MacBeth procedure and average the daily cross-sectional coefficients over time. Since all explanatory variables are standardized before estimation, $\gamma_{g,t}^{p,s,(h)}$ directly captures the conditional association between future cumulative abnormal returns and a one-standard-deviation increase in the contribution of characteristic group $g$ on day $t$, controlling for the other characteristic groups, fixed-effect and residual components, and lagged social-media measures. Specifically, we report

\begin{equation}
\widetilde{\gamma}_{g}^{p,s,(h)}
=\frac{1}{T_h}\sum_{t=1}^{T_h}
\gamma_{g,t}^{p,s,(h)},
\label{eq:group_1sd_effect}
\end{equation}

where $T_h$ denotes the number of trading days for which the Fama--MacBeth cross-sectional regressions are estimated at horizon $h$. We construct 90\% confidence intervals using Newey--West standard errors with $h-1$ lags, calculated directly from the time series of daily coefficients. These coefficients represent group-specific conditional associations rather than an additive attribution of the aggregate return coefficient.

Tracing these Fama--MacBeth coefficients over horizons $h=1,\ldots,60$ shows how the return predictability associated with each characteristic group evolves over subsequent trading days.

\clearpage

\subsection{Principal-Component Analysis of Characteristics}\label{app:pca}

There is still big heterogeneity within the \cite{hou2017replicating} six broad characteristic groups, which contain characteristics capturing different aspects of firm fundamentals, while some characteristics measure closely related attributes. To characterize how different investor platforms map similar underlying firm characteristics to different attention and sentiment, we first adopt a hierarchical classification of the 415 firm characteristics, organizing them into 66 more homogeneous subgroups nested within these six broad categories. Each of the classification groups of variables captures closely related economic concepts, such as analyst revisions, earnings surprises, operating profitability, inventory investment, and trading liquidity, while separating characteristics that fall within the same broad categories defined in \citep{hou2017replicating} but reflect distinct underlying mechanisms.

We then reduce the 415 dimensionality of the firm characteristics into 66 aspects using principal component analysis (PCA) to construct latent characteristics.\footnote{Before applying PCA, we align the economic direction of characteristics that capture the same underlying economic dimension but are constructed in opposite directions. For example, a higher Altman Z-score indicates lower financial distress, whereas a higher O-score indicates greater distress; we reverse the latter so that higher values of both measures correspond to stronger financial condition. We similarly reverse illiquidity relative to trading volume so that higher values indicate greater liquidity, and reverse net equity financing relative to net payout yield so that higher values indicate greater net payout. Characteristics without a natural directional counterpart retain their original signs. This normalization facilitates the interpretation of within-group PCA loadings by preventing differences in variable construction from mechanically generating opposite loading signs.}  The PCA exercise complements the six-group return analysis by describing  differences in how the two platforms weight the same firm characteristics within narrower characteristic categories. We conduct PCA separately within each characteristic group and retain only the first principal component (PC1) from each group for the subsequent analysis. Table~\ref{tab:pca_variance} shows that PC1 captures 70.7\% of variation in R\&D-adjusted profitability but only 15.1\% in asset and capital-expenditure investment. A loading on PC1 should therefore be interpreted as an association with the group's leading dimension rather than with all information contained in that group. This is a insample full-sample descriptive exercise. Loading on PC1 present the association with the group's leading dimension.

The 66 group-level PC1s are then included jointly in a single OLS regression for each platform. Thus, the estimated coefficients capture the conditional association between each group’s leading latent dimension and the corresponding social-media signal, holding the other group-level components fixed.

\begin{itemize}
    \item Step 1: Residualizing features
\end{itemize}

To focus on time-varying firm characteristics rather than persistent firm characteristic differences or common market movements, we remove firm and date fixed effects from each characteristic:

\begin{equation}
X_{j,i,t}=\alpha_i+\delta_t+\widetilde{X}_{j,i,t},
\end{equation}

where $X_{j,i,t}$ denotes characteristic $j$ for firm $i$ on date $t$, $\alpha_i$ and $\delta_t$ represent firm and date fixed effects, respectively, and $\widetilde{X}_{j,it}$ is the residualized characteristic used in the PCA. Each characteristic is standardized using the pooled sample of firm-day observations with available attention and sentiment across the two platforms.

\begin{itemize}
    \item Step 2: Construction of the first principal component for each subgroup
\end{itemize}

For each of the 66 characteristic subgroups, we conduct PCA on the standardized, residualized characteristics using the common sample covering both Xueqiu and Guba. We retain only the first principal component (PC1), which captures the largest share of within-subgroup variation:

\begin{equation}
PC1_{g,i,t}=\sum_{j\in g}w_{g,j,1}Z_{j,i,t},
\end{equation}

where $Z_{j,i,t}$ denotes the standardized, residualized characteristic $j$, and $w_{g,j,1}$ is its weight in the first principal component of subgroup $g$. The resulting 66 components are constructed identically for both platforms. Although Table~\ref{tab:pca_variance} reports the variance explained by the first three principal components for descriptive purposes, only PC1 from each subgroup enters the subsequent regressions.

\begin{itemize}
    \item Step 3: Platform-specific associations with latent characteristics
\end{itemize}

We jointly include the first principal components from all 66 characteristic subgroups in an OLS regression:

\begin{equation}
Y_{i,t}^{p,s}
=
\alpha^{p,s}
+
\sum_{g=1}^{66}
\gamma_g^{p,s}PC1_{g,i,t}
+
\varepsilon_{i,t}^{p,s},
\end{equation}

where $p\in\{\mathrm{Xueqiu},\mathrm{Guba}\}$ denotes the platform, $s\in\{\mathrm{Attention},\mathrm{Sentiment}\}$ denotes the social-media measure, and $PC1_{g,i,t}$ is the first principal component of characteristic subgroup $g$. Social signal is $Y_{i,t}^{p,s}$ are first remove FE, and use zscore to standarized the residualized part. The coefficient $\gamma_g^{p,s}$ captures the conditional association between the subgroup's leading latent characteristic and the corresponding platform-specific attention or sentiment measure, holding the other 65 subgroup components constant. Because all platforms use the same principal components constructed from the common sample, differences in these coefficients reflect differences in how the two platforms' social-media signals are associated with the same underlying characteristic dimensions.
\footnote{Since principal component signs are arbitrary, we orient each first principal component so that it is positively correlated with the equal-weighted average of the standardized, direction-adjusted characteristics within the group. The orientation is determined separately within each characteristic group.} 

\begin{itemize}
    \item Step 4: Cross-platform differences in latent characteristic associations
\end{itemize}

For each attention or sentiment measure, we calculate the difference in the estimated coefficients between Xueqiu and Guba:

\begin{equation}
\Delta\gamma_g^s
=
\gamma_g^{\mathrm{Xueqiu},s}
-
\gamma_g^{\mathrm{Guba},s}.
\end{equation}

A positive value indicates that the corresponding latent characteristic has a stronger positive (or weaker negative) association with the social-media measure on Xueqiu than on Guba, while a negative value indicates the opposite.

We then calculate the firm-day-level contribution of each subgroup's leading latent characteristic to the predicted cross-platform difference:

\begin{equation}
Contribution_{g,i,t}^{s}
=
\Delta\gamma_g^{s}\times PC1_{g,i,t}.
\end{equation}

To compare the magnitudes across characteristic subgroups, we express the cross-platform coefficient differences in terms of a one-standard-deviation increase in the corresponding PC1:

\begin{equation}
D_g^{s}
=
\Delta\gamma_g^{s}\times\operatorname{SD}(PC1_g).
\end{equation}

\begin{figure}
\centering
\caption{Characteristic Contributions of PC1 to Attention and Sentiment Across Platforms}
\caption*{Notes: This figure shows cross-platform differences in the loadings on the first principal component (PC1) constructed for each of the 66 narrowly defined characteristic groups. Within each group, the constituent characteristics are direction-adjusted to ensure a common economic orientation, residualized with respect to firm and date fixed effects, and standardized before PCA. Because the sign of a principal component is arbitrary, PC1 is oriented to be positively correlated with the equal-weighted average of the standardized, direction-adjusted characteristics within the group. For each platform and attention or sentiment measure, we estimate the loading of the attention or sentiment measure on the corresponding oriented PC1 and define the cross-platform loading difference as $\Delta\gamma_g=\gamma_g^{\mathrm{Xueqiu}}-\gamma_g^{\mathrm{Guba}}$. Each bar reports $\Delta\gamma_g \times \mathrm{SD}(PC1_g)$, representing the implied change in the Xueqiu-minus-Guban attention or sentiment measure associated with a one-standard-deviation increase in the corresponding oriented PC1. Positive values indicate that more favorable realizations of the latent characteristic are associated with a larger attention or sentiment measure on Xueqiu relative to Guba, whereas negative values indicate the opposite. Panel (a) reports attention and Panel (b) sentiment. The figure displays the 50 characteristic groups with the largest absolute cross-platform differences. Colors indicate the broad characteristic categories to which the narrowly defined groups belong.}
\vspace{10pt}
\begin{subfigure}[t]{0.48\textwidth}
    \centering
    \includegraphics[width=\textwidth]{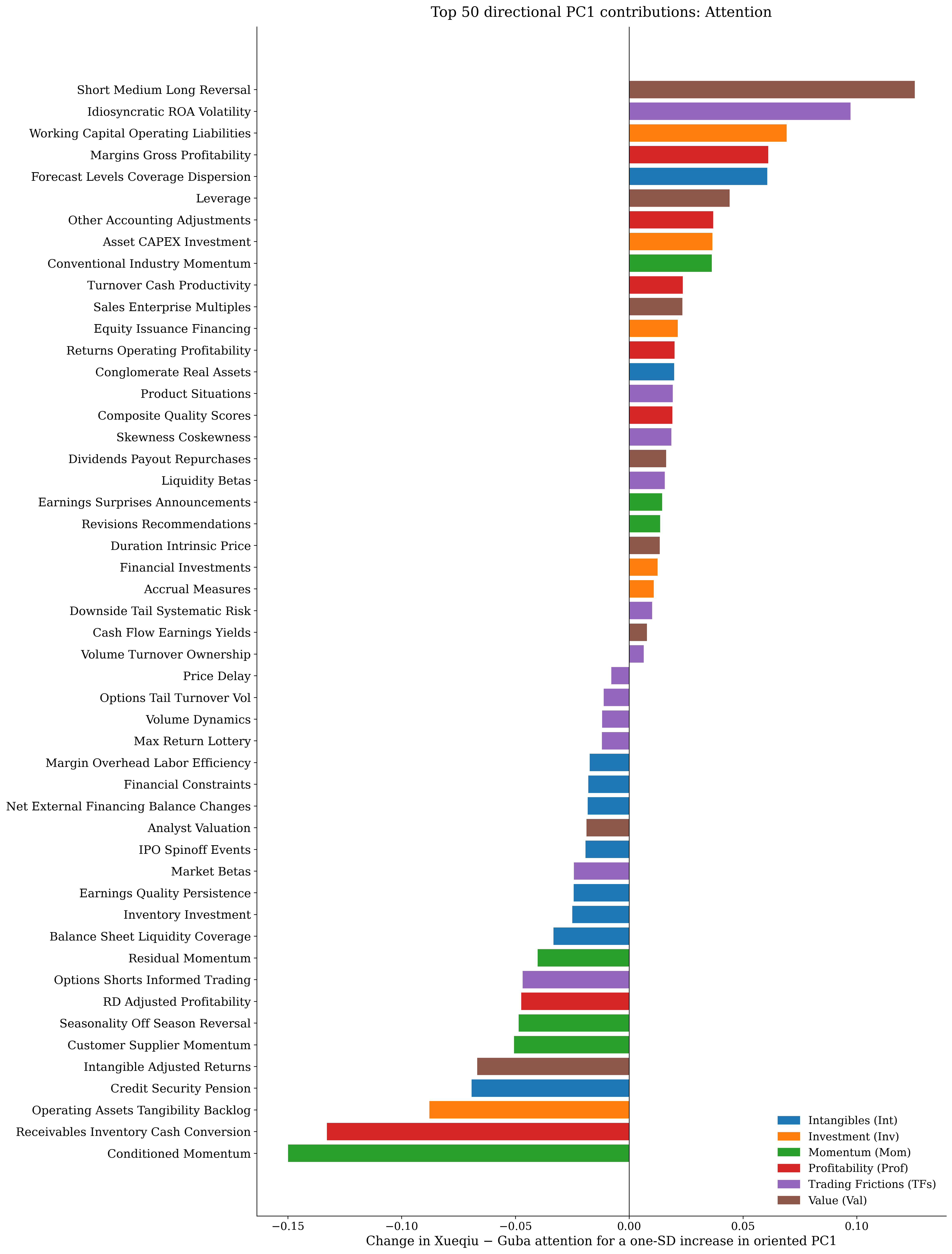}
    \caption{Attention}
    \label{fig:pca_char_contribution_attention}
\end{subfigure}
\hfill
\begin{subfigure}[t]{0.48\textwidth}
    \centering
    \includegraphics[width=\textwidth]{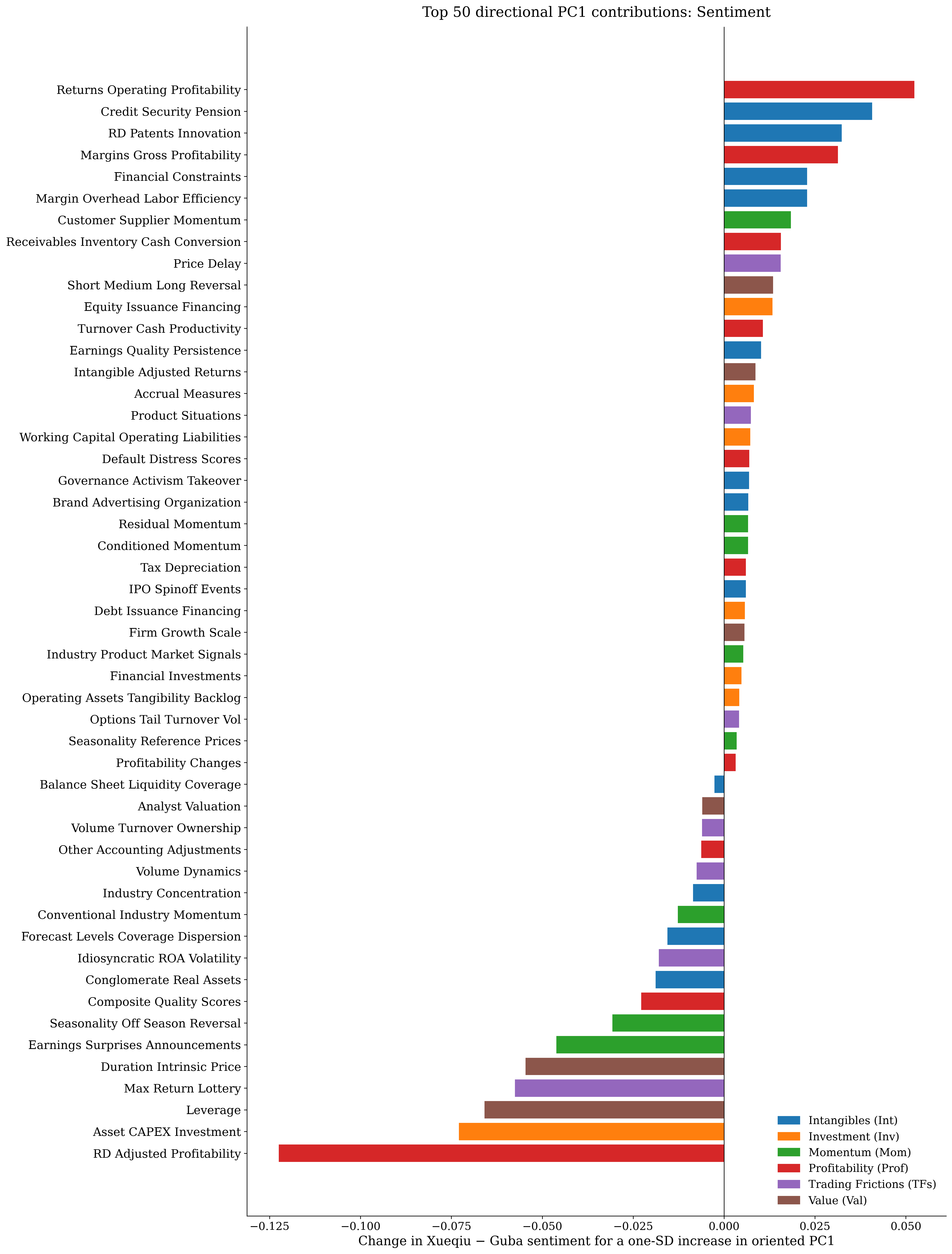}
    \caption{Sentiment}
    \label{fig:pca_char_contribution_sentiment}
\end{subfigure}
\label{fig:PCA_group_contribution_difference}
\end{figure}

This measure captures the difference between the two platforms in the predicted attention or sentiment response associated with a one-standard-deviation increase in a subgroup's leading latent dimension, conditional on the remaining subgroup components. Figure~\ref{fig:PCA_group_contribution_difference} reports these standardized cross-platform differences for the 50 subgroups with the largest absolute values.

This decomposition separates cross-platform differences into two components: (i) differences in platform-specific latent characteristic weights, $\Delta\gamma_g^{s}$, and (ii) firm-level exposure to each latent characteristic, $\operatorname{SD}(PC1_g)$. Therefore, the contribution measure identifies which economic characteristics explain why the same firm receives different levels of attention or sentiment across investor platforms.

Tables~\ref{tab:pc1_loadings_attention} and~\ref{tab:pc1_loadings_sentiment} provide further insights into which individual characteristics dominate the selected latent dimensions. For attention, the leading positive reversal dimension loads positively on long-, short-, and medium-term reversal measures, while the idiosyncratic volatility dimension is primarily driven by idiosyncratic risk measures estimated using alternative asset pricing models. The leading negative conditioned momentum dimension loads heavily on momentum among high-volume and junk stocks, while the receivables and inventory dimension is primarily driven by sales-to-receivables and sales-to-inventory ratios. For sentiment, the positive operating profitability dimension is dominated by conventional measures of operating profits relative to book equity, whereas the negative R\&D-adjusted profitability dimension loads heavily on R\&D-adjusted operating profits relative to lagged assets. The negative earnings surprise dimension is primarily driven by earnings surprises, earnings surprise streaks, and revenue surprises. Notably, the contrasting patterns for conventional and R\&D-adjusted profitability suggest that cross-platform sentiment differences vary even across closely related measures of firm profitability. Overall, these descriptive findings highlight the importance of distinguishing between underlying characteristic dimensions rather than treating the six broad characteristic categories as homogeneous.

Tables~\ref{tab:pc1_loadings_attention} and~\ref{tab:pc1_loadings_sentiment} provide further insights into which individual characteristics dominate the selected latent dimensions. For attention, the leading positive reversal dimension loads positively on long-, short-, and medium-term reversal measures, while the idiosyncratic volatility dimension is primarily driven by idiosyncratic risk measures estimated using alternative asset pricing models. The leading negative conditioned momentum dimension loads heavily on momentum among high-volume and junk stocks, while the receivables and inventory dimension is primarily driven by sales-to-receivables and sales-to-inventory ratios. For sentiment, the positive operating profitability dimension is dominated by conventional measures of operating profits relative to book equity, whereas the negative R\&D-adjusted profitability dimension loads heavily on R\&D-adjusted operating profits relative to lagged assets. The negative earnings surprise dimension is primarily driven by earnings surprises, earnings surprise streaks, and revenue surprises. Notably, the contrasting patterns for conventional and R\&D-adjusted profitability suggest that cross-platform sentiment differences vary even across closely related measures of firm profitability. Overall, these descriptive findings highlight the importance of distinguishing between underlying characteristic dimensions rather than treating the six broad characteristic categories as homogeneous.

\begin{table}[!htbp]
\centering
\scriptsize
\setstretch{1.0}
\renewcommand{\arraystretch}{0.84}
\caption{Explained Variance of the First Three Principal Components by Characteristic Group}
\caption*{Notes: This table reports the fraction of within-group variation explained by the first three principal components constructed from standardized characteristics within each characteristic group. \(N\) denotes the number of characteristics in each group. PC1, PC2, and PC3 report the percentage of total within-group variance explained by the first, second, and third principal components, respectively. For groups containing fewer than three characteristics, only the available principal components are reported.}
\label{tab:pca_variance}
\begin{tabular}{lccccc}
\toprule
Characteristic Group & $N$ & PC1 & PC2 & PC3 & PC1--PC3 \\
\midrule
Product Situations & 1 & 100.0\% & -- & -- & 100.0\% \\
Exchange Migration & 1 & 100.0\% & -- & -- & 100.0\% \\
R\&D Adjusted Profitability & 3 & 70.7\% & 27.7\% & 1.6\% & 100.0\% \\
Customer Supplier Momentum & 3 & 65.5\% & 33.3\% & 1.1\% & 100.0\% \\
Options Tail Turnover Vol & 4 & 64.6\% & 23.9\% & 8.2\% & 96.7\% \\
IPO Spinoff Events & 2 & 60.1\% & 39.9\% &  & 100.0\% \\
Governance Activism Takeover & 3 & 59.9\% & 33.2\% & 6.9\% & 100.0\% \\
Max Return Lottery & 6 & 56.9\% & 20.9\% & 10.4\% & 88.2\% \\
Duration Intrinsic Price & 3 & 54.3\% & 33.3\% & 12.4\% & 100.0\% \\
Residual Momentum & 2 & 52.1\% & 47.9\% & -- & 100.0\% \\
Analyst Valuation & 2 & 50.2\% & 49.8\% & -- & 100.0\% \\
Conglomerate Real Assets & 2 & 50.2\% & 49.8\% & -- & 100.0\% \\
Seasonality Reference Prices & 2 & 50.0\% & 50.0\% & -- & 100.0\% \\
Industry Product Market Measures & 2 & 50.0\% & 50.0\% & -- & 100.0\% \\
Firm Growth Scale & 4 & 50.0\% & 25.1\% & 24.9\% & 100.0\% \\
Financial Constraints & 4 & 48.4\% & 25.1\% & 24.9\% & 98.4\% \\
Seasonality Off Season Reversal & 11 & 47.8\% & 21.2\% & 11.0\% & 79.9\% \\
Earnings Surprises Announcements & 5 & 45.4\% & 20.1\% & 20.0\% & 85.5\% \\
Composite Quality Scores & 3 & 43.2\% & 32.7\% & 24.1\% & 100.0\% \\
Default Distress Scores & 6 & 43.1\% & 29.6\% & 16.6\% & 89.3\% \\
Options Shorts Informed Trading & 5 & 42.8\% & 24.0\% & 19.8\% & 86.5\% \\
Conditioned Momentum & 11 & 42.5\% & 14.8\% & 14.4\% & 71.6\% \\
Short Medium Long Reversal & 3 & 42.2\% & 33.3\% & 24.5\% & 100.0\% \\
Financial Investments & 6 & 39.6\% & 20.5\% & 17.2\% & 77.3\% \\
Market Betas & 5 & 36.7\% & 23.0\% & 19.9\% & 79.6\% \\
Turnover Cash Productivity & 4 & 36.2\% & 26.5\% & 21.6\% & 84.3\% \\
Earnings Quality Persistence & 8 & 34.9\% & 19.9\% & 13.5\% & 68.2\% \\
Size Age & 3 & 34.8\% & 33.3\% & 31.9\% & 100.0\% \\
Industry Concentration & 3 & 34.5\% & 33.3\% & 32.2\% & 100.0\% \\
Credit Security Pension & 5 & 33.9\% & 21.9\% & 19.8\% & 75.7\% \\
Ownership Breadth Interactions & 3 & 33.7\% & 33.3\% & 33.0\% & 100.0\% \\
Margins Gross Profitability & 6 & 33.4\% & 25.7\% & 15.7\% & 74.9\% \\
Idiosyncratic ROA Volatility & 6 & 31.5\% & 28.6\% & 16.7\% & 76.8\% \\
Accrual Measures & 11 & 31.0\% & 16.9\% & 9.7\% & 57.6\% \\
Other Accounting Adjustments & 5 & 30.7\% & 20.2\% & 19.8\% & 70.7\% \\
Book Asset to Market & 7 & 29.1\% & 27.2\% & 16.0\% & 72.3\% \\
Intangible Adjusted Returns & 4 & 27.9\% & 25.2\% & 24.7\% & 77.9\% \\
Equity Issuance Financing & 6 & 27.4\% & 24.3\% & 16.8\% & 68.4\% \\
R\&D Patents Innovation & 10 & 27.4\% & 14.4\% & 10.0\% & 51.8\% \\
Price Delay & 5 & 27.0\% & 21.0\% & 19.3\% & 67.4\% \\
Volume Turnover Ownership & 4 & 26.8\% & 25.0\% & 24.8\% & 76.6\% \\
Debt Issuance Financing & 4 & 26.6\% & 25.1\% & 24.5\% & 76.2\% \\
Conventional Industry Momentum & 8 & 26.3\% & 17.3\% & 13.7\% & 57.4\% \\
Downside Tail Systematic Risk & 4 & 26.0\% & 25.1\% & 25.0\% & 76.2\% \\
Sales Enterprise Multiples & 6 & 24.9\% & 22.8\% & 19.5\% & 67.3\% \\
Profitability Changes & 9 & 24.9\% & 14.6\% & 12.9\% & 52.3\% \\
Volume Dynamics & 12 & 24.4\% & 19.4\% & 11.5\% & 55.3\% \\
Leverage & 9 & 24.0\% & 21.4\% & 14.3\% & 59.7\% \\
Liquidity Betas & 6 & 23.9\% & 21.2\% & 16.5\% & 61.6\% \\
Cash Flow Earnings Yields & 7 & 23.7\% & 15.9\% & 14.3\% & 53.8\% \\
Returns Operating Profitability & 11 & 23.1\% & 14.0\% & 14.0\% & 51.2\% \\
Illiquidity Spreads Zero Trading & 6 & 22.9\% & 20.2\% & 16.7\% & 59.8\% \\
Inventory Investment & 5 & 22.4\% & 20.0\% & 20.0\% & 62.4\% \\
Receivables Inventory Cash Conversion & 15 & 20.7\% & 17.6\% & 9.0\% & 47.4\% \\
Tax Depreciation & 11 & 20.0\% & 11.8\% & 11.8\% & 43.6\% \\
Dividends Payout Repurchases & 9 & 19.8\% & 17.4\% & 12.9\% & 50.1\% \\
Margin Overhead Labor Efficiency & 8 & 19.4\% & 18.1\% & 14.6\% & 52.1\% \\
Balance Sheet Liquidity Coverage & 13 & 19.3\% & 17.3\% & 11.6\% & 48.2\% \\
Forecast Levels Coverage Dispersion & 11 & 19.2\% & 12.9\% & 10.7\% & 42.8\% \\
Skewness Coskewness & 6 & 19.0\% & 17.7\% & 16.9\% & 53.6\% \\
Working Capital Operating Liabilities & 12 & 18.6\% & 16.1\% & 11.7\% & 46.4\% \\
Net External Financing Balance Changes & 11 & 18.5\% & 13.6\% & 12.4\% & 44.4\% \\
Brand Advertising Organization & 6 & 18.1\% & 18.0\% & 16.6\% & 52.8\% \\
Operating Assets Tangibility Backlog & 11 & 18.0\% & 15.2\% & 14.5\% & 47.7\% \\
Revisions Recommendations & 9 & 15.1\% & 14.5\% & 11.8\% & 41.3\% \\
Asset CAPEX Investment & 17 & 15.1\% & 10.9\% & 7.9\% & 33.8\% \\
\bottomrule
\end{tabular}
\end{table}

\begin{table}[htbp]
\centering
\scriptsize
\setlength{\tabcolsep}{2.5pt}
\renewcommand{\arraystretch}{0.92}
\caption{PC1 Loadings for the Top Positive and Negative Characteristic Groups Contributing to the Xueqiu--Guba Attention Difference}
\caption*{Notes: This table reports the PC1 loadings of the constituent characteristics for the five groups with the largest positive and negative contributions to the Xueqiu--Guba attention difference. Within each narrowly defined characteristic group, the constituent characteristics are first direction-adjusted to share a common economic orientation, residualized with respect to firm and date fixed effects, and standardized before PCA. Because the sign of a principal component is arbitrary, PC1 is oriented to be positively correlated with the equal-weighted average of the standardized, direction-adjusted characteristics within the group. Positive and negative groups are classified according to the sign of the cross-platform PC1 contribution, defined as $(\gamma_g^{\mathrm{Xueqiu}}-\gamma_g^{\mathrm{Guba}})\times \mathrm{SD}(PC1_g)$. The PC1 Loading column reports the loading of each underlying characteristic on the oriented PC1.}
\renewcommand{\arraystretch}{0.3}
\label{tab:pc1_loadings_attention}
\begin{tabular}{>{\raggedright\arraybackslash}p{2cm}>{\raggedright\arraybackslash}p{3.5cm}r@{\hspace{0.35cm}}>{\raggedright\arraybackslash}p{2cm}>{\raggedright\arraybackslash}p{4cm}r}
\toprule
\multicolumn{3}{c}{Positive Groups} & \multicolumn{3}{c}{Negative Groups} \\
\cmidrule(lr){1-3}\cmidrule(lr){4-6}
Group & Factor & \makecell[r]{PC1 Loading} & Group & Factor & \makecell[r]{PC1 Loading} \\
\midrule
\multirow{3}{=}{Short Medium Long Reversal}
& LRreversal & 0.652
& \multirow{11}{=}{Conditioned Momentum} & MomVol\_1M & 0.450 \\
& STreversal & 0.593 & & Mom12mJunk & 0.428 \\
& MRreversal & 0.472 & & Mom6mJunk & 0.422 \\
& & & & MomVol & 0.411 \\
& & & & MomVol\_3M & 0.410 \\
& & & & MomVol\_12M & -0.179 \\
& & & & Mom3mJunk & -0.154 \\
& & & & Mom1mJunk & -0.134 \\
& & & & MomVol\_9M & -0.106 \\
& & & & Mom2mJunk & -0.094 \\
& & & & MomVol\_6M & -0.076 \\
\midrule
\multirow{6}{=}{Idiosyncratic ROA Volatility}
& IdioVol3F & 0.555
& \multirow{15}{=}{Receivables Inventory Cash Conversion} & salerec\_3y & 0.377 \\
& IdioVolAHT & 0.550 & & salerec & 0.371 \\
& IdioVolQF & 0.466 & & saleinv\_3y & 0.367 \\
& IdioVolCAPM & 0.415 & & GrSaleToGrReceivables\_3y & 0.358 \\
& roavol & 0.021 & & tang & 0.324 \\
& IdioRisk & -0.000 & & salecash\_3y & 0.314 \\
& & & & GrSaleToGrReceivables\_5y & 0.284 \\
& & & & pchsaleinv & 0.269 \\
& & & & GrSaleToGrReceivables & 0.232 \\
& & & & salecash & 0.147 \\
& & & & tang\_q & 0.132 \\
& & & & saleinv & 0.085 \\
& & & & saleinv\_2y & 0.019 \\
& & & & salerec\_2y & -0.002 \\
& & & & salecash\_2y & 0.001 \\
\midrule
\multirow{11}{=}{Forecast Levels Coverage Dispersion}
& fgr5yrNoLag & 0.509
& \multirow{11}{=}{Operating Assets Tangibility Backlog} & OrderBacklogChg & 0.544 \\
& fgr5yrLag & 0.493 & & OrderBacklog & 0.512 \\
& ForecastDispersion & 0.490 & & GrLTNOA & 0.463 \\
& PredictedFE & 0.368 & & GrLTNOA\_5y & 0.429 \\
& nanalyst & 0.240 & & NOA & 0.163 \\
& EarningsForecastDisparity & 0.201 & & GrLTNOA\_3y & 0.107 \\
& ForecastDispersionLT & 0.115 & & dNoa & 0.046 \\
& FEPS & 0.085 & & dNoa\_3y & 0.040 \\
& RIO\_Disp & 0.060 & & dNoa\_5y & -0.030 \\
& ChNAnalyst & -0.012 & & AssetTurnover\_q & -0.011 \\
& AOP & -0.003 & & AssetTurnover & -0.007 \\
\midrule
\multirow{12}{=}{Working Capital Operating Liabilities}
& DelCOL & -0.472
& \multirow{4}{=}{Firm Growth Scale} & sgr & 0.707 \\
& DelCOA\_3y & -0.422 & & sgr\_q & 0.707 \\
& ChNCOL & 0.389 & & hire & 0.016 \\
& ChNCOL\_5y & -0.326 & & ChEQ & 0.004 \\
& ChNWC\_5y & 0.292 & & & \\
& ChNWC & 0.279 & & & \\
& ChNWC\_3y & 0.262 & & & \\
& ChNCOL\_3y & 0.231 & & & \\
& DelCOA\_5y & 0.210 & & & \\
& DelCOL\_3y & 0.084 & & & \\
& DelCOL\_5y & 0.052 & & & \\
& DelCOA & 0.043 & & & \\
\midrule
\multirow{6}{=}{Margins Gross Profitability}
& PM\_q & 0.671
& \multirow{4}{=}{Intangible Adjusted Returns} & IntanCFP & 0.579 \\
& PM & 0.664 & & IntanBM & 0.571 \\
& GPlag & 0.231 & & IntanEP & -0.521 \\
& GPlag\_q & 0.152 & & IntanSP & 0.260 \\
& GP & 0.134 & & & \\
& GP\_q & 0.120 & & & \\
\bottomrule
\end{tabular}
\end{table}

\begin{table}[htbp]
\centering
\scriptsize
\setlength{\tabcolsep}{2.5pt}
\renewcommand{\arraystretch}{0.8}
\caption{PC1 Loadings for the Top Positive and Negative Characteristic Groups Contributing to the Xueqiu--Guba Sentiment Difference}
\caption*{Notes: This table reports the PC1 loadings of the constituent characteristics for the five groups with the largest positive and negative contributions to the Xueqiu--Guba sentiment difference. Within each narrowly defined characteristic group, the constituent characteristics are first direction-adjusted to share a common economic orientation, residualized with respect to firm and date fixed effects, and standardized before PCA. Because the sign of a principal component is arbitrary, PC1 is oriented to be positively correlated with the equal-weighted average of the standardized, direction-adjusted characteristics within the group. Positive and negative groups are classified according to the sign of the cross-platform PC1 contribution, defined as $(\gamma_g^{\mathrm{Xueqiu}}-\gamma_g^{\mathrm{Guba}})\times \mathrm{SD}(PC1_g)$. The PC1 Loading column reports the loading of each underlying characteristic on the oriented PC1.}
\label{tab:pc1_loadings_sentiment}
\begin{tabular}{>{\raggedright\arraybackslash}p{2cm}>{\raggedright\arraybackslash}p{3.5cm}r@{\hspace{0.35cm}}>{\raggedright\arraybackslash}p{2cm}>{\raggedright\arraybackslash}p{4cm}r}
\toprule
\multicolumn{3}{c}{Positive Groups} & \multicolumn{3}{c}{Negative Groups} \\
\cmidrule(lr){1-3}\cmidrule(lr){4-6}
Group & Factor & \makecell[r]{PC1 Loading} & Group & Factor & \makecell[r]{PC1 Loading} \\
\midrule
\multirow{11}{=}{Returns Operating Profitability}
& OperProfLag & 0.560
& \multirow{3}{=}{RD Adjusted Profitability} & OperProfRDLagAT\_q & 0.675 \\
& OperProfLag\_9 & 0.533 & & OperProfRDLagAT & 0.673 \\
& OperProf & 0.491 & & OperProfRD & 0.302 \\
& RetNOA & 0.270 & & & \\
& RoE & 0.227 & & & \\
& RetNOA\_q & 0.158 & & & \\
& roic & 0.085 & & & \\
& roaq & 0.063 & & & \\
& CBOperProfLagAT\_q & -0.011 & & & \\
& CBOperProfLagAT & -0.009 & & & \\
& CBOperProf & -0.007 & & & \\
\midrule
\multirow{5}{=}{Credit Security Pension}
& FRbook & 0.702
& \multirow{6}{=}{Max Return Lottery} & MaxRet\_3M & -0.517 \\
& securedind & 0.700 & & MaxRet\_6M & -0.505 \\
& CredRatDG & -0.110 & & MaxRet\_2M & 0.485 \\
& FR & 0.078 & & MaxRet\_12M & 0.415 \\
& secured & 0.013 & & MaxRet\_9M & 0.206 \\
& & & & MaxRet & 0.171 \\
\midrule
\multirow{6}{=}{Default Distress Scores}
& ZScore q & -0.555
& \multirow{5}{=}{Earnings Surprises Announcements} & EarnSupBig & 0.623 \\
& ZScore & -0.530 & & EarningsStreak & 0.621 \\
& FailureProbability & 0.479 & & RevenueSurprise & 0.409 \\
& OScore\_q & 0.298 & & EarningsSurprise & 0.242 \\
& OScore & 0.283 & & AnnouncementReturn & 0.033 \\
& FailureProbabilityJune & 0.111 & & & \\
\midrule
\multirow{6}{=}{Margins Gross Profitability}
& PM\_q & 0.671
& \multirow{17}{=}{Asset CAPEX Investment} & grcapx3y & 0.513 \\
& PM & 0.664 & & grcapx & 0.509 \\
& GPlag & 0.231 & & grcapx5y & 0.495 \\
& GPlag\_q & 0.152 & & InvestPPEInv & 0.339 \\
& GP & 0.134 & & grcapx3y & 0.310 \\
& GP\_q & 0.120 & & Investment & 0.122 \\
& & & & ChNNCOA\_3y & 0.047 \\
& & & & ChNCOA\_3y & -0.034 \\
& & & & ChNNCOA & -0.032 \\
& & & & AssetGrowth\_q & -0.031 \\
& & & & grcapx1y & -0.028 \\
& & & & ChNCOA & -0.022 \\
& & & & AssetGrowth & -0.018 \\
& & & & grcapx5y & 0.011 \\
& & & & ChInvIA & -0.010 \\
& & & & ChNNCOA\_5y & -0.006 \\
& & & & ChNCOA\_5y & 0.005 \\
\midrule
\multirow{8}{=}{Margin Overhead Labor Efficiency}
& GrSaleToGrOverhead\_5y & 0.515
& \multirow{3}{=}{Duration Intrinsic Price} & IntrinsicValue & 0.707 \\
& LaborforceEfficiency & 0.496 & & Price & 0.707 \\
& pchgm\_pchsale & 0.470 & & EquityDuration & 0.021 \\
& GrGMToGrSales\_5y & 0.331 & & & \\
& GrGMToGrSales & 0.264 & & & \\
& GrGMToGrSales\_3y & 0.264 & & & \\
& GrSaleToGrOverhead\_3y & -0.103 & & & \\
& GrSaleToGrOverhead & -0.095 & & & \\
\bottomrule
\end{tabular}
\end{table}
\clearpage

\subsection{Factor Exposures of Characteristic-Explained Attention and Sentiment}\label{app:factor_exposures}

The preceding results show that the characteristic-explained components of social-media activity contain economically distinct return-predictive information across Guba and Xueqiu. In particular, the two platforms differ not only in the magnitude of their predictive coefficients, but also in the characteristic dimensions underlying these measures. A natural question is whether such cross-platform differences reflect exposure to conventional return factors or instead capture information distinct from the standard factor structure.

To examine this possibility, we map the characteristic-explained attention and sentiment into factor returns using rolling 30-trading-day portfolios. On each trading day $t$, we sort stocks on the characteristic-explained attention or sentiment measure and form an equal-weighted long--short portfolio that buys the top quintile and shorts the bottom quintile. The portfolio composition is fixed at time $t$, and the portfolio is held for the subsequent 30 trading days. We also construct the market, size, value, profitability, investment, and momentum factor portfolios using information available on the same formation date and hold their constituent stocks over the identical return window. We then estimate

\begin{equation}
\begin{aligned}
R^{LS,p,s}_{t+1,t+30}
={}& \alpha^{p,s}
+\beta^{p,s}_{MKT}MKT_{t+1,t+30}
+\beta^{p,s}_{SMB}SMB_{t+1,t+30}
+\beta^{p,s}_{HML}HML_{t+1,t+30} \\
&+\beta^{p,s}_{RMW}RMW_{t+1,t+30}
+\beta^{p,s}_{CMA}CMA_{t+1,t+30}
+\beta^{p,s}_{MOM}MOM_{t+1,t+30}
+\varepsilon^{p,s}_{t}.
\end{aligned}
\label{eq:factor_exposure}
\end{equation}
where $R^{LS,p,s}_{t,t+30}$ is the buy-and-hold return from trading day $t+1$ through $t+30$ on the long--short portfolio formed using measure $s\in\{\text{Attention},\text{Sentiment}\}$ on platform $p\in\{\text{Guba},\text{Xueqiu}\}$ on trading day $t$. The FF5 factor returns and momentum return are constructed over the same 30-trading-day holding interval. Thus, the slope coefficients characterize the return styles associated with stocks selected by each platform-specific measure.

We additionally construct a platform-difference portfolio. For each stock, we first calculate the difference between its characteristic-explained Xueqiu and Guba measures,
\begin{equation}
\Delta Y^{s}_{i,t} = \widehat{Y}^{Xueqiu,s}_{i,t} - \widehat{Y}^{Guba,s}_{i,t},
\label{eq:platform_signal_difference}
\end{equation}

We then sort stocks into quintiles based on $\Delta Y^{s}_{i,t}$ and construct a long--short portfolio that buys stocks in the highest quintile and shorts stocks in the lowest quintile. This portfolio captures the return differential between stocks receiving relatively greater characteristic-explained attention or sentiment on Xueqiu and those receiving relatively greater attention or sentiment on Guba.
\begin{table}[!htbp]
\centering
\footnotesize
\setlength{\tabcolsep}{5pt}
\renewcommand{\arraystretch}{0.95}
\caption{Factor Exposures of 30-Day Long--Short Returns Sorted on Characteristic-Explained Attention and Sentiment}
\caption*{\footnotesize
Notes: This table reports time-series factor regressions for rolling 30-trading-day long--short portfolios constructed from the characteristic-explained components of social-media attention and sentiment. On each trading day $t$, stocks are ranked cross-sectionally by the corresponding characteristic-explained measure. The long portfolio consists of stocks in the top 20\% of the measure distribution and the short portfolio consists of stocks in the bottom 20\%. Portfolio membership is determined on day $t$ and held fixed over the subsequent 30 trading days. For each stock, the holding-period return is the buy-and-hold return from $t+1$ through $t+30$, and the dependent variable is the equal-weighted average 30-day return of the long portfolio minus that of the short portfolio. Columns (1), (2), (4), and (5) report results for Guba attention, Xueqiu attention, Guba sentiment, and Xueqiu sentiment, respectively. For Columns (3) and (6), we first compute the stock-level difference between the characteristic-explained Xueqiu and Guba measures and then sort stocks directly on this difference to form the corresponding long--short portfolio. The explanatory variables are 30-trading-day factor returns obtained by compounding the corresponding daily factor returns over the same $t+1$ to $t+30$ interval. $SMB$, $HML$, $RMW$, and $CMA$ capture size, book-to-market, profitability, and investment styles, respectively. $MOM$ is a return-based momentum factor based on past 12--2 month stock returns. The factor portfolios use independent size and characteristic sorts, with stocks divided into small and large groups at the cross-sectional median of market capitalization and into low, neutral, and high characteristic groups using the 30th and 70th percentiles. The intercept, $\alpha$, measures the average 30-day long--short return not explained by the six factor exposures. Because adjacent 30-day holding periods overlap, all regressions use Newey--West heteroskedasticity- and autocorrelation-consistent standard errors with 30 lags. $t$-statistics are reported in parentheses. *, **, and *** denote significance at the 10\%, 5\%, and 1\% levels, respectively.}

\label{tab:char_explained_factor_exposure_30d}
\begin{tabular}{lcccccc}
\toprule
& \multicolumn{6}{c}{Dependent Variable: 30-Day Buy-and-Hold Long--Short Return (\%)} \\
\cmidrule(lr){2-7}
& \multicolumn{3}{c}{Char.-explained Attention} & \multicolumn{3}{c}{Char.-explained Sentiment} \\
\cmidrule(lr){2-4}\cmidrule(lr){5-7}
& Guba & Xueqiu & Xueqiu $-$ Guba
& Guba & Xueqiu & Xueqiu $-$ Guba \\
& (1) & (2) & (3) & (4) & (5) & (6) \\
\midrule

$\alpha$
& $-2.001^{***}$ & $-1.641^{***}$ & $0.992^{***}$
& $0.070$ & $0.570^{**}$ & $0.921^{***}$ \\
& $(-7.10)$ & $(-5.78)$ & $(3.29)$
& $(0.27)$ & $(2.08)$ & $(4.27)$ \\

$MKT_{t,t+30}$
& $0.166^{***}$ & $0.118^{***}$ & $-0.117^{**}$
& $0.008$ & $-0.004$ & $-0.085^{***}$ \\
& $(4.08)$ & $(3.42)$ & $(-2.55)$
& $(0.31)$ & $(-0.14)$ & $(-3.59)$ \\

$SMB_{t,t+30}$
& $-0.201^{***}$ & $-0.246^{***}$ & $0.082$
& $-0.061$ & $-0.032$ & $-0.034$ \\
& $(-2.74)$ & $(-3.24)$ & $(0.87)$
& $(-0.77)$ & $(-0.40)$ & $(-0.57)$ \\

$HML_{t,t+30}$
& $-0.126$ & $-0.056$ & $0.096$
& $0.206^{**}$ & $0.089$ & $-0.318^{***}$ \\
& $(-1.30)$ & $(-0.58)$ & $(0.91)$
& $(1.99)$ & $(0.84)$ & $(-4.94)$ \\

$RMW_{t,t+30}$
& $-0.188$ & $-0.147$ & $0.286^{**}$
& $0.062$ & $0.139$ & $0.036$ \\
& $(-1.47)$ & $(-1.38)$ & $(2.12)$
& $(0.55)$ & $(1.18)$ & $(0.38)$ \\

$CMA_{t,t+30}$
& $0.310^{*}$ & $0.241^{*}$ & $-0.197$
& $0.001$ & $-0.045$ & $-0.172^{*}$ \\
& $(1.85)$ & $(1.70)$ & $(-1.17)$
& $(0.01)$ & $(-0.28)$ & $(-1.77)$ \\

$MOM_{t,t+30}$
& $0.193^{**}$ & $0.539^{***}$ & $0.229^{**}$
& $0.147^{***}$ & $0.085$ & $-0.121^{**}$ \\
& $(2.14)$ & $(6.95)$ & $(2.37)$
& $(2.75)$ & $(1.35)$ & $(-2.45)$ \\

\midrule
Observations
& 2,873 & 2,868 & 2,868
& 2,873 & 2,609 & 2,609 \\

$R^2$
& 0.198 & 0.297 & 0.188
& 0.075 & 0.049 & 0.148 \\

\bottomrule
\end{tabular}
\end{table}
Table~\ref{tab:char_explained_factor_exposure_30d} reveals economically distinct factor exposures across platforms and attention and sentiment.

For attention, the long--short portfolios on both platforms load positively on momentum, but the exposure is substantially stronger for Xueqiu: the $MOM$ loading is 0.539 for Xueqiu, compared with 0.193 for Guba. At the same time, the platform-difference portfolio also exhibits a significant positive momentum loading ($MOM=0.229$). In addition, stocks receiving relatively greater characteristic-explained attention on Xueqiu have a positive profitability exposure ($RMW=0.286$), while the value exposure is statistically insignificant ($HML=0.096$). These findings indicate that the cross-platform variation in characteristic-explained attention is associated with distinct patterns of return comovement, particularly along the momentum and profitability dimensions.

The factor structure of sentiment differs markedly from that of attention. Guba sentiment exhibits a positive value loading ($HML=0.206$) and a positive momentum loading ($MOM=0.147$), whereas the corresponding exposures for Xueqiu are statistically insignificant. These differences become sharper when stocks are sorted directly on the Xueqiu-minus-Guba sentiment measure. The platform-difference portfolio loads negatively on value ($HML=-0.318$) and momentum ($MOM=-0.121$), with a marginally significant negative investment loading ($CMA=-0.172$). Together, these exposures suggest that cross-platform differences in characteristic-explained sentiment are associated with value, momentum, and investment return styles.

The Xueqiu-minus-Guba attention portfolio earns a six-factor alpha of 0.992 percentage points over 30 trading days ($t=3.29$). The corresponding sentiment portfolio has an alpha of 0.921 percentage points ($t=4.27$), also statistically significant at the 1\% level. The attention difference portfolio loads positively on profitability and momentum, whereas the sentiment difference portfolio loads negatively on value and momentum. These results distinguish differences in return styles from evidence of returns unexplained by the factor benchmark.

These results complement the characteristic-group evidence in Figure~\ref{fig:decomposed_char_CAR}. The earlier analysis identifies which dimensions of firm information generate return-predictive variation in the characteristic-explained measures, whereas Table~\ref{tab:char_explained_factor_exposure_30d} asks how the resulting stock selections map into familiar return styles.

\clearpage

\subsection{FE-Only Components and Return Predictability}\label{app:char-only}

To assess whether the return associations attributed to the characteristic component are driven by persistent firm-level differences or by time-varying firm characteristics, we further decompose the fitted component into a fixed-effect component and a characteristic-only component. For each platform $p\in\{\mathrm{Guba},\mathrm{Xueqiu}\}$,

\begin{equation}
\begin{aligned}
CAR_{i,t}^{(h)}
={}&\alpha_{t,h}
+\sum_{p\in\{\mathrm{Guba},\mathrm{Xueqiu}\}}
\Big[
\beta_{1,t,h}^{p}Attention_{i,t}^{Char,p}
+\beta_{2,t,h}^{p}Attention_{i,t}^{FE,p}+\beta_{3,t,h}^{p}Attention_{i,t}^{Res,p}\\
&+\beta_{4,t,h}^{p}Sentiment_{i,t}^{Char,p}+\beta_{5,t,h}^{p}Sentiment_{i,t}^{FE,p}
+\beta_{6,t,h}^{p}Sentiment_{i,t}^{Res,p}\\
&+\sum_{\ell=1}^{10}\delta_{\ell,t,h}^{p}\,
\textit{Attention}_{i,t-\ell}^{p}
+\sum_{\ell=1}^{10}\phi_{\ell,t,h}^{p}\,
\textit{Sentiment}_{i,t-\ell}^{p}
\Big]
+u_{i,t}^{(h)}.
\end{aligned}
\label{eq:return_predictability_charonly}
\end{equation}

Here, $CAR_{i,t}^{(h)}$ denotes the cumulative abnormal return from trading day $t+1$ through $t+h$, for $h=1,\ldots,60$. All explanatory variables are standardized within each trading day. The characteristic-only, fixed-effect, and residual components of attention and sentiment from both platforms enter each daily cross-sectional regression jointly, together with ten lags of the original attention and sentiment measures from each platform. We report the time-series averages of the daily coefficients, with Newey--West standard errors using $h-1$ lags.

\begin{figure}[H]
\centering
\caption{Cumulative Abnormal Returns associated with Attention and Sentiment}
\caption*{\footnotesize
Notes: This figure reports Fama--MacBeth coefficients relating the fixed-effect components of attention and sentiment on day $t$ to cumulative abnormal returns (CARs) from day $t+1$ through day $t+h$, for horizons $h=1,\ldots,60$. The fixed-effect, characteristic-explained, and residual components from Guba and Xueqiu enter each regression jointly, together with the lagged controls in Table~\ref{tab:fmb_social_signals}. Each dot represents the time-series average of the daily cross-sectional coefficients for the corresponding fixed-effect component. All components are standardized within each trading day, so the coefficients measure the CAR difference associated with a one-standard-deviation increase in the respective component. The horizontal axis indicates the return horizon $h$, and error bars show 90\% confidence intervals. Subfigures (a) and (b) report results for the fixed-effect components of attention and sentiment, respectively. Blue denotes Xueqiu, and orange denotes Guba.}
\label{app:car_social_signals_fe}
\begin{subfigure}[t]{0.49\textwidth}
    \centering
    \includegraphics[width=\textwidth]{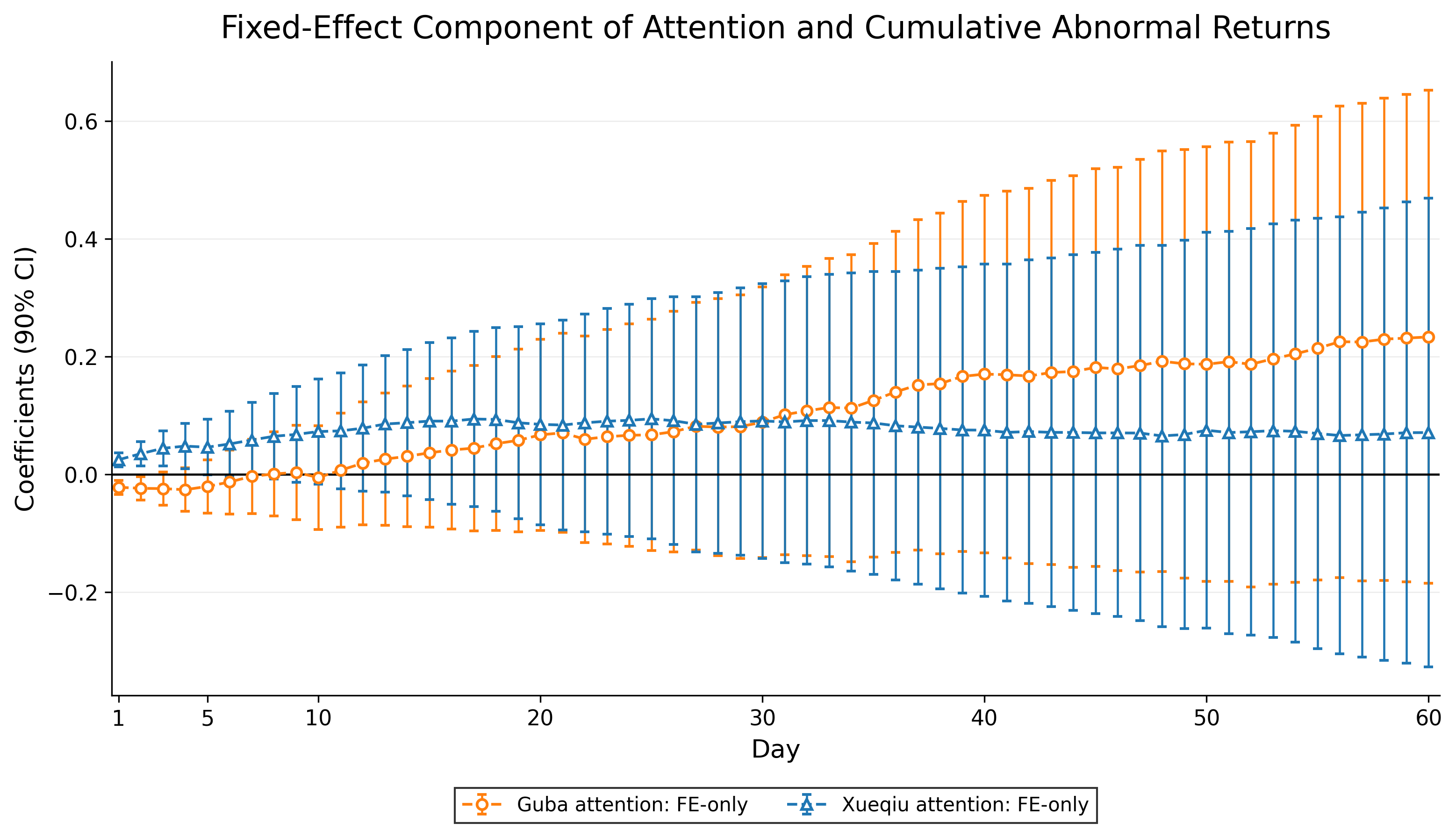}
    \caption{FE Attention}
    \label{fig:CAR_FE_Attention_charonly}
\end{subfigure}
\begin{subfigure}[t]{0.49\textwidth}
    \centering
    \includegraphics[width=\textwidth]{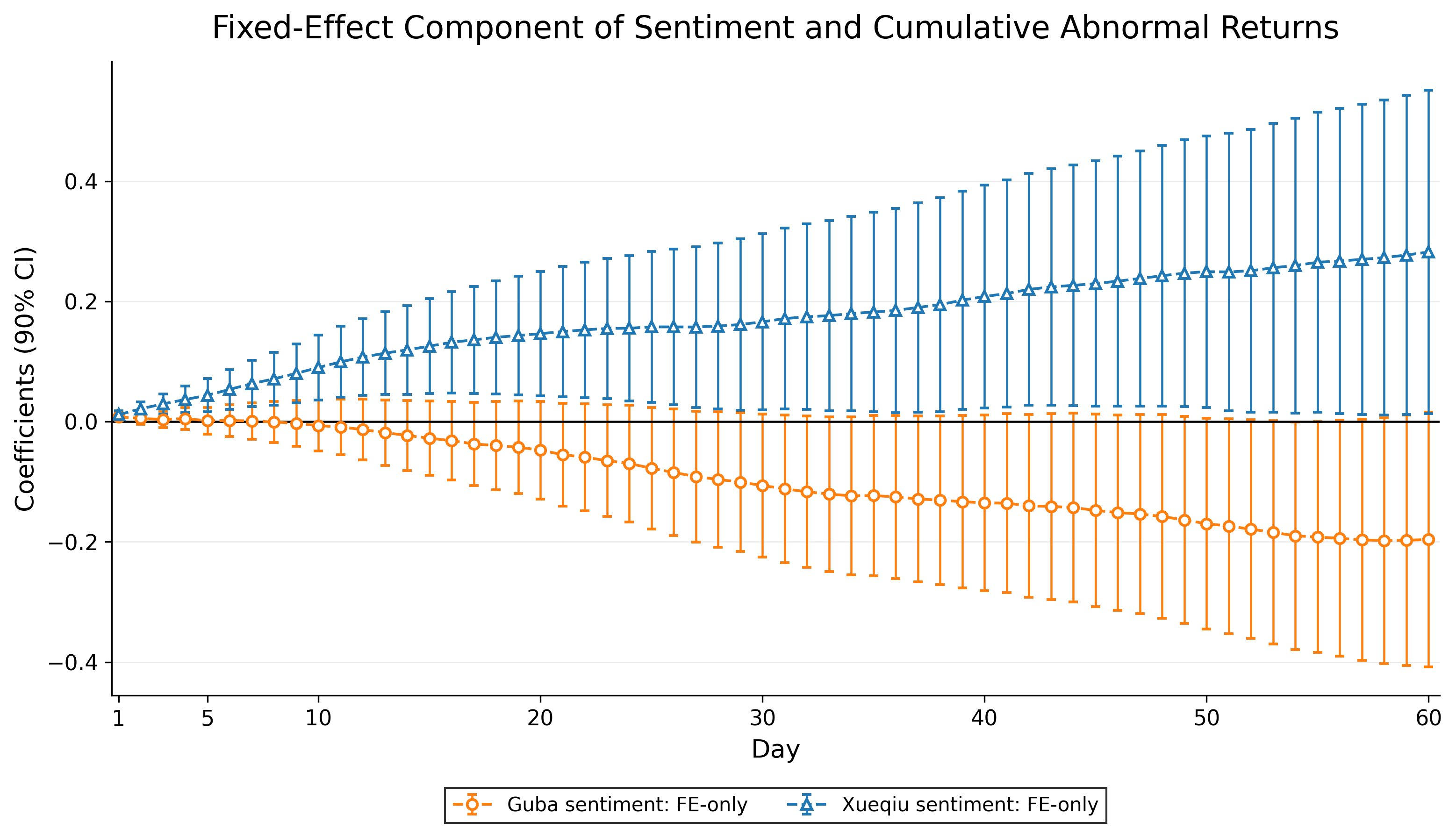}
    \caption{FE Sentiment}
    \label{fig:CAR_FE_Sentiment_charonly}
\end{subfigure}

\end{figure}

Figure~\ref{app:car_social_signals_fe} presents the return predictability of the fixed-effect components of attention and sentiment. All three components fixed-effect, characteristic-only, and residual components enter the daily cross-sectional regressions jointly, together with the lagged controls, allowing us to examine their conditional associations with subsequent cumulative abnormal returns. Since all components are standardized within each trading day, the coefficient magnitudes are comparable in terms of a one-standard-deviation change in each component.

Panels (a) and (b) report the results for the fixed-effect components. Panel (a) shows that the coefficients on fixed-effect attention are generally positive for both platforms. For Guba, the coefficients gradually increase over longer return horizons, whereas those for Xueqiu remain relatively small and stable. Panel (b) reveals contrasting patterns in fixed-effect sentiment across the two platforms. The coefficients for Xueqiu are positive and increase over longer horizons, while those for Guba become increasingly negative. However, the confidence intervals widen considerably over longer horizons for both platforms and both social-media measures, indicating that these associations are generally estimated less precisely at longer horizons. In terms of economic magnitude, the fixed-effect coefficients are generally smaller than the corresponding characteristic-only coefficients, particularly for Guba attention and Xueqiu sentiment.

Overall, these findings reveal substantial heterogeneity in the return predictability of the decomposed social-media signals across platforms and between attention and sentiment. The fixed-effect components exhibit broadly similar positive patterns for attention but opposite patterns for sentiment across the two platforms. More importantly, the characteristic-only components exhibit the largest absolute coefficient magnitudes, particularly Guba attention and Xueqiu sentiment, exceeding those of both the fixed-effect and residual components. This pattern is consistent with our main finding that a substantial part of the return predictability of social-media attention and sentiment is associated with their predictable components rather than unexplained residual variation. Nevertheless, residual signals retain additional predictive information, most notably the persistent negative association of Guba residual attention and the positive association of Guba residual sentiment. Together, these findings suggest that return predictability is closely related to the systematic component of social-media signals captured by observable firm characteristics, while residual investor attention and sentiment also contribute distinct, generally smaller predictive associations.

\clearpage
\subsection{Samples after filling days with no post }\label{app:fill_sentiment_nan}

\begin{table}[!htbp]
\centering
\caption{Return Predictability of Raw and Decomposed Attention and Sentiment: Zero-Imputation of Missing Sentiment}
\vspace{-1em}
\caption*{\footnotesize{Notes: This table examines whether the characteristic-explained, fixed-effect-explained, and residual components of attention and sentiment predict subsequent stock returns, using the raw measures as a benchmark. We report time-series averages of coefficients from daily Fama--MacBeth cross-sectional regressions. The dependent variable, $AR_{i,t+1}$, is the stock's open-to-open return from trading day $t+1$ to trading day $t+2$, minus the corresponding open-to-open return on the CSI 500 Index over the same period, expressed in percentage points. Explanatory social-media measures are dated $t$. The out-of-sample prediction from the rolling Elastic Net model is decomposed into the contribution of the 415 firm characteristics (Char.-explained) and the estimated intercept and firm fixed effect (FE). The residual component is the observed measure minus the full prediction. Column (1) jointly includes raw attention and sentiment from Guba and Xueqiu. Columns (2) and (3) separately include the FE, characteristic-explained, and residual components of attention and sentiment from Guba and Xueqiu, respectively. Column (4) jointly includes all twelve components from both platforms. Each specification controls for the first ten lags of raw attention and sentiment from the included platform(s). Unlike the main specification, for firm-days with no posts on a given platform, both raw attention and sentiment are set to zero before estimating the rolling Elastic Net model and constructing the corresponding components. All continuous explanatory variables are winsorized at the 1st and 99th percentiles within each trading day and then standardized to have a cross-sectional mean of zero and standard deviation of one; $(z)$ denotes these standardized variables. The dependent variable is also winsorized at the same daily percentiles. Coefficients therefore measure the difference in next-day abnormal returns, in percentage points, associated with a one-standard-deviation increase in the corresponding explanatory variable. Newey--West-adjusted $t$-statistics are reported in parentheses. $^{*}$, $^{**}$, and $^{***}$ denote significance at the 10\%, 5\%, and 1\% levels, respectively.}}
\vspace{-1em}
\label{app:fmb_social_signals}
\fontsize{7}{7}\selectfont
\setlength{\tabcolsep}{2pt}
\renewcommand{\arraystretch}{0.1}
\setlength{\extrarowheight}{-4pt}
\begin{tabular}{lccccc}
\toprule
& \multicolumn{4}{c}{Dependent variable: $AR_{i,t+1}$ (\%)} \\
\cmidrule(lr){2-5}
Variable & (1) & (2) & (3) & (4) \\
\midrule

\multicolumn{5}{l}{\textit{Attention:}} \\
\cmidrule(lr){1-1}

Raw$^{Guba}$ $(z)$
& $-0.045^{***}$ & & & \\
& $(-9.34)$ & & & \\

Raw$^{Xueqiu}$ $(z)$
& $-0.004$ & & & \\
& $(-0.87)$ & & & \\

\hspace{2em}FE$^{Guba}$ $(z)$
& & $-0.017^{***}$ & & $-0.015^{***}$ \\
& & $(-3.28)$ & & $(-3.06)$ \\

\hspace{2em}Char.-explained$^{Guba}$ $(z)$
& & $-0.036^{***}$ & & $0.007$ \\
& & $(-6.79)$ & & $(0.77)$ \\

\hspace{2em}Residual$^{Guba}$ $(z)$
& & $-0.022^{***}$ & & $-0.022^{***}$ \\
& & $(-7.77)$ & & $(-9.80)$ \\

\hspace{2em}FE$^{Xueqiu}$ $(z)$
& & & $-0.010$ & $0.005$ \\
& & & $(-1.59)$ & $(0.84)$ \\

\hspace{2em}Char.-explained$^{Xueqiu}$ $(z)$
& & & $-0.039^{***}$ & $-0.051^{***}$ \\
& & & $(-7.36)$ & $(-5.05)$ \\

\hspace{2em}Residual$^{Xueqiu}$ $(z)$
& & & $-0.002$ & $0.005^{*}$ \\
& & & $(-0.75)$ & $(1.92)$ \\

\midrule
\multicolumn{5}{l}{\textit{Sentiment:}} \\
\cmidrule(lr){1-1}

Raw$^{Guba}$ $(z)$
& $0.014^{***}$ & & & \\
& $(6.52)$ & & & \\

Raw$^{Xueqiu}$ $(z)$
& $0.012^{***}$ & & & \\
& $(9.39)$ & & & \\

\hspace{2em}FE$^{Guba}$ $(z)$
& & $0.008^{**}$ & & $0.007^{***}$ \\
& & $(2.12)$ & & $(2.79)$ \\

\hspace{2em}Char.-explained$^{Guba}$ $(z)$
& & $-0.015^{**}$ & & $-0.060^{***}$ \\
& & $(-2.33)$ & & $(-6.62)$ \\

\hspace{2em}Residual$^{Guba}$ $(z)$
& & $0.020^{***}$ & & $0.019^{***}$ \\
& & $(15.51)$ & & $(16.62)$ \\

\hspace{2em}FE$^{Xueqiu}$ $(z)$
& & & $0.013^{***}$ & $0.004$ \\
& & & $(3.06)$ & $(0.99)$ \\

\hspace{2em}Char.-explained$^{Xueqiu}$ $(z)$
& & & $0.019^{***}$ & $0.071^{***}$ \\
& & & $(3.01)$ & $(8.47)$ \\

\hspace{2em}Residual$^{Xueqiu}$ $(z)$
& & & $0.012^{***}$ & $0.011^{***}$ \\
& & & $(10.94)$ & $(11.04)$ \\

\midrule
Lag controls & Yes & Yes & Yes & Yes \\
Observation days & 2,858 & 2,873 & 2,859 & 2,859 \\
Avg.\ daily observations & 3,351 & 3,351 & 3,351 & 3,351 \\
\bottomrule
\end{tabular}
\vspace{0.15cm}
\end{table}

\clearpage

\begin{figure}
\centering
\captionsetup{}
    \caption{Cumulative Abnormal Returns associated with Attention and Sentiment}
\caption*{\footnotesize
Notes: This figure reports Fama--MacBeth coefficients relating the decomposed attention and sentiment measures on day $t$ to cumulative abnormal returns (CARs) from day $t+1$ through day $t+h$, for horizons $h=1,\ldots,60$. The characteristic-explained, fixed-effect, and residual components from Guba and Xueqiu enter each regression jointly, together with the lagged controls in Table~\ref{tab:fmb_social_signals}. Each dot in the subfigure represents the time-series average of the daily cross-sectional coefficients for the corresponding component. All components are standardized within each trading day, so the coefficients measure the CAR difference associated with a one-standard-deviation increase in the respective component. The horizontal axis indicates the return horizon $h$, and error bars show 90\% confidence intervals. Subfigures (a) and (b) report results for the fixed-effect components of attention and sentiment, respectively; subfigures (c) and (d) report results for their characteristic-explained components; and subfigures (e) and (f) report results for their residual components. For firm-days with no posts on a given platform, both attention and sentiment are set to zero. Blue denotes Xueqiu, and orange denotes Guba.
}
\label{fig:car_social_signals_fillsentiment}
\vspace{10pt}
\begin{subfigure}[t]{0.49\textwidth}
    \centering
    \includegraphics[width=\textwidth]{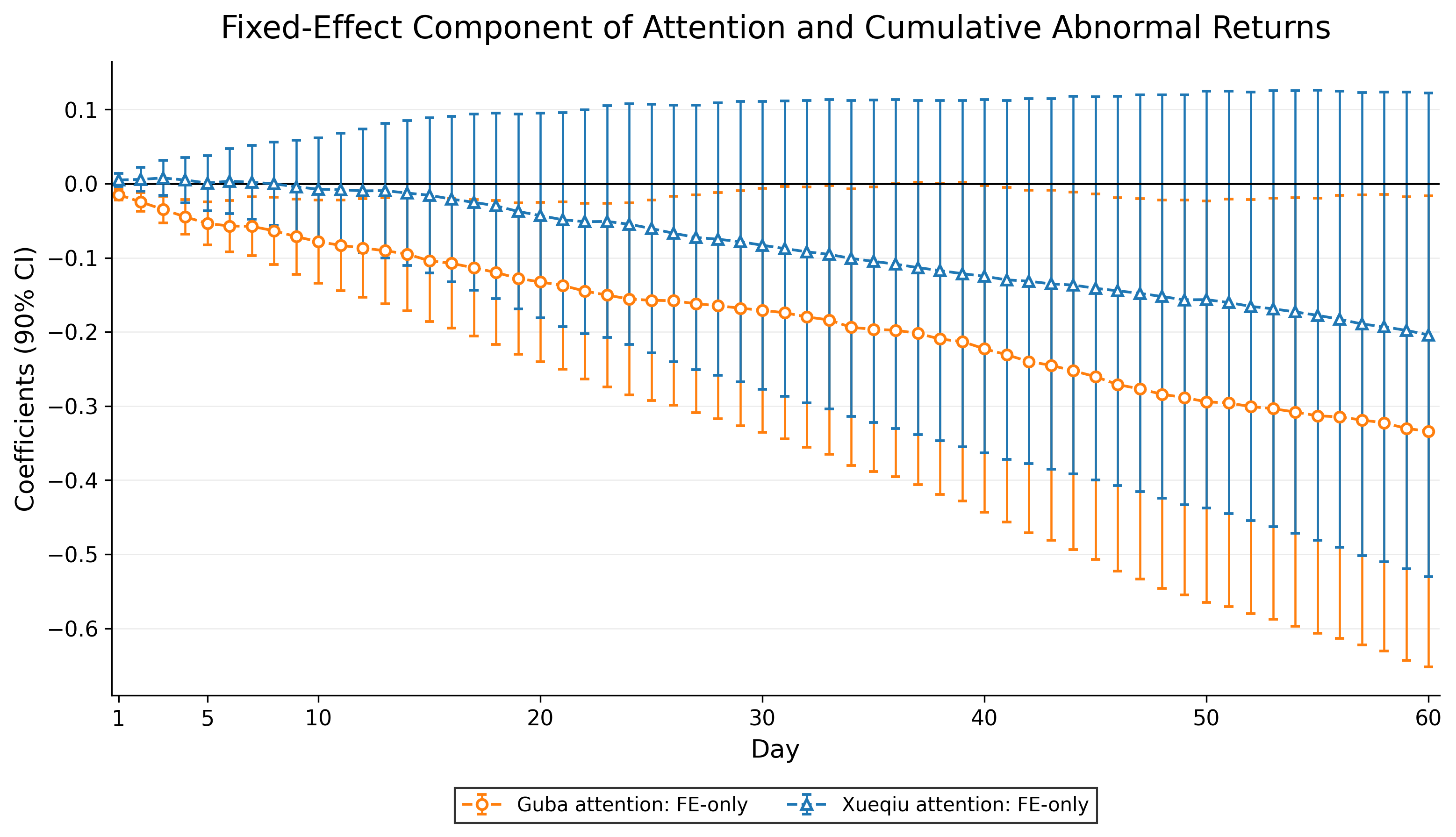}
    \caption{FE Attention}
    \label{fig:CAR_Char_Attention}
\end{subfigure}
\begin{subfigure}[t]{0.49\textwidth}
    \centering
    \includegraphics[width=\textwidth]{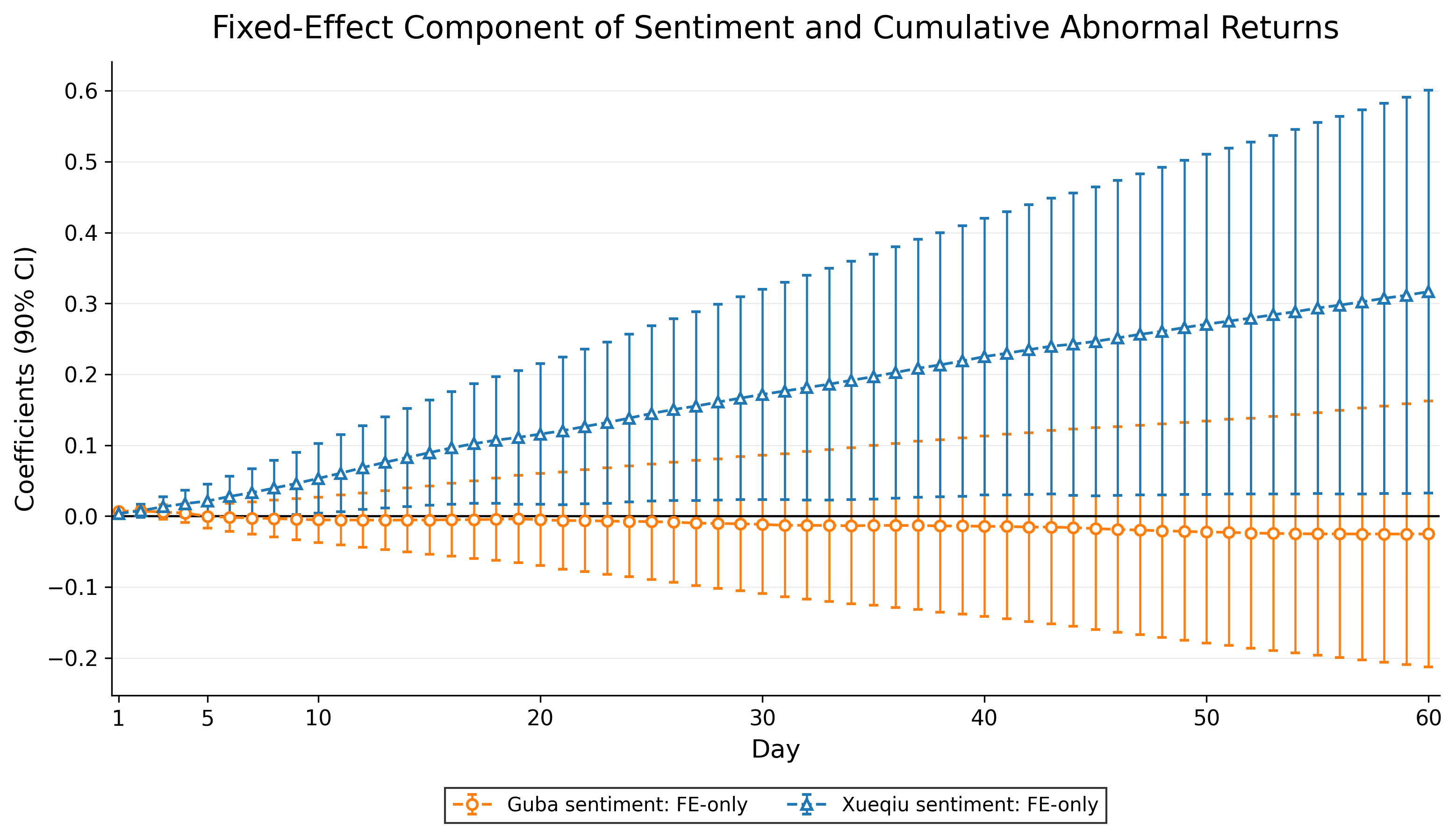}
    \caption{FE Sentiment}
    \label{fig:CAR_Char_Sentiment}
\end{subfigure}
\begin{subfigure}[t]{0.49\textwidth}
    \centering
    \includegraphics[width=\textwidth]{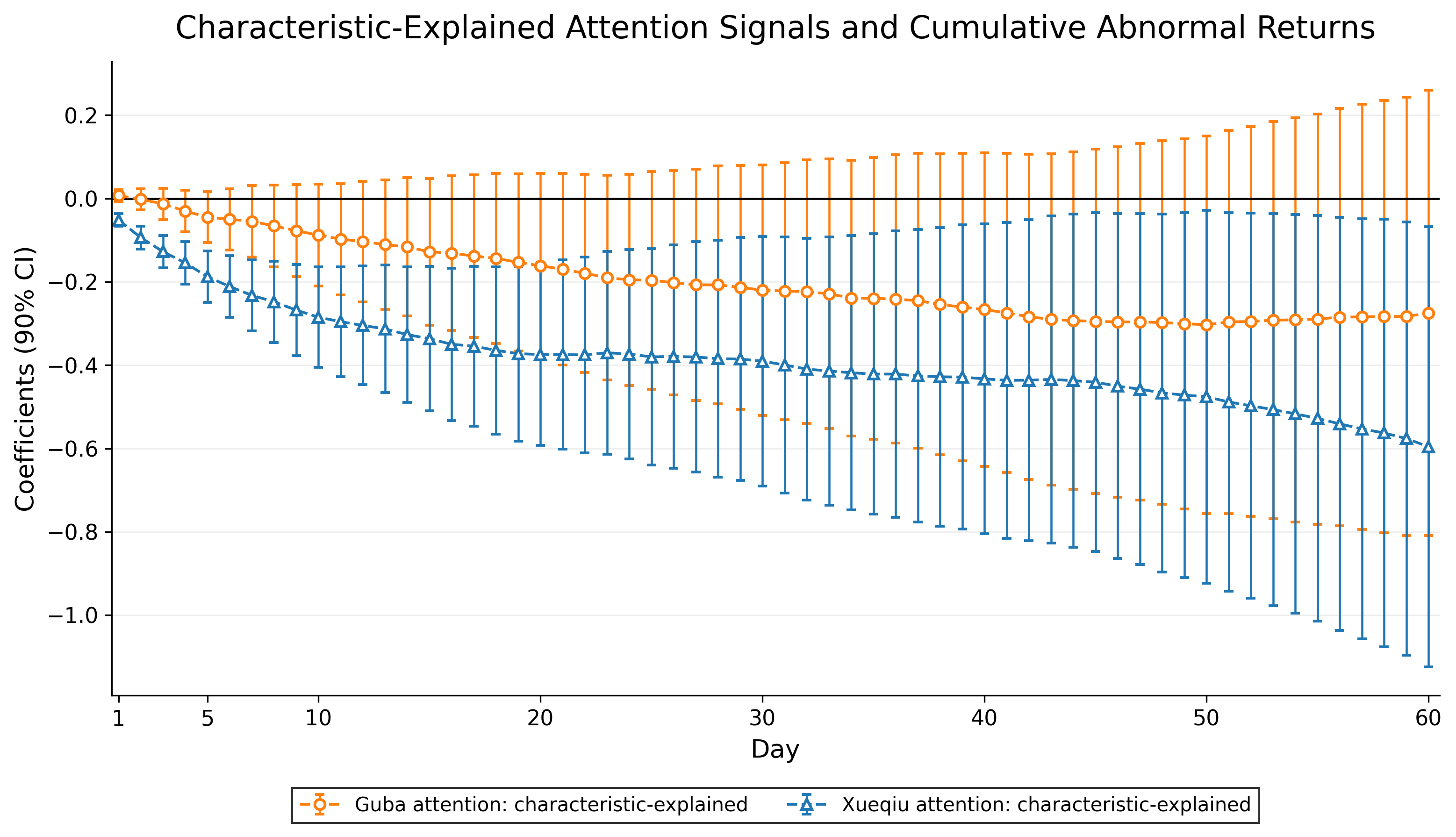}
    \caption{Char.-explained Attention}
    \label{fig:CAR_Char_Attention}
\end{subfigure}
\begin{subfigure}[t]{0.49\textwidth}
    \centering
    \includegraphics[width=\textwidth]{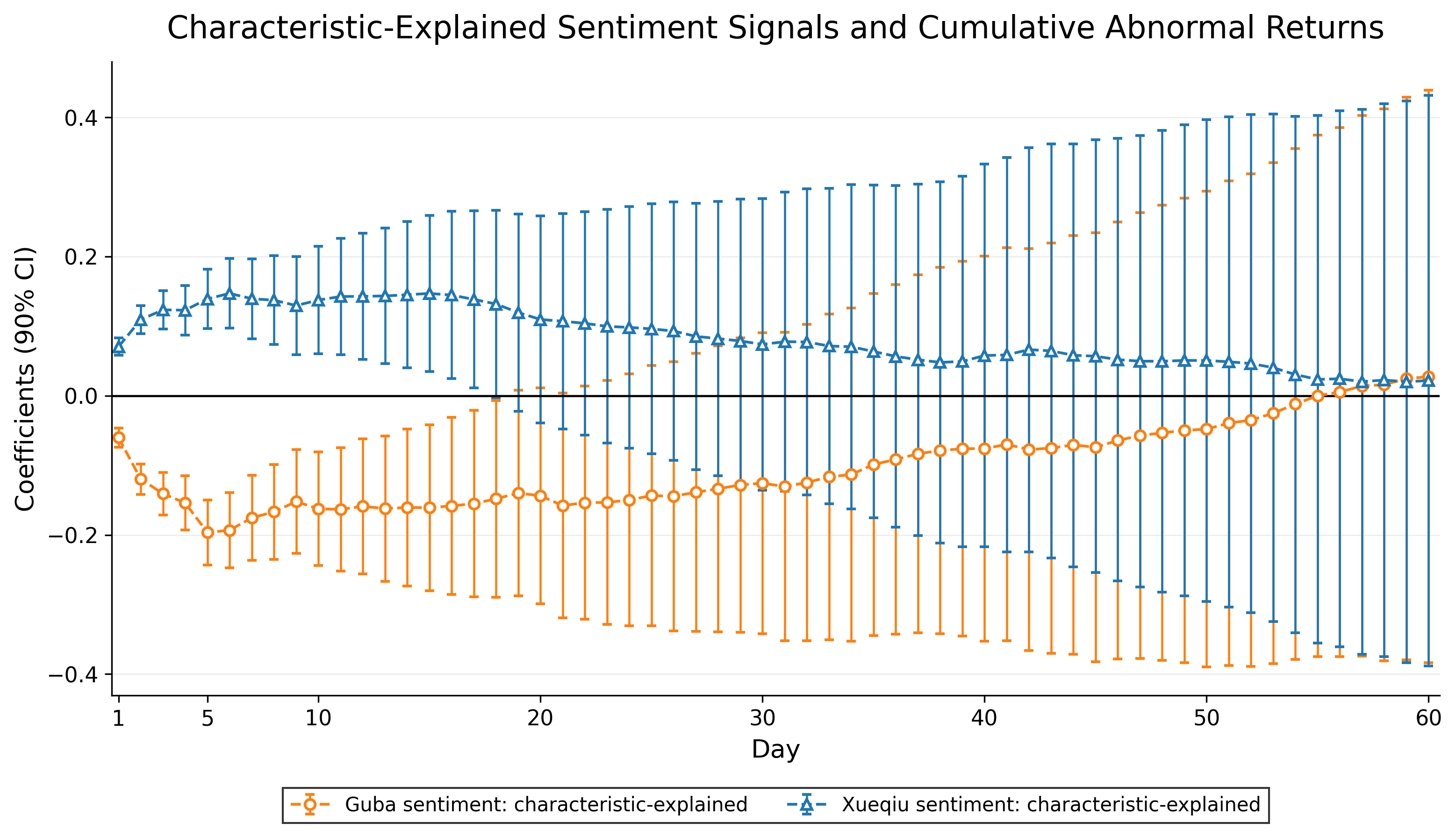}
    \caption{Char.-explained Sentiment}
    \label{fig:CAR_Char_Sentiment}
\end{subfigure}
\vspace{10pt}
\begin{subfigure}[t]{0.49\textwidth}
    \centering
    \includegraphics[width=\textwidth]{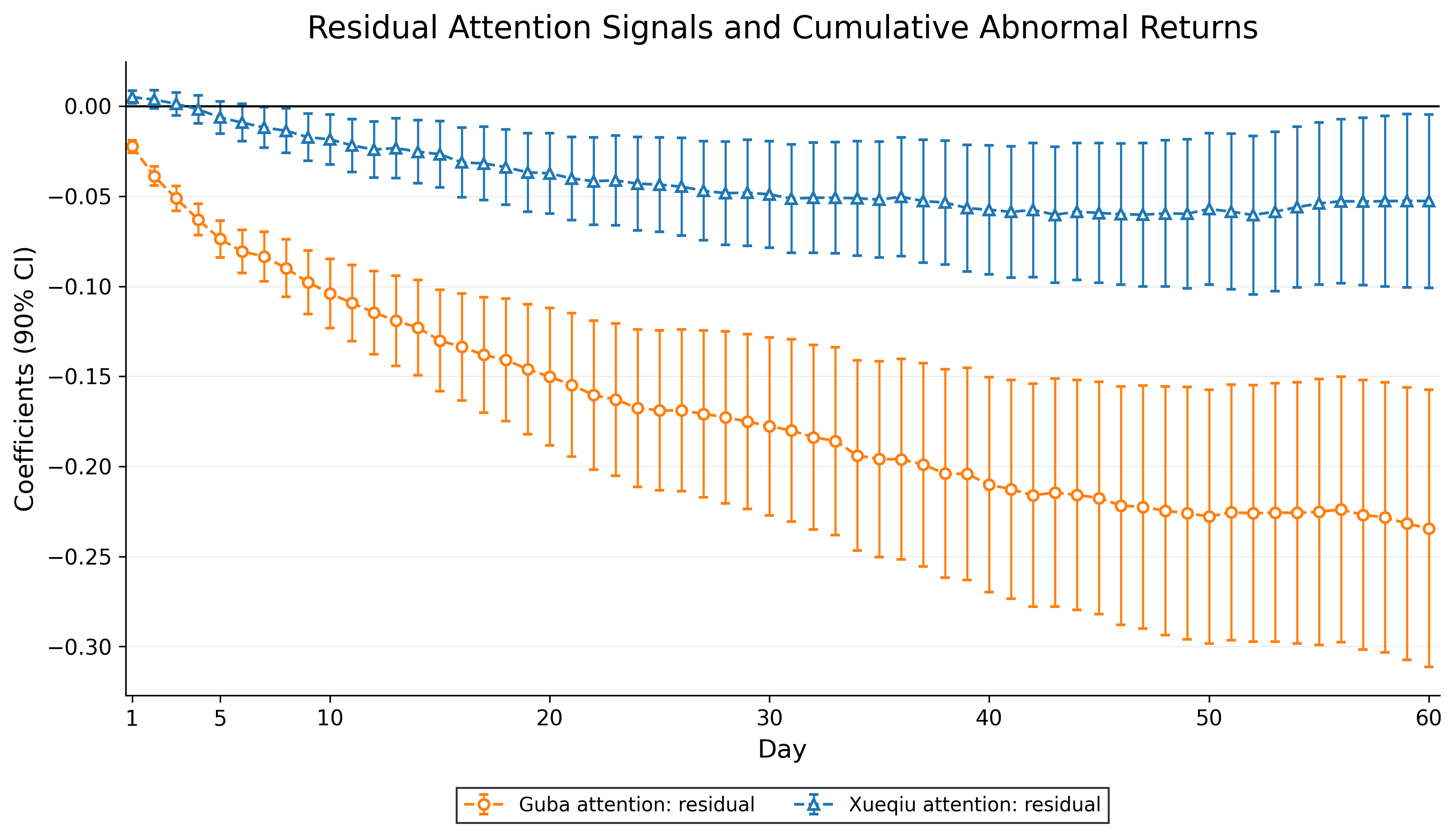}
    \caption{Residual Attention}
    \label{fig:CAR_Resid_Attention}
\end{subfigure}
\begin{subfigure}[t]{0.49\textwidth}
    \centering
    \includegraphics[width=\textwidth]{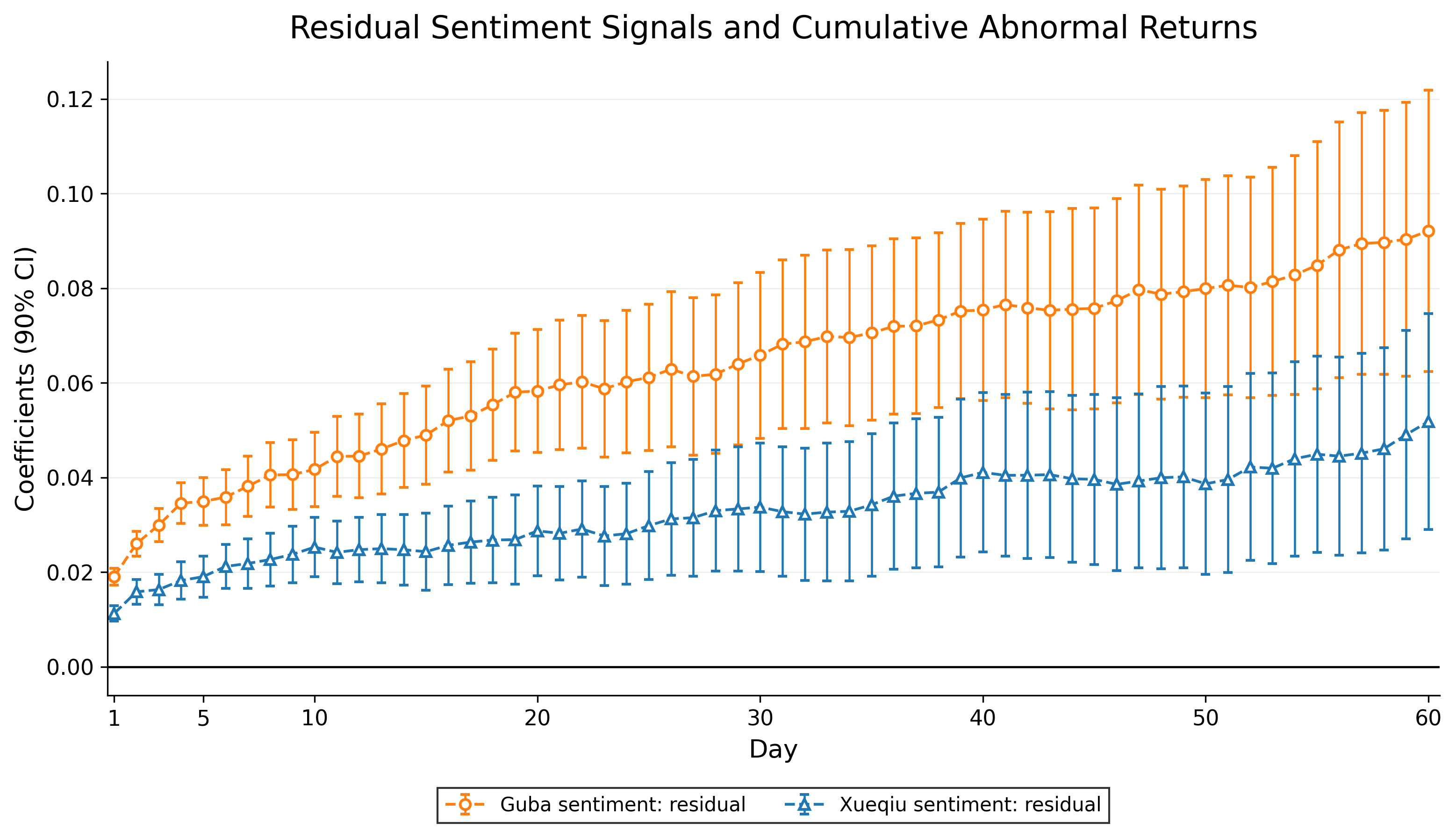}
    \caption{Residual Sentiment}
    \label{fig:CAR_Resid_Sentiment}
\end{subfigure}
\end{figure}
\clearpage

\end{document}